\documentclass[aps,reprint,10pt,superscriptaddress,longbibliography,floatfix]{revtex4-2}
\usepackage[utf8]{inputenc}
\usepackage[T1]{fontenc}
\usepackage{lmodern}
\usepackage{amsmath,amssymb,bm}
\usepackage{graphicx}
\usepackage{booktabs}
\usepackage{xcolor}
\usepackage[colorlinks=true,linkcolor=blue,citecolor=blue,urlcolor=blue]{hyperref}

\newcommand{\pc}{p_{\mathrm{c}}}
\newcommand{\ps}{p^{*}}
\newcommand{\pzp}{p^{*}_{\mathrm{ZP}}}
\newcommand{\Dmin}{\Delta_{\min}}
\newcommand{\Dc}{\Delta_{\mathrm{c}}}
\newcommand{\pd}{p_{\mathrm{d}}}
\newcommand{\dH}{d_{\mathrm{H}}}
\newcommand{\xc}{x_{\mathrm{c}}^{2}}
\newcommand{\SE}{S_{\mathrm{E}}}
\newcommand{\Sp}{S_{\mathrm{pred}}}
\newcommand{\Hcl}{H_{\mathrm{cl}}}
\newcommand{\wm}{w_{\min}}

\begin{document}

\title{Predicting Quantum Tunneling and Annealing from the Classical Landscape of Kerr-Cat Networks}

\author{Yaocheng Chen}
\email[Corresponding author: ]{yaochengchen@usp.br}
\affiliation{Instituto de Astronomia, Geof\'{\i}sica e Ci\^encias Atmosf\'ericas, Universidade de S\~ao Paulo, S\~ao Paulo, SP, Brazil}
\author{Jiapei Zhuang}
\email[Scientific inquiries: ]{jpzhuangphy@gmail.com}
\affiliation{Quantum Science Center of Guangdong-Hong Kong-Macao Greater Bay Area, Shenzhen 518045, China}

\begin{abstract}
Quantum annealers built from Kerr parametric oscillators (KPOs) are limited by avoided crossings where two sign configurations swap energy order. Because the pump that sweeps the network through a crossing also enlarges its cat states, the tunnel coupling $\Dc(p)$ decays exponentially across the linear level difference $\varepsilon(p)$, creating a \emph{two-gap-scale crossing} governed by one parameter $g=\kappa\Delta_{\mathrm d}/v$. Resolving 145 exact crossings of four- and six-oscillator networks at $h=0.5$--$1$, we show that $g$ fixes in closed form the displaced minimum gap, the adiabatic exponent, and a \emph{mixing floor} $\wm(g)$ driving \emph{two-level nonmonotonic annealing} (reproducing 665 exact sweeps to median log error $0.025$ vs $0.270$ for Landau--Zener). Both curves follow from the classical Weyl landscape without full diagonalization: \emph{path-uniform semiclassical tunneling} captures single-flip couplings within $2\%$ and 118 measured Kerr-cat splittings within $4\%$ (with exact zeros), while a $\le 3$-mode local quantum cluster and mean-field states supply two-flip couplings and $\varepsilon(p)$, predicting 687 exact sweeps to median log error $0.058$ ($96\%$ within a factor of two, vs $0.280$ for Landau--Zener). Beyond the companion Letter, we establish third-level contact boundaries ($0.259\to 0.019$), an eight-configuration leakage network at seven oscillators ($0.49\to 0.16$), and device-loss trajectories.
\end{abstract}

\maketitle

\section{Introduction}
\label{sec:intro}

A quantum annealer follows its ground state through avoided crossings, and its runtime is commonly estimated from a single number---the smallest gap along the sweep---via the Landau--Zener formula~\cite{AlbashLidar2018,Landau1932,Zener1932}. That formula assumes a linear level difference, a constant tunnel coupling, and a sweep starting in one diabatic state. In a Kerr-cat quantum annealer made of coupled Kerr parametric oscillators (KPOs), the two competing states are sign configurations localized at two minima of a classical landscape, and their coupling is a tunnel amplitude between cat-like states. Because the pump simultaneously drives the anneal and enlarges the cats, the tunnel amplitude decays exponentially through the crossing, turning each bottleneck into a \emph{two-gap-scale crossing} governed by one parameter $g$ that sets both the shifted minimum gap and a \emph{mixing floor} $\wm(g)$ causing \emph{two-level nonmonotonic annealing}. In this paper we derive the full two-scale sweep theory, extract both crossing curves directly from the classical landscape---anchored by \emph{path-uniform semiclassical tunneling}---and establish how accurately the classical landscape predicts multi-oscillator tunneling, finite-time annealing, multi-configuration leakage, and lossy sweeps without diagonalizing the full network.

KPO networks encode Ising configurations in the signs of their oscillator amplitudes~\cite{Goto2016SciRep,Goto2019JPSJ,Puri2017NatCommun,Nigg2017SciAdv}. Kerr cats have been realized in superconducting circuits~\cite{Grimm2020Nature,Frattini2024PRX}, and annealing of coupled superconducting KPOs has been demonstrated~\cite{Yamaji2025PRApplied}. The classical Weyl symbol of the network, its classical landscape, is the reference we use throughout. Its Hamiltonian flow is the classical KPO network; simulated bifurcation (SB) is obtained by further changes to those equations of motion~\cite{Goto2019SciAdv,Goto2021SciAdv}. Two earlier numerical studies identified crossings of classical configuration branches as the locations of tunneling bottlenecks~\cite{Companion} and examined finite-time pump control and photon loss at these crossings~\cite{Paper2}.

The semiclassical tools are standard. Tunneling in a single parametric oscillator or Kerr cat, its WKB description, and interference between tunneling paths have been studied extensively~\cite{DrummondKinsler1989,WielingaMilburn1993,Marthaler2006,Marthaler2007PRA,Puri2017npjQI,Ruiz2023PRA,Venkatraman2024,Frattini2024PRX,Iyama2024NatCommun}; multidimensional instantons provide the general framework~\cite{BanksBenderWu1973,Coleman1977}. The spectrum of the squeeze-driven Kerr oscillator, including the pairing of its levels below the energy of the separatrix and their crossings, has been analyzed in Refs.~\cite{ChavezCarlos2023,PradoReynoso2023,Iachello2023}, and the semiclassical quantization of a double well that stays uniform as a level passes the barrier top is a classic result of molecular physics~\cite{Connor1969,Child1974,ChildBook}, built on the connection of WKB waves through a parabolic barrier~\cite{MillerGood1953,FordHillWakanoWheeler1959,Miller1968}. For networks, Miyazaki derived spin-$s$ models through a variant of the Holstein--Primakoff transformation~\cite{Miyazaki2022PRA}, while Stenzel and co-workers introduced an effective spin-$1/2$ model of coherent-state annealing and compared it with realistic experimental settings~\cite{Stenzel2026PRA}. Coupled KPOs also exhibit classical chaos~\cite{GotoKanao2021PRR}, and simulations of coherent Ising machines have found behavior consistent with quantum escape from false minima~\cite{Thenabadu2025arXiv}. Two-level crossings whose coupling varies along the sweep are known from atomic collisions~\cite{Demkov1964,NikitinUmanskii1984,VitanovGarraway1996}, and the role of the minimum gap in the diabatic regime of annealing is under discussion~\cite{AlbashLidar2018,CrossonLidar2021}. Here these tools are applied to the collective crossings of a KPO network, computed in the phase space of the network with the momentum-dependent kinetic term of the KPO Hamiltonian, and every step is compared with the exact network.

Section~\ref{sec:theory} defines the model, the classical landscape, the instanton and the exact reference data. Section~\ref{sec:hardware} measures the level difference and the tunnel coupling of the two configurations in the exact network and, for a linear level difference and an exponentially decaying coupling, derives as functions of a single parameter $g$ where the minimum gap lies, how far it is below the coupling at the crossing, and how mixed the two configurations are before they cross. Section~\ref{sec:speed} shows that the annealing of the network is the two-level problem with these curves and that its dependence on the sweep time has three regimes. Sections~\ref{sec:results}--\ref{sec:level} derive the curves from the landscape: the exponent of the coupling from a phase-space instanton (Sec.~\ref{sec:results}), its dependence on the pump from tunneling at the zero-point level, with a test on measured Kerr-cat splittings (Sec.~\ref{sec:llzpe}), its absolute value from a few quantum oscillators in a classically relaxing network (Sec.~\ref{sec:absolute}), and the level difference from zero-point energies and a mean-field product state (Sec.~\ref{sec:level}). Section~\ref{sec:prediction} combines them into a prediction of the gap curve and of the annealing without input from the spectrum or the dynamics of the network, Sec.~\ref{sec:lossall} treats photon loss, and Sec.~\ref{sec:discussion} states the range of the results.

A companion Letter~\cite{Letter} reports the central results: the two scales of a crossing and the parameter that relates them, the three regimes of the sweep, the origin of the coupling curve, the prediction from the landscape, and the different action of photon loss on slow and fast sweeps. The present paper gives the derivations and tests behind these results, and two results outside the Letter that set its range. The first is the boundary of the two-level description: near the bifurcation a third level approaches the pair, the configuration states turn abruptly, and the measured curves acquire a kink, while most of the population remains in the two lowest levels (Sec.~\ref{sec:boundary}). The second is the network of configurations that replaces the two-level problem at crossings that are not isolated, which the landscape identifies in advance, and that follows the population leaking out of the pair (Sec.~\ref{sec:network}). Table~\ref{tab:roadmap} maps each result of the Letter and each extension specific to this article onto its home section, equations, and tables.

\begin{table*}[tp]
\caption{Roadmap of this article and correspondence with the companion Letter~\cite{Letter}.}
\label{tab:roadmap}
\begin{ruledtabular}
\begin{tabular}{lll}
Topic / Letter claim & Section & Key items\\
\hline
Two-gap-scale crossing, $g$, $\wm(g)$ & Sec.~\ref{sec:hardware} & Eqs.~\eqref{eq:gmh}--\eqref{eq:wmin}, Tabs.~\ref{tab:measured}--\ref{tab:twoscales}\\
Two-level nonmonotonic annealing & Sec.~\ref{sec:speed} & Fig.~\ref{fig:law}, Tabs.~\ref{tab:floor}--\ref{tab:speed}\\
Third-level contact (article only) & Sec.~\ref{sec:boundary} & Eq.~\eqref{eq:geo}, Tab.~\ref{tab:geo}\\
Instanton exponent ($h\le 0.35$--$1$) & Sec.~\ref{sec:results} & Eq.~\eqref{eq:SE}, Figs.~\ref{fig:slope}--\ref{fig:collective}\\
Zero-point decay \& single-KPO WKB & Secs.~\ref{sec:llharm}--\ref{sec:uniform} & Eqs.~\eqref{eq:LL}, \eqref{eq:uni}, Tabs.~\ref{tab:ll}--\ref{tab:unidyn}\\
Two-saddle Kerr-cat interference & Sec.~\ref{sec:twosaddles} & Eq.~\eqref{eq:ring}, Fig.~\ref{fig:ring}\\
Path-uniform ($2\%$) \& two-flip $\Delta_2$ & Sec.~\ref{sec:path} & Eqs.~\eqref{eq:path}--\eqref{eq:second}\\
Prefactor classes \& hybrid cluster & Secs.~\ref{sec:absolute}--\ref{sec:level} & Eqs.~\eqref{eq:Hhyb}, \eqref{eq:eps}, Tabs.~\ref{tab:p2}--\ref{tab:six}\\
Landscape sweep prediction (687 runs) & Secs.~\ref{sec:zero}--\ref{sec:seven} & Eq.~\eqref{eq:zero}, Tabs.~\ref{tab:zero}--\ref{tab:two}\\
8-config.\ leakage network (article only) & Sec.~\ref{sec:network} & $\delta$, Tab.~\ref{tab:net}\\
Photon loss \& device trajectories & Sec.~\ref{sec:lossall} & Eqs.~\eqref{eq:Gamma}--\eqref{eq:contract}, Tabs.~\ref{tab:loss}--\ref{tab:device}\\
Classical census ($n=6$--$12$) & App.~\ref{app:census} & Tab.~\ref{tab:census}\\
\end{tabular}
\end{ruledtabular}
\end{table*}

\section{Model, classical landscape and exact data}
\label{sec:theory}

\subsection{Network and classical Hamiltonian}

We use the setting of Refs.~\cite{Goto2016SciRep,Companion}. In the frame rotating at half the pump frequency,
\begin{align}
\hat H ={}& \sum_{i=1}^{n}\Big[\tilde\Delta_i\hat a_i^\dagger\hat a_i+\frac{Kh}{2}\hat a_i^{\dagger2}\hat a_i^{2}-\frac p2\big(\hat a_i^2+\hat a_i^{\dagger2}\big)\Big]\nonumber\\
&-\xi_0\sum_{i\ne j}J_{ij}\hat a_i^\dagger\hat a_j,
\label{eq:H}
\end{align}
with $K=1$, $\xi_0=0.5$, $J_{ij}$ uniform in $[-1,1]$, and detunings $\Delta_i=\xi_0\sum_j|J_{ij}|$. We use the Weyl family of Ref.~\cite{Companion}, $\tilde\Delta_i=\Delta_i+Kh$, for which the classical Hamiltonian below does not depend on $h$. With $\hat z_i=\sqrt h\,\hat a_i=\hat x_i+i\hat y_i$ one has $[\hat x_i,\hat y_j]=i(h/2)\delta_{ij}$ and $h\hat H=\Hcl(\hat{\bm x},\hat{\bm y})+\mathrm{const}$ with the Weyl symbol
\begin{align}
\Hcl={}&\sum_i\Big[\Delta_i(x_i^2+y_i^2)+\frac K2(x_i^2+y_i^2)^2-p(x_i^2-y_i^2)\Big]\nonumber\\
&-\xi_0(\bm x\cdot J\bm x+\bm y\cdot J\bm y),
\label{eq:Hcl}
\end{align}
which does not depend on $h$. Its flow is the classical KPO network; SB is obtained from it by further changes of the equations of motion~\cite{Goto2019SciAdv,Goto2021SciAdv}. The coordinates $\bm x$ are canonically conjugate to $\bm y$ with $\hbar_{\mathrm{eff}}=h/2$. On the real section $\bm y=0$, $\Hcl$ reduces to the potential
\begin{equation}
V(\bm x;p)=\sum_i\Big[(\Delta_i-p)x_i^2+\frac K2x_i^4\Big]-\xi_0\,\bm x\cdot J\bm x,
\label{eq:V}
\end{equation}
whose local minima with sign pattern $\bm s$ form the configuration branches of Ref.~\cite{Companion}. On a crossing instance, the branch of a configuration $A$ is lowest below $\pc$ and the branch of the ground configuration $B$ is lowest above it. The $\dH$ oscillators whose signs differ between $A$ and $B$, with the global sign inversion chosen to make $\dH$ smallest, are the \emph{flipped} oscillators; the others are \emph{spectators}.

\subsection{Phase-space instanton}

Tunneling between the minima $\bm x_A$ and $\bm x_B$ of $V$ at fixed energy $E$ is described by trajectories on the energy surface continued to imaginary momentum, $\bm y=i\bm\eta$~\cite{BanksBenderWu1973,Coleman1977,Marthaler2007PRA}. The tunneling amplitude is $\propto\exp(-\SE/\hbar_{\mathrm{eff}})=\exp(-2\SE/h)$ with the Euclidean action
\begin{equation}
\SE=\min_{\mathcal C:\,\bm x_A\to\bm x_B}\int_{\mathcal C}\bm\eta\cdot d\bm x,\qquad \Hcl(\bm x,i\bm\eta)=E .
\label{eq:SE}
\end{equation}
Writing $\Hcl(\bm x,i\bm\eta)=V(\bm x)-G(\bm x,\bm\eta)$ defines the kinetic function
\begin{equation}
\begin{aligned}
G(\bm x,\bm\eta)&=\bm\eta\cdot M(\bm x)\,\bm\eta-\frac K2\sum_i\eta_i^4,\\
M&=\mathrm{diag}(\Delta_i+p+Kx_i^2)-\xi_0J,
\end{aligned}
\label{eq:G}
\end{equation}
where $M$ is positive definite for $p>0$. The kinetic term depends on position through the ``mass'' matrix $M(\bm x)$ and contains the Kerr term $-\tfrac K2\eta^4$; both distinguish the KPO from a particle in a potential, although the Kerr term changes the action by only a few percent at the crossings studied here (Sec.~\ref{sec:ablation}). For each step $d\bm x$ at $\bm x$ the local action is the support function
\begin{equation}
\sigma(\bm x,d\bm x)=\max\{\bm\eta\cdot d\bm x:\ G(\bm x,\bm\eta)=V(\bm x)-E\},
\label{eq:sigma}
\end{equation}
taken on the branch connected to $\bm\eta=0$, and $\sigma=0$ where $V\le E$. For quadratic $G$ this is the Jacobi metric, $\sigma=\sqrt{(V-E)\,d\bm x\cdot M^{-1}d\bm x}$. For a single resonant cat ($n=1$, $\Delta_1=0$) Eq.~\eqref{eq:SE} gives $\SE=x_0^2=p/K$ exactly, i.e.\ the known splitting $\propto\exp(-2|\alpha|^2)$ with $|\alpha|^2=x_0^2/h$~\cite{Puri2017npjQI,Marthaler2007PRA}.

The exponent of the empirical law $\ln\Dmin=c-S/h$ of Ref.~\cite{Companion} is therefore $S=2\SE$. We use $E=\max(E_A,E_B)$: the classically allowed part of the lower well contributes no action, and the choice affects only subleading terms. At $\pc$ the two minima are degenerate and $\Sp\equiv2\SE(\pc)$ is a single number per instance. At finite $h$ the avoided crossing is at $\ps(h)\neq\pc$, and the relevant action is $\SE(\ps)$, evaluated between the two branch minima at the measured or predicted $\ps$.

\subsection{Harmonic zero-point levels}
\label{sec:zptheory}

Expanding $\hat H$ to second order around a minimum gives quantum levels $E/h+Z$ with the zero-point energy $Z=\tfrac12\sum_k\omega_k$, $\omega_k^2$ the eigenvalues of $A_xA_y$ with $A_x=\tfrac12\nabla^2V$ and $A_y=M$. The quantum crossing of the two configuration levels is then at
\begin{equation}
E_A(\pzp)-E_B(\pzp)+h\,[Z_A(\pzp)-Z_B(\pzp)]=0,
\label{eq:pzp}
\end{equation}
followed continuously from $\pc$ at $h=0$. For small $h$, $\pzp-\pc\approx h(Z_B-Z_A)/\partial_p(E_A-E_B)$, the finite-$h$ shift of the crossing to larger pump found in Ref.~\cite{Companion}. We write $Y=2\SE(\ps)/h$ for the exponent at the measured crossing and $Y_{\mathrm{ZP}}=2\SE(\pzp)/h$ for the fully classical one.

\subsection{Instances, exact computations and notation}
\label{sec:instances}

The four-oscillator networks are a set of 1000 instances (G4) drawn as above, of which 54 have a crossing of two configuration branches. We call these the crossing instances and study them at $h=1$, $0.7$ and $0.5$, and at smaller $h$ for the tests of Sec.~\ref{sec:results}. Six-oscillator sets use couplings $J_{ij}\sqrt{3/(n-1)}$, which keeps the crossing pumps in the same range (Sec.~\ref{sec:data}). A crossing is called \emph{deep} if $\Sp\ge1$ and \emph{shallow} otherwise; unless stated, the statistics below refer to deep crossings. All exact quantities, gaps, the two lowest states and their matrix elements, and closed-system sweeps, are computed in the even-parity sector, the sector reached from the vacuum, in a truncated Fock space whose cutoff keeps the population of the highest levels below $10^{-4}$ (Sec.~\ref{sec:data}, Appendices~\ref{app:locator} and \ref{app:gmh}). Table~\ref{tab:notation} collects the symbols used for pumps, gaps and the parameters of a crossing.

\begin{table}[htbp]
\caption{Notation.}
\label{tab:notation}
\begin{ruledtabular}
\begin{tabular}{ll}
$\pc$ & classical crossing of the branches $A$, $B$\\
$\pzp$ & zero-point crossing, Eq.~\eqref{eq:pzp}\\
$\pd$ & diabatic crossing, $\varepsilon(\pd)=0$\\
$\ps$ & pump of the minimum gap\\
$p_{\mathrm f}$ & final pump of a sweep ($p_{\mathrm f}=7$)\\
$\Delta_i$, $\Delta_1$ & detuning of oscillator $i$; of a single oscillator\\
$\varepsilon$, $\Dc$ & level difference, coupling, Eq.~\eqref{eq:gmh}\\
$\Delta_{\mathrm d}$, $v$, $\kappa$ & $\Dc$, $|\partial_p\varepsilon|$, $-\partial_p\ln\Dc$ at $\pd$\\
$\Dmin$, $v_{\mathrm{LZ}}$ & minimum gap, curvature slope there, Eq.~\eqref{eq:W}\\
$\Delta_{\mathrm{LL}}$ & semiclassical coupling, Eq.~\eqref{eq:LL}\\
$\Delta_{\mathrm u}$ & single-flip coupling, Eqs.~\eqref{eq:uni}, \eqref{eq:Du}\\
$\Delta_{\mathrm{path}}$ & the same on the path of the network, Eq.~\eqref{eq:path}\\
$\Delta_2$ & two-flip coupling in second order, Eq.~\eqref{eq:second}\\
$\Delta_{\mathrm{hyb}}$, $\Delta_{\mathrm t}$ & hybrid gap; along the pump, Secs.~\ref{sec:hybrid}, \ref{sec:zero}\\
$\SE$, $\Sp$ & action, Eq.~\eqref{eq:SE}; $2\SE(\pc)$\\
$\dH$ & number of flipped oscillators\\
$g$, $r$, $\wm$ & Eqs.~\eqref{eq:g}, \eqref{eq:rg}, \eqref{eq:wmin}\\
$T$, $T_\times$, $\Lambda$ & sweep time; $vp_{\mathrm f}/\Delta_{\mathrm d}^2$; $T/T_\times$\\
$\gamma$, $P_\infty$ & photon loss rate; common value, Eq.~\eqref{eq:contract}\\
\end{tabular}
\end{ruledtabular}
\end{table}

\section{The two curves of a crossing}
\label{sec:hardware}

Superconducting KPOs operate at $h\approx0.5$--$1$. There the gap between the two lowest even levels is not a symmetric hyperbola around its minimum, the zero-point estimate $\pzp$ of Eq.~\eqref{eq:pzp} misses the position $\ps$ of the minimum by $0.2$--$2$ pump units, and $\ln\Dmin$ does not follow the instanton exponent (Secs.~\ref{sec:expo_h1} and \ref{sec:pstar}). These discrepancies arise because the minimum gap is a derived quantity. This section resolves the gap into the level difference and the tunnel coupling of the two configurations, at every pump and without an assumed form (Sec.~\ref{sec:measured}), and shows that the pair of curves is summarized by an exponentially decaying coupling, whose single shape parameter $g$ fixes the minimum gap and the state of the network ahead of the crossing in closed form (Sec.~\ref{sec:twoscales}).

\subsection{Level difference and tunnel coupling of the exact network}
\label{sec:measured}

\begin{figure*}[tp]
\centering
\includegraphics[width=\textwidth]{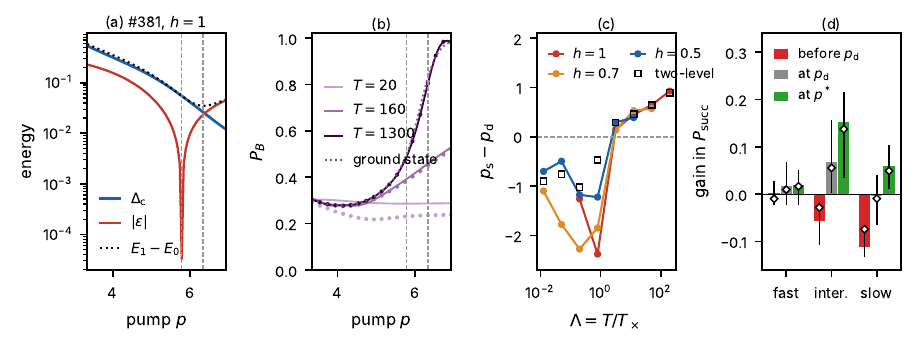}
\caption{Measured curves of a crossing and the dynamics they produce. (a) Coupling $\Dc(p)$, level difference $|\varepsilon(p)|$ and gap $E_1-E_0$ of instance \#381 at $h=1$ (single flip, $\Sp=4.7$; Table~\ref{tab:gd}), from Eq.~\eqref{eq:gmh}; dashed verticals: $\pd=5.79$ and $\ps=6.34$, with $\Dc(\pd)=0.055$ and $\Dmin=0.035$. (b) Population of $B$ in the same instance along exact stopped sweeps from the vacuum (points) and in the two-level problem with the measured curves (lines) at $T=20$, $160$ and $1300$ (success $0.24$, $0.53$, $0.98$; two-level $0.29$, $0.53$, $0.98$; at $T=20$ part of the population has left the two levels, Sec.~\ref{sec:regimes}); dotted: weight of $B$ in the instantaneous ground state. (c) Settling pump $p_{\mathrm s}$ of the population of $B$ relative to $\pd$ against $\Lambda=T/T_\times$, separately for $h=1$, $0.7$ and $0.5$ (medians per bin of the exact runs, $n=4$, $\Sp\ge1$; squares: two-level problem, all $h$). (d) Gain of the three window schedules of Sec.~\ref{sec:windows} over the linear sweep of the same $T$, by speed class of the linear sweep: medians (bars) and quartiles (whiskers) of the exact runs, and medians of the two-level problem (diamonds).}
\label{fig:core}
\end{figure*}

Let $F$ be the flipped oscillators and $s_i$ the signs of configuration $A$. The operator
\begin{equation}
\hat C=\Big(\sum_{i\in F}s_i\hat x_i\Big)\Big(\sum_{k\notin F}s_k\hat x_k\Big),
\label{eq:C}
\end{equation}
with $\hat x_i$ the quadrature of Sec.~\ref{sec:theory}, measures the relative sign of the flipped and the unflipped oscillators; it is even under the global parity, positive in $A$ and negative in $B$. In the span of the two lowest even eigenstates $|E_0\rangle$, $|E_1\rangle$ we take as configuration states the eigenvectors $|A\rangle$ ($C>0$) and $|B\rangle$ ($C<0$) of the projected $\hat C$, the generalized Mulliken--Hush construction of electron-transfer theory~\cite{CaveNewton1996}, and define
\begin{equation}
\varepsilon(p)=\langle A|\hat H|A\rangle-\langle B|\hat H|B\rangle,\qquad \Dc(p)=2|\langle A|\hat H|B\rangle|,
\label{eq:gmh}
\end{equation}
so that $\varepsilon^2+\Dc^2=(E_1-E_0)^2$ holds identically and no form of either curve is assumed. The diabatic crossing $\pd$ is the root of $\varepsilon$. For the 157 crossings of the annealing runs of Sec.~\ref{sec:speed} we computed the two lowest even states on pump grids (Appendix~\ref{app:gmh}). The pump grids run from $\pd-2.5$ to $\ps+2$ in steps of $0.05$ for four oscillators and from $\pd-2$ to $\ps+1$ in steps of $0.1$ for six. For 145 crossings the two configurations are identified and the span contains both ($C$ of opposite signs) over the whole grid. On the 108 crossings summarized in Table~\ref{tab:measured} (102 at $n=4$, among them 53 of the 55 deep four-oscillator crossings of the annealing runs, and six at $n=6$), the minimum of $E_1-E_0$ on the grid exceeds the independently computed $\Dmin$ by a median $3\times10^{-4}$, the grid effect, and $\pd$ agrees with the diabatic crossing of the fit of Sec.~\ref{sec:twoscales} to $0.04$--$0.08$. Table~\ref{tab:measured} summarizes the measured curves, and Fig.~\ref{fig:core}(a) shows one of them.

\begin{table*}[tp]
\caption{The two gap scales measured with Eq.~\eqref{eq:gmh}, medians per group ($n=4$ rows with $h$: $\Sp\ge1$): displacement of the minimum gap from the measured diabatic crossing; excess of the coupling at the crossing over the minimum gap (in parentheses: from the fit~\eqref{eq:expo}); decay rate $-d\ln\Dc/dp$ averaged over $[\pd-1.5,\pd-0.5]$, at $\pd$, and over $[\pd+0.5,\pd+1.5]$; within-crossing slope of $\ln\Dc(p)$ on $-2\SE(p)/h$ over $\pd\pm1.5$; ratio $|\varepsilon|/\Dc$ one pump unit below the crossing; level slope $|\partial_p\varepsilon|$ at $\pd$ (fit $v$; Hellmann--Feynman slope of the branch minima).}
\label{tab:measured}
\begin{ruledtabular}
\small
\begin{tabular}{lcccccccccc}
set & pts & $\ps-\pd$ & $\ln\frac{\Dc(\pd)}{\Dmin}$ & before & at $\pd$ & after & $\frac{2\partial_p\SE}{h}$ & slope & $\frac{|\varepsilon|}{\Dc}(\pd-1)$ & $|\partial_p\varepsilon|$ (fit; HF)\\
\hline
$n=4$, $h=1$ & 18 & $+0.80$ & $+0.84$ ($+0.78$) & $0.89$ & $1.13$ & $1.33$ & $1.79$ & $0.58$ & $0.16$ & $0.077$ ($0.057$; $0.048$)\\
$n=4$, $h=0.7$ & 19 & $+0.45$ & $+0.66$ ($+0.46$) & $1.15$ & $1.86$ & $2.05$ & $2.53$ & $0.64$ & $0.13$ & $0.088$ ($0.083$; $0.068$)\\
$n=4$, $h=0.5$ & 16 & $+0.24$ & $+0.34$ ($+0.25$) & $1.44$ & $2.51$ & $3.02$ & $3.45$ & $0.66$ & $0.17$ & $0.100$ ($0.107$; $0.093$)\\
$n=6$, $h=1$ & 6 & $+0.47$ & $+0.38$ ($+0.32$) & $1.13$ & $1.65$ & $2.18$ & $3.44$ & $0.58$ & $0.16$ & $0.113$ ($0.152$; $0.087$)\\
$n=4$, $\Sp<1$ & 49 & $+0.67$ & $+0.45$ ($+0.58$) & $0.70$ & $1.05$ & $1.81$ & $2.35$ & $0.53$ & $0.33$ & $0.221$ ($0.173$; $0.155$)\\
\end{tabular}
\end{ruledtabular}
\end{table*}

Three properties of a crossing follow. First, the two configurations are not distinct below the crossing. The coupling exceeds the level difference over a wide pump range: one pump unit before $\pd$, $|\varepsilon|/\Dc$ is a median $0.13$--$0.17$ for the deep crossings at every $h$ and at six oscillators, and $0.33$ for the shallow ones. Below the crossing the ground state is a strong superposition of $A$ and $B$ [Fig.~\ref{fig:core}(b), dotted], not a localized configuration that the coupling perturbs.

Second, the coupling decays through the whole crossing region, and faster above $\pd$ than below it (Table~\ref{tab:measured}), while the level difference grows slowly. The minimum of $E_1-E_0$ lies $0.24$--$0.80$ above $\pd$, and the coupling at the crossing exceeds the minimum gap by $e^{0.34}$--$e^{0.84}$. The exponential form of Sec.~\ref{sec:twoscales}, fitted to the gap curve alone, reproduces these values to $0.06$--$0.2$ in the logarithm; it is a faithful summary of the two scales, while the measured curves resolve the region below the crossing, where the gap is dominated by $\Dc$ and $\varepsilon$ cannot be read off it.

Third, the decay is not the instanton decay. At fixed $h$, $\ln\Dc(p)$ against $-2\SE(p)/h$ has a within-crossing slope of $0.58$--$0.66$, not $1$: the coupling decays at about $0.6$ of $2\partial_p\SE/h$ (the slope rises from $0.4$--$0.5$ below the crossing to $0.7$--$0.8$ above it). Section~\ref{sec:llzpe} shows that this is the decay of tunneling at the zero-point energy rather than at the bottom of the wells. The exponent of Sec.~\ref{sec:results} concerns the dependence on $h$ at fixed classical geometry, and there it holds, also for the coupling at the crossing at $h\ge0.5$ (Sec.~\ref{sec:expo_h1}); the pump dependence along one crossing mixes exponent and prefactor. This is also why the fitted $\kappa$ is about half of $2\partial_p\SE/h$ (Sec.~\ref{sec:twoscales}).

\subsection{The exponential crossing and its parameter \texorpdfstring{$g$}{g}}
\label{sec:twoscales}

Around the crossing the measured curves are close to a level difference that is linear in the pump and a coupling that decays exponentially, $\varepsilon=v(p-\pd)$ and $\Dc=\Delta_{\mathrm d}e^{-\kappa(p-\pd)}$, for which the gap is
\begin{equation}
\Delta(p)^2=v^2(p-p_{\mathrm d})^2+\Delta_{\mathrm d}^2\,e^{-2\kappa(p-p_{\mathrm d})} .
\label{eq:expo}
\end{equation}
Two-level crossings with couplings that vary along the sweep are familiar from atomic collisions, from the exponential coupling of the Demkov model to finite coupling durations~\cite{Demkov1964,NikitinUmanskii1984,VitanovGarraway1996}. In the KPO network the form has a simple origin: the coupling is a tunnel amplitude, whose exponent grows linearly with the pump (Secs.~\ref{sec:results} and \ref{sec:llzpe}), while the two configurations differ little in photon number, so that their levels run nearly parallel ($v=0.02$--$0.4$). The shape of the crossing depends on one number,
\begin{equation}
g=\frac{\kappa\Delta_{\mathrm d}}{v},
\label{eq:g}
\end{equation}
the pump range $\Delta_{\mathrm d}/v$ over which the level difference grows to the coupling at the crossing, divided by the length $1/\kappa$ over which the coupling decays. For $g\to0$ the coupling is constant across the crossing and Eq.~\eqref{eq:expo} is the Landau--Zener form; at finite $g$, Eq.~\eqref{eq:expo} defines a \emph{two-gap-scale crossing} whose three main properties follow in closed form as functions of $g$.

\emph{The minimum gap.} The minimum of Eq.~\eqref{eq:expo} follows in closed form. Setting $d\Delta^2/dp=0$ gives $2\kappa s\,e^{2\kappa s}=2g^2$ for $s=p-\pd$, so that
\begin{align}
\ps-\pd&=\frac{W}{2\kappa},\qquad v_{\mathrm{LZ}}=v\sqrt{1+W},\nonumber\\
\ln\frac{\Delta_{\mathrm d}}{\Dmin}&=\frac W2-\frac12\ln\Big(1+\frac W2\Big),
\label{eq:W}
\end{align}
with $W=W(2g^2)$ the principal branch of the Lambert function and $v_{\mathrm{LZ}}^2=\tfrac12\,d^2\Delta^2/dp^2$ at the minimum the curvature slope of Sec.~\ref{sec:regimes}. The shape of the minimum, its distance from the crossing in units of the decay length $1/\kappa$, the excess of the coupling over the minimum gap and the ratio $v_{\mathrm{LZ}}/v$, depends on $g$ alone; for $g\ll1$, $W\approx2g^2$ and the minimum returns to the crossing, the Landau--Zener limit.

\emph{The adiabatic exponent.} The local Landau--Zener approximation for a slow sweep uses the minimum gap and the curvature of the squared gap at its minimum; the failure exponent is $\pi\Dmin^2/(2v_{\mathrm{LZ}}\dot p)$ (Sec.~\ref{sec:regimes}). By Eq.~\eqref{eq:W},
\begin{equation}
\frac{\Dmin^2}{v_{\mathrm{LZ}}}=r(g)\,\frac{\Delta_{\mathrm d}^2}{v},\qquad r(g)=\frac{(1+W/2)\,e^{-W}}{\sqrt{1+W}},
\label{eq:rg}
\end{equation}
so the exponent is that of a Landau--Zener crossing with the coupling $\Delta_{\mathrm d}$ and the slope $v$, reduced by a factor that depends on $g$ alone: $r=0.86$, $0.45$, $0.31$, $0.19$ and $0.11$ at $g=0.3$, $1$, $1.5$, $2.3$ and $3.7$.

Equation~\eqref{eq:rg} is built from the minimum gap and its curvature. The leading adiabatic exponent of the exponential crossing is obtained from the complex zero of the gap~\cite{Dykhne1962,DavisPechukas1976}, which for Eq.~\eqref{eq:expo} lies at $\kappa(p-\pd)=W(ig)$, the zero nearest to the real axis. For the sweep $p=p_{\mathrm f}t/T$ it gives $-\ln P_{\mathrm{fail}}=\tfrac\pi2\,r_{\mathrm D}(g)\,\Delta_{\mathrm d}^2T/(vp_{\mathrm f})$ with
\begin{equation}
r_{\mathrm D}(g)=\frac{4}{\pi g^2}\,\mathrm{Im}\int_0^{W(ig)}\sqrt{s^2+g^2e^{-2s}}\;ds .
\label{eq:rD}
\end{equation}
The ratio $r_{\mathrm D}/r$ is $1.000$, $1.005$, $1.002$, $0.998$, $0.985$ and $0.961$ at $g=0.1$, $1$, $1.5$, $2$, $3.7$ and $8$ (Appendix~\ref{app:gmh}). The Landau--Zener exponent of the minimum gap and its curvature is therefore the adiabatic exponent of the exponential crossing to $0.5\%$ for $g\le2$ and to $1.6\%$ at the median $g$ of $h=1$; at $g=8$ it is $4\%$ too large.

\emph{Ahead of the crossing: the mixing floor.} The same form determines how separate the two configurations are before they cross. The weight of $B$ in the lower state of $H=\tfrac12(\varepsilon\sigma_z+\Dc\sigma_x)$ is $w_B=\tfrac12[1-|\varepsilon|/(\varepsilon^2+\Dc^2)^{1/2}]$ for $p<\pd$. With $y=\kappa(p-\pd)$ the ratio $|\varepsilon|/\Dc=|y|e^{y}/g$ has its maximum, $1/(eg)$, at $y=-1$. The weight of $B$ therefore never falls below the \emph{mixing floor}
\begin{equation}
\wm(g)=\frac12\Big[1-\big(1+e^2g^2\big)^{-1/2}\Big]
\label{eq:wmin}
\end{equation}
at $\pd-1/\kappa$ and returns toward $\tfrac12$ on both sides: toward $\pd$ because the level difference vanishes, toward lower pumps because the coupling grows faster than the level difference. For $g\ll1$, $\wm\approx(eg/2)^2$; at $\pd-1/\kappa$ the ground state is then the configuration $A$, and a sweep meets the crossing as a Landau--Zener problem. For $g\gtrsim1$ the two configurations stay strongly mixed ahead of the crossing, with $\wm=0.33$ at $g=1$ and $0.45$ at $g=3.7$.

\emph{Fit to the gap curve.} Equation~\eqref{eq:expo} can be fitted to an exact gap curve alone, without the construction of Sec.~\ref{sec:measured}. Of the exact curves of this paper (225 for $n=4$ at seven values of $h$, 23 for $n=6$), 215 have enough points within $|p-\ps|\le1.5$ (193 and 22), and we fitted them there with Eq.~\eqref{eq:expo} and with the Landau--Zener form $\Delta^2=v^2(p-p_{\mathrm d})^2+\Delta_0^2$. On the 170 curves at $h\ge0.5$ the residual of Eq.~\eqref{eq:expo} in $\ln\Delta$ is a median $0.14$ of the Landau--Zener residual, and at $h=1$ it is $0.008$ against $0.103$. Table~\ref{tab:twoscales} summarizes the fitted parameters and residuals; the fitted $p_{\mathrm d}$ and $\Delta_{\mathrm d}$ agree with the measured diabatic crossing and the measured coupling there (Sec.~\ref{sec:measured}).

\begin{table*}[tp]
\caption{Exact gap curves fitted with Eq.~\eqref{eq:expo}: median displacement of the minimum from the diabatic crossing, median excess of the coupling at the crossing over the minimum gap, median rms residual in $\ln\Delta$ for Eq.~\eqref{eq:expo} and for the Landau--Zener form, and the median error of the zero-point estimate with respect to the minimum and to the diabatic crossing ($n=4$ and $6$ together, $n=4$ only for $h\le0.35$).}
\label{tab:twoscales}
\begin{ruledtabular}
\begin{tabular}{lcccccc}
$h$ & curves & $\ps-p_{\mathrm d}$ & $\ln(\Delta_{\mathrm d}/\Dmin)$ & rms Eq.~\eqref{eq:expo} / LZ & $|\pzp-\ps|$ & $|\pzp-p_{\mathrm d}|$\\
\hline
1 & 60 & $+1.14$ & $+0.88$ & $0.008$ / $0.103$ & $1.96$ & $0.71$\\
0.7 & 57 & $+0.62$ & $+0.52$ & $0.019$ / $0.152$ & $1.14$ & $0.51$\\
0.5 & 53 & $+0.27$ & $+0.31$ & $0.031$ / $0.171$ & $0.70$ & $0.35$\\
0.35 & 12 & $+0.26$ & $+0.54$ & $0.033$ / $0.223$ & $0.47$ & $0.23$\\
0.25 & 12 & $+0.11$ & $+0.34$ & $0.032$ / $0.200$ & $0.27$ & $0.16$\\
0.18 & 11 & $+0.09$ & $+0.17$ & $0.031$ / $0.166$ & $0.13$ & $0.09$\\
0.12 & 10 & $+0.05$ & $+0.09$ & $0.025$ / $0.179$ & $0.06$ & $0.04$\\
\end{tabular}
\end{ruledtabular}
\end{table*}

\emph{Displacement in the exact networks.} The minimum of the adiabatic gap lies above the diabatic crossing, by a median $1.14$ at $h=1$ and up to $3.7$ (all curves, shallow crossings and six oscillators included; $0.80$ on the 18 four-oscillator crossings with $\Sp\ge1$ of Table~\ref{tab:measured}), because the coupling keeps decaying after the levels have crossed while the branch energies, nearly parallel in $p$ ($v=0.02$--$0.4$), separate slowly; at the minimum the two contributions to $d\Delta^2/dp$ balance. The minimum gap therefore underestimates the coupling at the crossing, by $e^{0.9}$ at $h=1$ (instance \#29: $\Dmin=0.027$, $\Delta_{\mathrm d}=0.14$), and more than half of the error of $\pzp$ at $h\ge0.5$ is this displacement, not an error of the zero-point estimate: against $p_{\mathrm d}$ its median error at $h=1$ is $0.71$ instead of $1.96$.

\emph{Closed forms on the measured curves.} With $v=|\partial_p\varepsilon(\pd)|$, $\Delta_{\mathrm d}=\Dc(\pd)$ and $\kappa$ the local decay rate at $\pd$, Eq.~\eqref{eq:W} gives $\ps-\pd$ as $0.77$, $0.53$, $0.24$ and $0.46$ in median against the measured $0.80$, $0.45$, $0.24$ and $0.47$ ($n=4$ at $h=1$, $0.7$, $0.5$; $n=6$). The per-crossing errors are a median $0.05$, $0.02$, $0.02$ and $0.03$, with correlations $0.96$, $0.98$, $0.99$ and $0.94$. For $\ln(\Delta_{\mathrm d}/\Dmin)$ it gives $0.73$, $0.52$, $0.36$ and $0.35$ against $0.84$, $0.66$, $0.34$ and $0.38$; the residual comes from the curvature of $\varepsilon$ and the change of $\kappa$ across the crossing.

\begin{figure*}[tp]
\centering
\includegraphics[width=\textwidth]{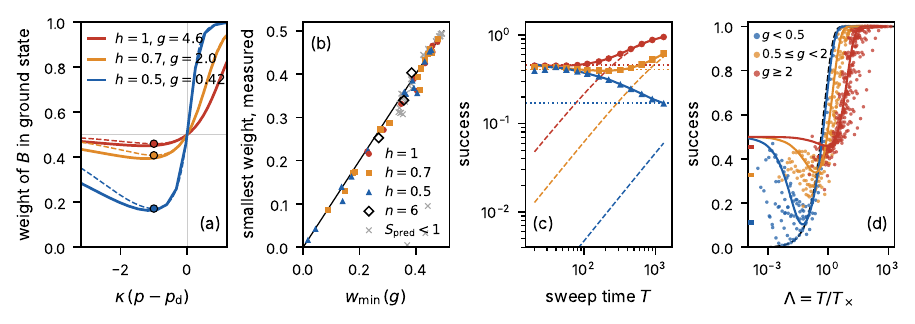}
\caption{Mixing floor ahead of a two-gap-scale crossing and two-level nonmonotonic annealing. (a) Share of configuration $B$ in the lower state as a function of $\kappa(p-\pd)$ for instance \#29 (two flips) at $h=1$, $0.7$ and $0.5$: from the measured curves (solid) and for the exponential form~\eqref{eq:expo} with the measured $g$ (dashed); dots: mixing floor $\wm(g)$ of Eq.~\eqref{eq:wmin}. (b) Smallest weight of $B$ in $[\pd-1.5,\pd]$ on the measured curves against $\wm(g)$, for all crossings on which it lies inside the window. (c) Exact linear sweeps of \#29 started in the vacuum: success as a function of $T$ (symbols), with the result of the two-level problem built on the measured curves (solid lines), the value $\wm(g)$ (dotted) and the Landau--Zener expression for the exact minimum gap and its curvature slope (dashed). (d) Success of all exact linear sweeps of the four-oscillator crossings with $\Sp\ge1$ against $\Lambda=T/T_\times$, in three classes of $g$ (points); canonical function $F(\Lambda,g)$ of the exponential crossing for $g=0.3$, $1$ and $4$ (lines), with $\wm(g)$ marked at the left edge; dashed: Landau--Zener formula with the coupling at the crossing, $1-e^{-\pi\Lambda/2}$. The Letter~\cite{Letter} shows the single-flip instance \#771.}
\label{fig:floor}
\end{figure*}

\emph{Weight ahead of the crossing on the measured curves.} Equation~\eqref{eq:wmin} holds on the measured curves [Fig.~\ref{fig:floor}(a,b)]. The minimum of $w_B$ computed from the measured $\varepsilon$ and $\Dc$ was sought in $[\pd-1.5,\pd]$, above the third-level contact of Sec.~\ref{sec:boundary} where there is one. It lies inside this window on 39 of the 54 four-oscillator crossings with $\Sp\ge1$ and on three of the five six-oscillator crossings with a complete window. On these 42 crossings the measured minimum differs from Eq.~\eqref{eq:wmin}, evaluated with $v$, $\kappa$ and $\Delta_{\mathrm d}$ at $\pd$, by a median $0.006$ (90\% within $0.024$; correlation $0.994$), and its position differs from $\pd-1/\kappa$ by a median $0.06$. On the 15 other four-oscillator crossings, nine of them at $h=1$ and all with $g\ge1.4$, the weight is still decreasing at the lower edge of the window: there the coupling grows more slowly below the crossing than the exponential (Table~\ref{tab:measured}, columns ``before'' and ``at $\pd$''). Shallow crossings ($\Sp<1$) have the minimum inside the window on 36 of 76, with the same median deviation of $0.006$. The mixing at $\pd-1/\kappa$ occurs after the bifurcation. On all 42 crossings both configurations are minima of $V$ at that pump, joined by a tunneling path whose well-bottom exponent $2\SE/h$ is $2.7$--$12.7$ (median $6.5$); the weight of $B$ is that of a tunnel-coupled pair of formed wells, and the range in which the oscillators are still bifurcating lies below it (Sec.~\ref{sec:boundary}).

The constant $v$ and $\kappa$ are the limitation of Eq.~\eqref{eq:expo}. The fitted $v$ exceeds the Hellmann--Feynman slope $|\sum_i x_{B,i}^2-\sum_i x_{A,i}^2|/h$ of the two branch minima by a median 25\%, and the fitted $\kappa$ is about half of $2\partial_p\SE/h$ at every $h$, including $h=0.12$ where the exponent is established to a few percent; the constants absorb the curvature of the level difference and, at small $h$, the decaying term is visible only over a narrow window. For this reason Secs.~\ref{sec:locator} and \ref{sec:zero} use the full $p$ dependence of the classical quantities rather than Eq.~\eqref{eq:expo}. The dynamics of Sec.~\ref{sec:speed} likewise uses the measured curves.

\emph{Values of $g$.} With $v=|\partial_p\varepsilon(\pd)|$, $\Delta_{\mathrm d}=\Dc(\pd)$ and $\kappa$ the local decay rate at $\pd$, the median $g$ of the four-oscillator crossings with $\Sp\ge1$ is $3.7$, $2.3$ and $1.5$ at $h=1$, $0.7$ and $0.5$ ($g>1$ for 89\%, 68\% and 62\% of them), and $1.6$ at six oscillators. The corresponding medians of $\wm(g)$ are $0.45$, $0.42$ and $0.38$. The decay of the coupling across the crossing matters most at the largest $h$, and $g$ falls toward the Landau--Zener limit as $h\to0$, because $\Delta_{\mathrm d}$ vanishes exponentially while $\kappa/v$ changes little; the two-flip network of Fig.~\ref{fig:floor} has $g=4.6$, $2.0$ and $0.42$ at $h=1$, $0.7$ and $0.5$. Within a given $h$, $g$ decreases with the depth of the crossing. Its median is $4.0$, $4.4$ and $1.4$ at $h=1$ for $\Sp$ in $[1,2)$, $[2,4)$ and above $4$, $3.7$, $2.5$ and $0.45$ at $h=0.7$, and $2.7$, $0.92$ and $0.39$ at $h=0.5$ (eight, six and two to five crossings per class; rank correlation of $g$ with $\Sp$ $-0.36$, $-0.54$ and $-0.75$). The seven six-oscillator crossings with a ladder of sweeps lie in the same range, with $g=0.9$--$8.6$ for the five with $\Sp<2$ and $0.70$ and $1.2$ for the two with $\Sp>5$. The dependence on depth is that of $\Delta_{\mathrm d}$ (rank correlation of $\ln\Delta_{\mathrm d}$ with $\Sp$ between $-0.86$ and $-0.97$ in the four groups); the data show no separate dependence on the number of oscillators.

\section{Annealing through a crossing}
\label{sec:speed}

The static curves of Sec.~\ref{sec:hardware} contain the dynamics. Swept from the vacuum, the network is the two-level problem with its two measured curves (Sec.~\ref{sec:tls}), up to a boundary near the bifurcation (Sec.~\ref{sec:boundary}). Its dependence on the sweep time has three regimes, which follow from Eqs.~\eqref{eq:W} and \eqref{eq:wmin} (Sec.~\ref{sec:regimes}). A sweep started in one configuration does not restore the Landau--Zener picture (Sec.~\ref{sec:fromA}), and a schedule should slow down at the minimum gap, not before the crossing (Sec.~\ref{sec:windows}).

\subsection{Exact sweeps and the two-level problem}
\label{sec:tls}

The reference is the exact closed-system annealing of the full network from the vacuum along the linear schedule $p=p_{\mathrm f}t/T$, $p_{\mathrm f}=7$, with the success read out as the population of the Ising ground pattern (Appendix~\ref{app:locator}). We computed 148 four-oscillator crossings, those of 51 of the 54 crossing instances of G4 at $h=1$, $0.7$ and $0.5$, for $T=20$, $28$, $40$, $56$, $80$, $110$, $160$, $220$, $320$, $450$, $640$, $900$ and $1300$ and for $T=50$ and $100$ (2220 runs), and nine six-oscillator networks at $h=1$ for $T\le640$ (74 runs). The runs at $T=50$ and $100$ were repeated with a second, independent propagator~\cite{Companion,Paper2}; on the 296 four-oscillator runs computed with both, the two agree to $2\times10^{-8}$. Times are in units of $1/K$; for a Kerr coefficient $Kh/2\pi=1$~MHz at $h=1$, $T=100$ corresponds to $16~\mu$s, and at the loss rates $\gamma/K=10^{-3}$--$3\times10^{-2}$ studied in Ref.~\cite{Paper2} the closed-system description holds only for $T\lesssim10^2$. Two dimensionless parameters order the runs: $g$ of Eq.~\eqref{eq:g}, which is $0.1$--$16$ on these crossings, and $\Lambda=T/T_\times$ with $T_\times=vp_{\mathrm f}/\Delta_{\mathrm d}^2$, the Landau--Zener adiabaticity parameter written with the coupling at the crossing; $T$ was chosen so that $\Lambda$ spans $10^{-4}$ to $10^{3}$.

We integrate $H=\tfrac12[\varepsilon(p)\sigma_z+\Dc(p)\sigma_x]$ with the measured curves of Sec.~\ref{sec:measured} along the actual schedule, starting in its ground state at the lower end of the pump grid and omitting the rotation of the configuration states with $p$, and compare the final failure probability with that of the full network; no further input enters. We measure the error of a model by $|\ln(P_{\mathrm{pred}}/P_{\mathrm{fail}})|$ and quote small values also as percentages ($0.025$ as $2.5\%$). On all linear runs at the crossings with measured curves its median is $0.025$ for the 665 informative four-oscillator runs with $\Sp\ge1$ ($0.02\le P_{\mathrm{fail}}\le0.98$; 91\% within a factor of two), against $0.071$ for the prediction from the reduced models of Sec.~\ref{sec:prediction} with the hybrid coupling for all crossings, $0.096$ for the fitted form~\eqref{eq:expo} and $0.270$ for the Landau--Zener model with the exact minimum gap; on the fast runs (success $\le0.35$) the success is reproduced to $0.037$ in the logarithm, on the slow runs ($0.003\le P_{\mathrm{fail}}\le0.2$) the failure to $0.065$ (Landau--Zener: $0.39$).

At six oscillators the error is $0.015$ (55 runs, all within a factor of two). Three samples of deep four-oscillator sweeps recur below: these 665 runs, on the 53 deep crossings of Table~\ref{tab:measured} and including $T=50$ and $100$; the 566 informative runs on the ladder of 13 sweep times at the 54 deep crossings whose curves enter Sec.~\ref{sec:boundary} (the 53 and \#528 at $h=1$); and the 687 informative runs of all 55 deep crossings (the 54 and \#6 at $h=1$, which has no measured curves), on which the prediction from the landscape is tested in Sec.~\ref{sec:prediction}. Shallow crossings are less well described from this start; most of their error comes from a kink of the curves near the bifurcation, discussed next, and started past it their linear sweeps come to $3.2\%$ (Table~\ref{tab:geo}). Exact runs stopped on the pump grid (Appendix~\ref{app:gmh}) give the population of $B$ along the sweep, which the two-level problem reproduces to an rms of $0.016$ over 1123 four-oscillator runs [Fig.~\ref{fig:core}(b)]. At these crossings the annealing of the network is thus the two-level problem with its two measured curves, and its dependence on the sweep time can be analyzed inside it.

\subsection{The moving basis and the boundary of the two-level problem}
\label{sec:boundary}

The configuration states of Eq.~\eqref{eq:gmh} are defined anew at every pump, so the Hamiltonian projected onto $\mathrm{span}\{|E_0\rangle,|E_1\rangle\}$, written in their basis with the moving-basis term, is
\begin{equation}
H_{\mathrm{eff}}=\tfrac12\varepsilon\,\sigma_z+H_{AB}\,\sigma_x+\dot p\,G\,\sigma_y,\qquad G=\langle A|\partial_pB\rangle,
\label{eq:geo}
\end{equation}
and the two-level problem above omits the last term. For 147 four-oscillator crossings, on the part of the grid where the configuration states are identified, we obtained $G$ from the overlaps $\langle A(p)|B(p+\delta p)\rangle$ of neighboring grid pumps, with the signs of $|A\rangle$ and $|B\rangle$ fixed by continuity. The exact nonadiabatic coupling of the span, $\langle E_0|\partial_p\hat H|E_1\rangle/(E_1-E_0)$, equals $d\theta/dp+G$ to about 1\%, $\theta$ being the mixing angle of the two-level problem. Over $[\pd-1.5,\ps+1]$, $|G|$ is a median $0.5$, $0.6$ and $0.7\%$ of $|d\theta/dp|$ for the deep crossings at $h=1$, $0.7$ and $0.5$, and below $0.1\%$ at the pump of largest $|d\theta/dp|$; adding the term changes the success of the linear sweeps of the deep crossings by $4\times10^{-3}$ in median.

The term is not small everywhere. It becomes comparable to $d\theta/dp$ where a third even level comes close to the upper level of the pair, $(E_2-E_1)/(E_1-E_0)\lesssim0.03$. On 23 of the 54 deep crossings (22 single flips; 6, 8 and 9 of 19, 19 and 16 at $h=1$, $0.7$ and $0.5$) this contact occurs between the start of the integration and $\ps+1$, a median $1.9$ below $\pd$ (quartiles $2.4$ and $1.5$), near the bifurcation; within $[\pd-1.5,\ps+1]$ the third level stays a median $0.08$ of the pair gap away. The network is in its ground state when it reaches the contact (median population of $E_1$ $3\times10^{-4}$), and the largest population outside $\mathrm{span}\{|E_0\rangle,|E_1\rangle\}$ along a sweep is a median $0.9\%$, against $0.3\%$ without contact, so most of the population remains in the two lowest even levels while their span changes.

At the contact the upper state of the pair exchanges character with the third level, the configuration states defined in the span turn with it, and the measured curves acquire a kink below the crossing. Started $2.5$ below $\pd$, the two-level problem crosses this kink and is off by $26\%$ (Table~\ref{tab:geo}); these crossings contain all 49 of the 566 informative linear sweeps that it misses by more than a factor of two (the sweeps on the ladder of 13 sweep times; $T=50$ and $100$ are not part of this set), and adding $\dot pG\sigma_y$ on the grid of the curves corrects this only in part, since the exchange is sharper than the grid. For single flips the contact has a classical marker (Sec.~\ref{sec:uniform}): it occurs on the crossings whose lowest level is still above the barrier between the two wells within $1.5$ pump units of $\pd$, about one pump unit below the pump at which the level sinks under the barrier top.

Two variants locate the error in the curves rather than in the dynamics (Table~\ref{tab:geo}). Starting the two-level problem in its ground state at the first pump past the contact at which the third level has moved away, $(E_2-E_1)/(E_1-E_0)\ge0.1$ (a median $1.4$ below $\pd$; quartiles $1.65$ and $1.2$), reduces the error on the contact crossings from $26\%$ to $1.9\%$, with every run within a factor of two; starting $0.25$ past the contact gives $2.5\%$. And integrating the evolution projected onto the two lowest even levels in their adiabatic basis, $i\dot c=[\mathrm{diag}(E_0,E_1)-i\dot p\,N]c$ with $N_{01}=\langle E_0|\partial_p\hat H|E_1\rangle/(E_1-E_0)$, which needs no configuration states until the read-out, from the original start, gives $4.4\%$. With the start placed past the contact, the two-level problem with the measured curves reproduces all 566 informative linear sweeps of the deep crossings to a median $1.0\%$, every one within a factor of two, and the window schedules to $3.4\%$ (99.6\% within a factor of two); for shallow crossings the linear sweeps come to $3.2\%$ ($6.4\%$ on those with contact). The agreement for the fastest sweeps is consistent with the superposition they retain forming above the contact.

\begin{table*}[tp]
\caption{Two-level problem with the measured curves (coupling $\Dc=2|H_{AB}|$) against the exact runs from the vacuum of Sec.~\ref{sec:speed}, $n=4$, informative runs on the ladder of 13 sweep times, separated by a third-level contact $(E_2-E_1)/(E_1-E_0)<0.03$ between the start of the integration and $\ps+1$: crossings, runs, and median $|\ln(P_{\mathrm{pred}}/P_{\mathrm{fail}})|$ (fraction within a factor of two) for the two-level problem as above (start $2.5$ below $\pd$), with the term $\dot pG\sigma_y$ of Eq.~\eqref{eq:geo}, started past the contact where $(E_2-E_1)/(E_1-E_0)\ge0.1$, and for the evolution projected onto the two lowest even levels in their adiabatic basis. Windows: before the crossing, at $\pd$ and at $\ps$.}
\label{tab:geo}
\begin{ruledtabular}
\begin{tabular}{llcccccc}
set & runs & crossings & points & as above & with $G$ & started past contact & span, adiabatic\\
\hline
$\Sp\ge1$, clear & linear & 31 & 353 & $0.006$ ($1.00$) & $0.007$ & $0.006$ ($1.00$) & $0.010$\\
 & windows & 31 & 269 & $0.031$ ($0.99$) & $0.028$ & $0.030$ ($0.99$) & $0.031$\\
$\Sp\ge1$, contact & linear & 23 & 213 & $0.259$ ($0.77$) & $0.170$ & $0.019$ ($1.00$) & $0.044$\\
 & windows & 23 & 197 & $0.302$ ($0.73$) & $0.243$ & $0.041$ ($1.00$) & $0.079$\\
$\Sp<1$, clear & linear & 32 & 257 & $0.014$ ($0.95$) & $0.012$ & $0.013$ ($0.95$) & $0.013$\\
 & windows & 32 & 252 & $0.044$ ($0.95$) & $0.030$ & $0.044$ ($0.94$) & $0.034$\\
$\Sp<1$, contact & linear & 46 & 300 & $0.192$ ($0.78$) & $0.141$ & $0.064$ ($1.00$) & $0.096$\\
 & windows & 46 & 350 & $0.246$ ($0.82$) & $0.175$ & $0.112$ ($0.94$) & $0.117$\\
\end{tabular}
\end{ruledtabular}
\end{table*}

\subsection{Three regimes of the sweep time}
\label{sec:regimes}

With the two-level problem established, the dependence of the success on the sweep time can be read off the curves, and three regimes are delimited by Eqs.~\eqref{eq:W} and \eqref{eq:wmin}.

\begin{figure}[htbp]
\centering
\includegraphics[width=\columnwidth]{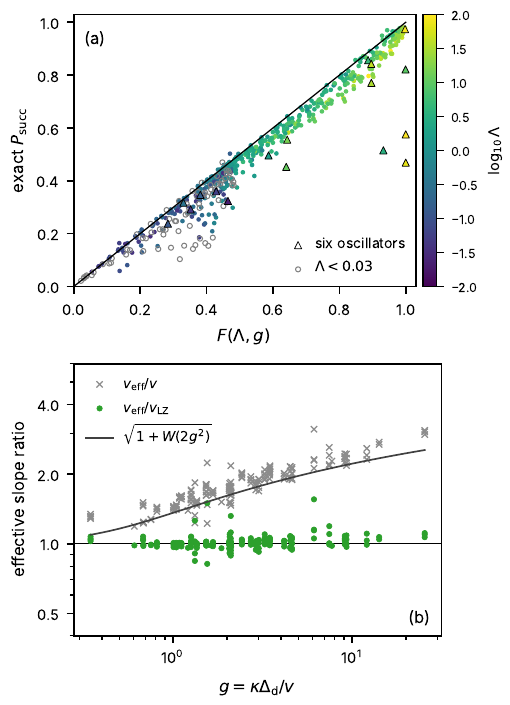}
\caption{Two closed-form properties of the two-gap-scale crossing against the exact sweeps. (a) Exact success of linear sweeps (four-oscillator crossings with $\Sp\ge1$ and six-oscillator crossings, $h=0.5$--$1$) against the canonical function $F(\Lambda,g)$ with the measured $v$, $\kappa$ and $\Delta_{\mathrm d}$, colored by $\log_{10}\Lambda$; open: $\Lambda<0.03$; triangles: six oscillators (the points far below the line are the sweeps at $T\le56$ of \#231, \#32 and \#260). (b) Slow sweeps: the effective Landau--Zener slope extracted from the exact failure, divided by the curvature slope $v_{\mathrm{LZ}}$ of the gap at its minimum (circles) and by the diabatic slope $v$ (crosses), against $g$; line: $\sqrt{1+W(2g^2)}$ of Eq.~\eqref{eq:W}.}
\label{fig:law}
\end{figure}

\emph{Adiabatic regime.} For $\Lambda\,r(g)\gg1$ the failure is the excitation left at the minimum gap. In the slow runs ($0.003\le P_{\mathrm{fail}}\le0.2$, 160 points) the failure is exponential in $T$, and the effective slope $v_{\mathrm{eff}}$ that reproduces it through $-\ln P_{\mathrm{fail}}=\pi\Dmin^2T/(2v_{\mathrm{eff}}p_{\mathrm f})$ equals the curvature slope $v_{\mathrm{LZ}}$ of the gap at its minimum, $v_{\mathrm{LZ}}^2=v^2+2\kappa^2\Delta_{\mathrm d}^2e^{-2\kappa(\ps-p_{\mathrm d})}$, to within $4\%$ in every bin of $g$ [Fig.~\ref{fig:law}(b); $1.00\,v_{\mathrm{LZ}}$ and $1.3\,v$ for $g<1$, $1.04\,v_{\mathrm{LZ}}$ and $2.3\,v$ for $g>4$], whereas the diabatic slope $v$ ($v_{\mathrm{eff}}=1.77\,v$ in median) would overestimate the exponent by $1.3$ to $2.3$ as $g$ grows; this growth is $v_{\mathrm{LZ}}/v=\sqrt{1+W(2g^2)}$ of Eq.~\eqref{eq:W}. The adiabatic exponent is thus the Landau--Zener exponent of the minimum gap with the curvature of the gap curve, Eq.~\eqref{eq:rg}; the $4\%$ by which $v_{\mathrm{eff}}$ exceeds $v_{\mathrm{LZ}}$ at $g>4$ is the difference between Eq.~\eqref{eq:rg} and the exact exponent~\eqref{eq:rD}, $r/r_{\mathrm D}=1.02$--$1.04$ for $g=4$--$8$. This is the model of Ref.~\cite{Companion} and explains why it worked at $T=700$. At six oscillators (17 slow runs) the effective slope is $1.00\,v_{\mathrm{LZ}}$ ($0.94$--$1.04$) and $1.53\,v$.

\emph{The valley.} A sweep that is too fast for the minimum gap but follows the ground state down to $\pd-1/\kappa$ arrives there with the weight $\wm(g)$ of $B$. If the rest of the sweep is sudden, the populations of the configurations no longer change, because the coupling has decayed, and the success is $\wm(g)$. A slower sweep follows the ground state further toward $\pd$, where the weight of $B$ grows, and a faster sweep departs from the ground state at a lower pump, where $B$ has more weight; both gain. The success of a crossing as a function of $T$ therefore has a minimum whose depth, for the exponential form, is set by $g$ alone. Figure~\ref{fig:floor}(c) shows it for a two-flip network at three values of $h$, and Table~\ref{tab:floor} lists the eleven four-oscillator crossings with $\Sp\ge1$ whose exact success falls over at least four consecutive values of the ladder, about a factor of four in $T$. Their lowest success lies between $0.021$ below and $0.003$ above $\wm(g)$, at a median distance of $0.008$, and $0.005$ from the minimum of $w_B$ on the measured curves.

The two-level problem of Sec.~\ref{sec:tls}, started past the contact of Sec.~\ref{sec:boundary}, gives it to a median $0.001$. On nine of the eleven the minimum lies inside the ladder; on \#6 and \#29 at $h=0.5$ the success still falls at $T=1300$, where it has reached $0.135$ and $0.169$ against $\wm=0.137$ and $0.172$. The largest fall is that of \#771 at $h=0.5$ ($g=0.10$): $0.358$ at $T=20$, $0.009$ at $T=320$, and $0.031$ at $T=1300$, where the adiabatic rise has begun. At $T=20$ the Landau--Zener formula with the exact minimum gap of this crossing gives $5\times10^{-4}$. The two-level problem with the measured curves follows the whole fall ($0.357$, $0.009$ and $0.031$ at $T=20$, $320$ and $1300$). This \emph{two-level nonmonotonic annealing} is thus an intrinsic property of a two-gap-scale crossing; unlike diabatic annealing~\cite{Somma2012PRL,Muthukrishnan2016PRX,CrossonLidar2021}, it requires no passage through higher levels. Over all 54 crossings with $\Sp\ge1$ the minimum of the success lies inside the ladder on 19, where it differs from $\wm(g)$ by a median $0.017$; the ten that are not in Table~\ref{tab:floor} are dips of one or two steps at $T=28$--$40$.

\begin{table*}[tp]
\caption{Crossings ($n=4$, $\Sp\ge1$) whose exact success falls over at least four consecutive sweep times: $g$ and $\wm(g)$ from the measured $v$, $\kappa$ and $\Delta_{\mathrm d}$ at $\pd$; smallest weight of $B$ ahead of the crossing on the measured curves, $w_B^{\min}$; exact success at $T=20$; lowest exact success and the sweep time at which it occurs; two-level problem with the measured curves at that sweep time; exact success at $T=1300$.}
\label{tab:floor}
\begin{ruledtabular}
\begin{tabular}{rcccccccccc}
\# & $h$ & $\dH$ & $g$ & $\wm(g)$ & $w_B^{\min}$ & $P(20)$ & $P_{\min}$ & $T$ & two-level & $P(1300)$\\
\hline
771 & 0.5 & 1 & 0.10 & 0.017 & 0.017 & 0.358 & 0.009 & 320 & 0.009 & 0.031\\
94 & 0.5 & 1 & 0.17 & 0.044 & 0.043 & 0.142 & 0.035 & 320 & 0.035 & 0.105\\
492 & 0.7 & 1 & 0.25 & 0.088 & 0.086 & 0.297 & 0.076 & 320 & 0.074 & 0.201\\
6 & 0.5 & 1 & 0.35 & 0.137 & 0.140 & 0.439 & 0.135 & 1300 & 0.135 & 0.135\\
357 & 0.7 & 2 & 0.37 & 0.149 & 0.130 & 0.184 & 0.128 & 220 & 0.131 & 0.267\\
29 & 0.5 & 2 & 0.42 & 0.172 & 0.163 & 0.396 & 0.169 & 1300 & 0.170 & 0.169\\
231 & 0.5 & 2 & 0.57 & 0.230 & 0.224 & 0.318 & 0.228 & 640 & 0.228 & 0.261\\
771 & 0.7 & 1 & 0.73 & 0.275 & 0.272 & 0.348 & 0.279 & 110 & 0.277 & 0.802\\
589 & 1 & 2 & 0.78 & 0.286 & 0.271 & 0.401 & 0.275 & 220 & 0.276 & 0.502\\
938 & 0.5 & 2 & 1.31 & 0.365 & 0.354 & 0.383 & 0.359 & 450 & 0.360 & 0.400\\
29 & 0.7 & 2 & 1.97 & 0.408 & 0.394 & 0.435 & 0.393 & 220 & 0.394 & 0.614\\
\end{tabular}
\end{ruledtabular}
\end{table*}

\emph{The plateau for $g\gtrsim1$.} For $g\gtrsim1$ the valley is shallow, and the exact sweeps show a plateau [Fig.~\ref{fig:floor}(d)]. Sweeps with $\Lambda<0.3$ succeed with a median $0.38$ for $1\le g<2$ and $0.41$ for $g\ge2$ (42 runs), against $0.30$ for $0.5\le g<1$ and $0.18$ for $g<0.5$ (131 runs); the medians of $\wm(g)$ in these classes are $0.36$, $0.44$, $0.28$ and $0.14$. The plateau sets the factor by which fast sweeps exceed the minimum-gap estimate: on the runs with a measured success $P_{\mathrm{succ}}\le0.35$ (163 points, all hard crossings with $T_\times\gtrsim50$) the Landau--Zener model with the exact minimum gap underestimates the success by a median $e^{1.25}$, a factor $3.5$ ($e^{1.24}$, $e^{0.97}$ and $e^{1.52}$ at $h=1$, $0.7$ and $0.5$), and at six oscillators by $e^{0.42}$ (9 points).

\emph{Range of sweep times.} The valley and the plateau require a separation of time scales. The sweep must be slow enough to carry the network from the vacuum into its two lowest levels while the oscillators bifurcate, and too fast to follow the ground state through the crossing. In the limit $T\to0$ the network stays in the vacuum, in which all sign patterns are equally likely, and the success is $2^{-(n-1)}$, $0.125$ for four oscillators. The fastest sweeps computed are above this limit (median success $0.39$ at $T=20$ on the deep crossings, smallest $0.13$) but are no longer confined to two levels: the population outside the span of the two lowest even states reaches a median $0.15$, $0.08$ and $0.04$ along the sweeps with $T=20$, $28$ and $40$, against $0.017$ at $T=56$ and $0.004$ at $T=110$. This is where the exact success departs from $\wm(g)$. Of the 178 runs with $0.03\le\Lambda<1$, 22 lie more than $0.05$ below it, all of them at $T\le40$, with a median $0.17$ of the population outside the two levels and a success a median $0.07$ below that of the two-level problem; six of the 22 are on crossings whose measured weight has no minimum in the window of Sec.~\ref{sec:twoscales}. The curves themselves behave as the exponential form requires: on the 39 crossings with a valley the weight of $B$ rises again toward lower pumps, to a median $0.48$, and exceeds its valley value by more than $0.02$ on 82\% of them.

\emph{The canonical problem.} With the form~\eqref{eq:expo} the two-level problem of a linear sweep depends only on $\Lambda$ and $g$: in the variable $y=\kappa(p-\pd)$ it reads $i\,dc/dy=\tfrac12[(\Lambda/g^2)\,y\,\sigma_z+(\Lambda/g)\,e^{-y}\sigma_x]c$. We integrated it from the ground state deep in the region where the coupling dominates to the end of the coupling (Appendix~\ref{app:gmh}). Its success $F(\Lambda,g)$ tends to $\tfrac12$ for $\Lambda\to0$, passes through a minimum, and rises to one when $\Lambda\,r(g)\gg1$ [Fig.~\ref{fig:floor}(d)]. The minimum is $\wm(g)$ to within $0.012$ for $g$ between $0.3$ and $8$ ($0.104$, $0.246$, $0.339$, $0.419$, $0.460$ and $0.480$ against $0.113$, $0.239$, $0.327$, $0.410$, $0.454$ and $0.477$ at $g=0.3$, $0.6$, $1$, $2$, $4$ and $8$) and lies at $\Lambda=0.05$--$2$; at $g=0.1$ interference with the Landau--Zener passage that follows lowers it to $0.008$ against $\wm=0.018$; the same happens on \#771 at $h=0.5$ ($g=0.099$), where the exact minimum is $0.009$ against $0.017$. With $v$, $\kappa$ and $\Delta_{\mathrm d}$ taken from the measured curves at $\pd$, $F$ reproduces the exact success of linear sweeps (four-oscillator crossings with $\Sp\ge1$ and six-oscillator crossings, informative runs) to a median $8\%$, $6\%$, $4\%$, $3\%$ and $5\%$ in the bins $0.03$--$0.1$, $0.1$--$0.3$, $0.3$--$1$, $1$--$3$ and $3$--$10$ of $\Lambda$ (403 runs) [Fig.~\ref{fig:law}(a)].

For $\Lambda<0.03$ it gives $0.35$ against $0.25$ (76 runs): a pure exponential keeps growing below the crossing and holds the weight of $B$ near $\tfrac12$, while the measured coupling grows more slowly there (Table~\ref{tab:measured}), so the success of the fastest sweeps depends on the shape of the curves far below the crossing. For $\Lambda>3$ the success is close to one and its failure is set by the curvature at $\ps$ rather than by the exponential form at $\pd$ ($|\ln P_{\mathrm{fail}}|$ errors $0.14$--$0.50$). A simple adiabatic-impulse rule can be stated on the measured curves: the state is frozen from the first pump at which $\dot p\,|d\theta/dp|$ reaches the gap, $\theta$ being the mixing angle, and the success is the weight of $B$ in the ground state there, or the Landau--Zener value at the minimum gap if no freezing occurs before $\pd$. The rule is semiquantitative. Its median errors are $0.16$ in success for fast and $0.14$ in failure for slow sweeps, it gives the right sign for 70--91\% of the window gains of intermediate and slow sweeps, and its freezing pump correlates moderately ($0.52$) with the pump at which the exact ground-state population drops below $0.9$. The two-level integration remains the quantitative description.

\emph{Where the populations settle.} Table~\ref{tab:speed} and Fig.~\ref{fig:core}(c) show where along the sweep the population of the final configuration reaches its final value. The settling point moves across the crossing at $\Lambda\approx1$. For $\Lambda<1$ it settles a median $1.0$--$1.3$ pump units \emph{before} the diabatic crossing ($-1.41$ for the crossings with $\Sp\ge1$; two-level problem $-1.01$), inside the region where $\Dc\gg|\varepsilon|$. The state follows the mixed ground state until the mixing angle $\theta=\tfrac12\arctan(\Dc/|\varepsilon|)$ turns faster than the coupling allows, and then keeps the superposition it has; this is the adiabatic-impulse picture of a Landau--Zener sweep~\cite{Damski2005}, applied to a crossing whose coupling is largest before it. For $\Lambda>1$ the populations settle after the crossing, at $\pd+0.1$ to $\pd+0.5$, and the failure is the excitation created near the minimum gap: the excited-state population settles at $\ps+0.15$--$0.23$ at every speed. The two-level problem reproduces the settling points in both regimes, for $\Lambda<1$ with a settling point up to $0.6$ later.

\begin{table}[htbp]
\caption{Where the populations settle, exact linear sweeps from the vacuum, all four-oscillator crossings with measured curves, by $\Lambda=T/T_\times$: runs, median success, settling pump $p_{\mathrm s}$ of the population of $B$ (after which it stays within 30\% of its final value) relative to $\pd$ (exact and two-level problem with the measured curves), settling pump of the excited-state population relative to $\ps$, and $\ps-\pd$.}
\label{tab:speed}
\begin{ruledtabular}
\begin{tabular}{lcccccc}
$\Lambda$ & runs & $P_{\mathrm{succ}}$ & $p_{\mathrm s}-\pd$ & two-level & excitation & $\ps-\pd$\\
\hline
$<0.03$ & 77 & $0.24$ & $-1.17$ & $-1.20$ & $+0.15$ & $+0.04$\\
$0.03$--$0.1$ & 42 & $0.23$ & $-1.01$ & $-0.68$ & $+0.15$ & $+0.06$\\
$0.1$--$0.3$ & 70 & $0.36$ & $-1.33$ & $-1.02$ & $+0.20$ & $+0.24$\\
$0.3$--$1$ & 141 & $0.43$ & $-1.29$ & $-0.67$ & $+0.20$ & $+0.36$\\
$1$--$3$ & 222 & $0.61$ & $+0.13$ & $+0.26$ & $+0.20$ & $+0.49$\\
$3$--$10$ & 322 & $0.86$ & $+0.37$ & $+0.40$ & $+0.23$ & $+0.58$\\
$\ge10$ & 841 & $1.00$ & $+0.51$ & $+0.53$ & $+0.17$ & $+0.87$\\
\end{tabular}
\end{ruledtabular}
\end{table}

\subsection{Start in one configuration}
\label{sec:fromA}

A Landau--Zener transition at the crossing would be recovered if the sweep began in one configuration well below it. We repeated the sweeps with $T\le160$ (four oscillators) and $T=20$, $56$ (six) starting from the configuration state $|A\rangle$ of Eq.~\eqref{eq:gmh} at $\pd-2$ instead of the vacuum (938 runs). The fast-sweep success does not fall to the Landau--Zener value of the coupling at the crossing. On the 372 four-oscillator runs from $A$ with success $\le0.35$ the Landau--Zener formula with $\Dc(\pd)$ and $|\partial_p\varepsilon(\pd)|$ is off by a median $e^{1.8}$, and with $\Dmin$ and $v_{\mathrm{LZ}}$ by $e^{1.4}$; fast sweeps succeed more often from $A$ than from the vacuum, by a median $e^{0.56}$. This follows from the first property of Sec.~\ref{sec:measured}: at $\pd-2$ the coupling already exceeds the level difference, $|A\rangle$ is far from an eigenstate, and the sweep mixes it with $B$ at once. The two-level problem started from $|A\rangle$ reproduces these runs to a median $9\%$ in failure (900 informative runs; $0.38$ for the fast ones). For these crossings no pump below the crossing exists at which the two configurations are separated enough for the Landau--Zener initial condition to apply, as Eq.~\eqref{eq:wmin} states for $g\gtrsim1$.

\subsection{Where to slow down}
\label{sec:windows}

The regimes of Sec.~\ref{sec:regimes} indicate where a schedule should spend its time. We ran the same window (half of $T$ within $\pm0.75$ of its center) centered before the crossing ($\pd-1.75$), at $\pd$ and at $\ps$, at $T=20$, $56$ and $110$ (1206 runs), and compare each with the linear sweep of the same $T$ [Fig.~\ref{fig:core}(d)]. For sweeps of intermediate speed (linear success $0.35$--$0.8$) the window before the crossing lowers the success by a median $0.06$ (79\% of 251 runs), the window at $\pd$ gains $0.07$ and the window at $\ps$ gains $0.15$ (negative in 10\%). For slow sweeps (linear success $\ge0.8$) the window before the crossing loses $0.11$ (96\% of 96 runs), the one at $\pd$ has no effect ($-0.004$), and the one at $\ps$ gains $0.06$ and never loses. A window before the crossing spends time where the state already follows the ground state and crosses the minimum gap faster; a window at the minimum gap spends it where the levels are hardest to follow. For fast sweeps no window gains more than $0.02$, since the success is set in the mixing region, where halving the speed does not restore adiabaticity. The two-level problem with the measured curves gives the same gains ($-0.03$, $+0.06$, $+0.14$ for intermediate, $-0.07$, $-0.01$, $+0.05$ for slow sweeps) and the right sign in 75--85\% of the runs; the absolute errors of the window runs are $8$--$13\%$ in failure.

A second set of window runs separates the minimum gap from the diabatic crossing. For every point we ran, at $T=50$ and $100$, a slow-down window of the kind used in Ref.~\cite{Paper2}, here with half the sweep time spent on a window of half-width $0.75$, centered at the measured $\ps$, at the diabatic crossing $p_{\mathrm d}$ of the fit, and at the diabatic crossing predicted from the reduced models. On the 141 pairs with $\ps-p_{\mathrm d}\ge0.5$ and an informative linear failure, the window at $\ps$ gives a higher success than the window at $p_{\mathrm d}$ in 94\% of the cases, by a median $0.11$, and exceeds the linear sweep by $0.14$; the window at $p_{\mathrm d}$ gains only $0.03$ over the linear sweep. The preference follows from where the nonadiabatic coupling peaks. For the form~\eqref{eq:expo} the coupling between the two adiabatic states divided by their gap, $|\langle+|\partial_p|-\rangle|/(E_1-E_0)$, is $v/(2\Delta_{\mathrm d}^2)$ at the diabatic crossing and $v\,\Dc(\ps)\,[1+\kappa(\ps-\pd)]/(2\Dmin^3)$ at the minimum, larger by $e^{W}/\sqrt{1+W/2}$, that is, $2.0$ times at $g=1$ and $7.6$ times at $g=3.7$, because the mixing angle finishes rotating only where the decayed coupling has become comparable to the level difference. The ratio peaks just below the minimum, within $0.13/\kappa$ of it for $g\le3.7$, and is at least $96\%$ of its peak value at the minimum, so the levels are hardest to follow at the minimum gap, as in local adiabatic schedules~\cite{RolandCerf2002}.

\section{The exponent of the coupling}
\label{sec:results}

The remaining sections derive the two curves of a crossing from the classical landscape. We begin with the coupling, in three steps. Its dependence on $h$ at fixed classical geometry is the instanton exponent $2\SE/h$, a controlled semiclassical limit that this section tests against exact gaps at $h\le0.35$ and follows up to $h=1$. Its dependence on the pump at fixed $h$ is the same action evaluated at the zero-point level (Sec.~\ref{sec:llzpe}). Its absolute value is the gap of a few quantum oscillators embedded in the classical network (Sec.~\ref{sec:absolute}). The tests at $h\le0.35$ use the minimum gap $\Dmin$, the quantity available from the gap solver over many decades; Sec.~\ref{sec:expo_h1} shows that at larger $h$ the exponent is that of the coupling at the crossing.

\subsection{Gap data and numerical action}
\label{sec:data}

All reference gaps are lowest even-parity gaps $E_1-E_0$ of Eq.~\eqref{eq:H}, minimized over $p$ with the gap solver of Ref.~\cite{Companion}. They fall into five sets. Except for the first, the instances were selected from classical quantities alone.

\emph{Law points.} All 54 crossing instances of the four-oscillator set G4 (1000 instances) at $h=1$, $0.7$, $0.5$, and 16 of them also at $h=0.35$ to $0.12$ (\#29 down to $0.18$); 36 crossing instances of a six-oscillator set G6 at $h=1$; 261 points in total. Three points at $h=0.12$ (\#6, \#94, \#231) lie at $\ln\Dmin=-26.2$ to $-26.6$, about $10^{-14}$ of the eigenvalues, which is the resolution of the double-precision solver, and are excluded. Fourteen law points, those with the smallest gaps or the smallest cutoff relative to the photon number, were recomputed in extended precision at larger cutoffs, and their values at the largest cutoff are used (see Convergence).

\emph{Deep crossings at small $h$ (G-D).} The G4 crossing instances with $\Sp\ge1$ that have a gap at $h=0.5$ and none at $h\le0.35$ among the law points, at those of $h=0.35$, $0.25$ and $0.18$ where the gap predicted from $\SE(\pzp)$ is above $e^{-22}$: 14 instances (seven with $\Sp\ge2$ and seven with $1\le\Sp<2$) and 39 gaps.

\emph{Detuning response (G-Ia).} For the eleven G4 instances with $\Sp\ge2$, the detunings were changed by a vector $\bm\delta$ with $J$ fixed: in a random direction (RAND, norm $0.065$--$0.171$) or uniformly (UNIF, norm $0.036$--$0.197$). Seventeen variants with a crossing and $\Sp\ge2$ (seven RAND, ten UNIF) gave 33 gaps at $h=0.35$ and $0.25$, forecast to change by $-6.8$ to $+9.0$ in $\ln\Dmin$ (Sec.~\ref{sec:detuning}).

\emph{New instances (G4B).} A second four-oscillator set of 3000 instances from the same generator contains 162 crossing instances. Of those with $\Sp\ge1$ and a predicted $\ln\Dmin\ge-20$ at $h=0.35$ or $0.25$ we took at most 30 per value of $\dH$, evenly spaced in $\Sp$: 48 instances (29 with $\dH=1$, 19 with $\dH=2$; $\Sp=1.0$--$8.0$) and 88 gaps (Sec.~\ref{sec:newinst}).

\emph{Six oscillators (G6A, G6B).} Two six-oscillator sets use couplings $J_{ij}\sqrt{3/(n-1)}$, which keep the crossing pumps in the same range as at $n=4$. G6A contains the nine crossing instances with $\Sp\ge1$ and $\dH\le2$ among 300, at $h=1$, $0.7$ and $0.5$ (23 gaps). G6B contains crossings with $\dH=3$ from a set of 3000 instances: 46 of its 356 crossings have $\dH=3$, 29 of them $\Sp\ge1$, and eight instances spanning $\Sp=1.0$--$11.4$ were computed at $h=0.5$, $0.6$ and $0.7$ (17 gaps). Six-oscillator gaps at $h\le0.35$ need Fock spaces beyond our reach. Table~\ref{tab:datasets} summarizes all instance sets referenced in Secs.~\ref{sec:results}--\ref{sec:prediction}.

\begin{table}[htbp]
\caption{Summary of crossing instance sets used across Secs.~\ref{sec:results}--\ref{sec:prediction}.}
\label{tab:datasets}
\begin{ruledtabular}
\begin{tabular}{lllll}
Set & $n$ & Scope / selection & $h$ & Gaps\\
\hline
G4 & 4 & 54 crossings (1000 pool) & $0.12$--$1$ & 225\\
G6 & 6 & 36 crossings (law points) & $1$ & 36\\
G-D & 4 & 14 deep G4 ($\Sp\ge 1$) & $0.18$--$0.35$ & 39\\
G-Ia & 4 & 17 detuned G4 (RAND/UNIF) & $0.25$, $0.35$ & 33\\
G4B & 4 & 48 new ($\dH\le 2$, $\Sp\ge 1$) & $0.25$, $0.35$ & 88\\
G6A & 6 & 9 crossings ($\dH\le 2$, $\Sp\ge 1$) & $0.5$--$1$ & 23\\
G6B & 6 & 8 crossings ($\dH=3$, $\Sp\ge 1$) & $0.5$--$0.7$ & 17\\
\end{tabular}
\end{ruledtabular}
\end{table}

\emph{Convergence.} Fock cutoffs keep the population of the two highest levels below $10^{-4}$ (Appendix~\ref{app:numerics}). For the smallest gaps this is not sufficient: a cutoff of less than about $3.5$ times the photon number $\alpha^2\approx(\ps-1)/h$ per mode leaves a spurious coupling that can exceed the true one. Of the fourteen law points recomputed at larger cutoffs, ten change by less than $0.4\%$ and \#486 at $h=1$ by $1.4\%$; \#6 at $h=0.18$ changes by $14\%$ between $c=53$ and $61$ (we use $c=61$, where the population of the two highest levels is $3\times10^{-13}$); \#486 at $h=0.7$ falls by a factor $1.7$, to $\ln\Dmin=-19.72$, and is unchanged from $c=34$ to $42$; and \#486 at $h=0.5$ falls from $\ln\Dmin=-24.42$ at $c=32$ ($c/\alpha^2=3.2$) to $-29.91$, converged to $0.7\%$ at $c=40$ and to $2\times10^{-6}$ between $c=48$ and $56$. Two points, those with the largest $\ps$ of their sets (G-Ia \#381 RAND and G4B \#1910, both at $h=0.35$), need a cutoff of $56$; for \#1910 the last two cutoffs still differ by $0.76$ in $\ln\Dmin$, and no conclusion below depends on that point (Sec.~\ref{sec:newinst}).

\emph{Numerical action.} Equation~\eqref{eq:SE} is discretized as a polygon with the local action~\eqref{eq:sigma} at the segment midpoints and minimized over the path, for both $\mathbb Z_2$ channels $\bm x_A\to\pm\bm x_B$ and from several starting paths; the smaller action is taken (Appendix~\ref{app:numerics}). Against exact Fock-space splittings the fitted exponent of single-mode and two-coupled-mode splittings agrees with $2\SE$ within 1--3\% and 7--10\%, respectively, the spread reflecting the unknown prefactor (Appendix~\ref{app:selftest}).

\subsection{Slope within instances}
\label{sec:slope}

For a fixed instance, the theory predicts $\ln\Dmin(h)=a_i-b\,Y(h)$ with $Y=2\SE(\ps)/h$ and $b=1$; the intercept $a_i$ contains the prefactor (Sec.~\ref{sec:absolute}). The slope $b$ is the parameter-free part of the prediction.

\begin{figure}[htbp]
\centering
\includegraphics[width=\columnwidth]{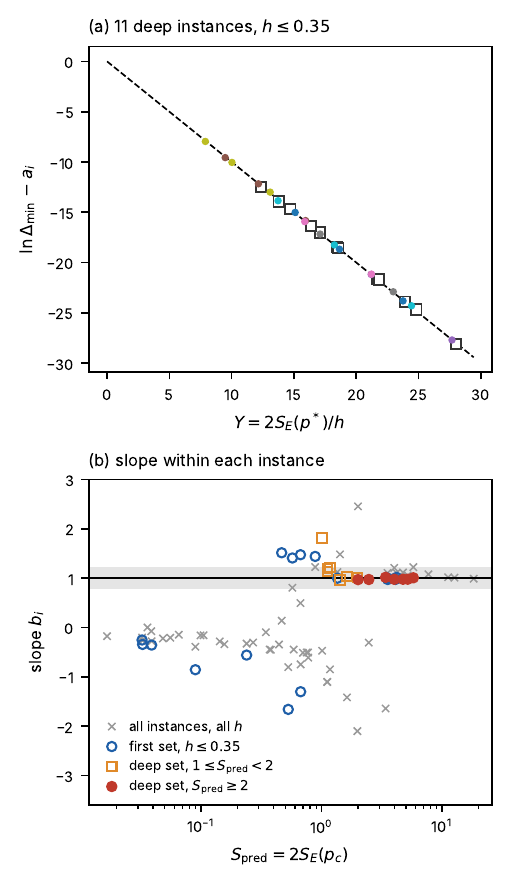}
\caption{Tunneling exponent from the classical instanton. (a) $\ln\Dmin-a_i$ versus $Y=2\SE(\ps)/h$ for the eleven crossing instances with $\Sp\ge2$ at $h\le0.35$ (open squares: four earlier instances; filled circles: the seven G-D instances); $a_i$ is fitted per instance with slope fixed to $1$; line: slope $-1$. (b) Within-instance slope $b_i$ versus $\Sp=2\SE(\pc)$ at $h\le0.35$: the 16 instances with law points there (open circles) and the G-D instances with $1\le\Sp<2$ (open squares) and $\Sp\ge2$ (filled circles); crosses: slopes from all law points of each of the 54 crossing instances (mostly $h\in\{0.5,0.7,1\}$); shaded: $0.8\le b_i\le1.2$.}
\label{fig:slope}
\end{figure}

Among the 16 instances with gaps down to $h=0.12$, four have $\Sp\ge2$ ($\Sp=3.5$--$4.2$: \#6, \#29, \#94, \#231). Using only $h\le0.35$ and points above the floor, their slopes are $0.974$, $1.014$, $0.972$, $1.001$; instance \#38 ($\Sp=1.35$) gives $0.998$. Fixing $b=1$ and anchoring at $h=0.35$ predicts $\ln\Dmin$ at $h=0.25$ and $0.18$ to within $0.1$--$0.3$. On the seven G-D instances with $\Sp\ge2$, which were chosen before their gaps at $h\le0.35$ were computed (Table~\ref{tab:gd} of Appendix~\ref{app:selftest}), the pooled fixed-effects slope is
\begin{equation}
b=0.986\quad[0.974,\,1.002]
\end{equation}
(instance bootstrap), and the individual slopes lie between $0.969$ and $1.015$ (median $0.976$). The gaps span $\ln\Dmin=-4.1$ to $-19.4$. With the four earlier instances the pooled slope over eleven instances is $0.989$ [Fig.~\ref{fig:slope}(a)].

Two further checks remove the measured $\ps$ from the prediction altogether. With $\SE$ evaluated at $\pzp$ instead of $\ps$, the predicted decrease of $\ln\Dmin$ from $h=0.35$ to the smallest $h$ agrees with the measured decrease to a median ratio of $0.968$. With $\SE$ evaluated at $\pc$ ($Y_0=2\SE(\pc)/h$) the pooled slope is $0.965$; the small difference reflects $\ps-\pc=0.25$--$0.55$ at these $h$. Evaluating the action at $\pzp$ for every point, i.e.\ using no quantum information except the gaps themselves, gives pooled slopes $0.966$ (G-D) and $0.971$ (all eleven). Leaving out one G-D instance at a time gives $b=0.979$--$0.992$.

The residual deviation of 1--3\% from $b=1$ is a prefactor effect. A one-dimensional WKB splitting has the form $\Dmin\propto\omega\sqrt{Y}\,e^{-Y}$ with $\omega$ the frequency of the tunneling mode. Fitting $\ln\Dmin=a_i+\ln\omega+\tfrac12\ln Y-bY$, with $\omega$ the lowest normal-mode frequency at the two minima, gives $b=1.003$ (G-D) and $1.005$ (all eleven), and lowers the rms residual from $0.058$ to $0.036$. A free power $k\ln Y$ gives $k=0.56$ and $b=1.019$ (G-D). The power of $Y$ in the prefactor is not universal: refitting the exact single-mode and two-mode splittings of Appendix~\ref{app:selftest} gives powers of $1.0$ and $2.5$, and the fitted exponent then moves by up to 10\%. The slope is therefore $1.00$ up to a systematic uncertainty of a few percent from the prefactor. The intercepts $a_i$ scatter by $2.0$ in $\ln\Dmin$ (standard deviation over the eleven instances); Section~\ref{sec:absolute} shows that this scatter is mostly a difference between $\dH=1$ and $\dH=2$, and that within each class the absolute gap is predictable.

\subsection{Which parts of the instanton matter}
\label{sec:ablation}

We repeated the within-instance slope test of Sec.~\ref{sec:slope} on the same 30 points with simplified actions (Table~\ref{tab:ablation} of Appendix~\ref{app:selftest}). Dropping the Kerr term $-\tfrac K2\eta^4$ from the kinetic function (Jacobi action with the position-dependent mass, path re-optimized) lowers the action by 2--6\% (median $0.963$ of the full value) and gives $b=1.02$; the Kerr term is a small correction here. The straight path from $\bm x_A$ to $\bm x_B$, and the sum of the exact actions of isolated cats with the same amplitudes as the flipped oscillators (detuning $p-Kx_k^2$), agree with the full instanton for all seven instances with $\dH=1$ (ratios $1.000$--$1.002$ and $0.997$--$1.001$). For the four instances with $\dH=2$ they are 7--26\% and 9--34\% too large, and over all 30 points they give $b=0.92$ and $0.90$ with rms residuals $0.30$ and $0.39$, against $0.07$ for the instanton. The classical distance of Ref.~\cite{Companion}, $X=\dH\xc/h$, gives $b=1.23$ and rms $0.41$. The quantity that matters is therefore the action of the flipped oscillators at their actual amplitude and detuning, and, for multi-oscillator flips, the optimized path.

\subsection{Single flips, sequential flips, and the coefficient of the tunneling law}
\label{sec:collective}

The comparison with isolated cats explains the size of the action. At the crossing (all 54 $n=4$ and 36 $n=6$ instances), the ratio of the instanton action to the sum of isolated-cat actions at the same amplitudes has median $1.016$ for $\dH=1$ (quartiles $1.007$, $1.031$; $1.024$ at $n=6$): a single-oscillator flip is the tunneling of one detuned cat whose amplitude is set by the network. For a detuned cat the action is well below its squared amplitude (for $\Delta_1=0.4$, $p=1.5$: $\SE=0.70\,x_0^2$), and accordingly $\SE$ divided by the squared amplitudes of the flipped oscillators has median $0.57$ rather than $1$. For $\dH=2$ the ratio is $0.83$ (quartiles $0.76$, $0.90$) at $n=4$ and $0.91$ at $n=6$; for $\dH=3$ it is $0.89$. Multi-oscillator flips have a smaller action than independent ones.

\begin{figure}[htbp]
\centering
\includegraphics[width=\columnwidth]{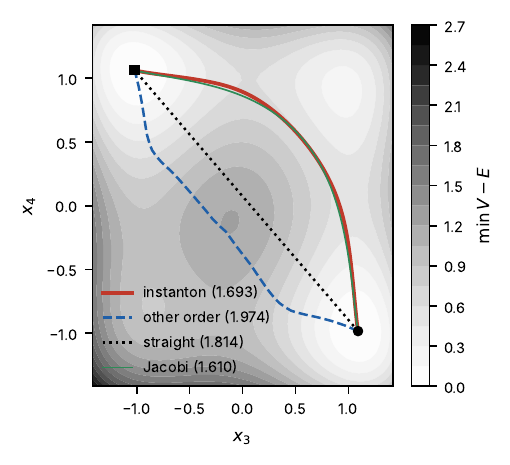}
\caption{Instanton of crossing instance \#938 ($\dH=2$) at $\pc$, projected on the amplitudes of the two flipping oscillators. Color: classical potential minimized over the other two oscillators, relative to the tunneling energy $E$ (white: classically allowed). Circle: $\bm x_A$; square: $\bm x_B$. Lines: instanton (solid), sequential path in the opposite order (dashed), straight path (dotted), Jacobi instanton without the Kerr term (thin). Actions $\SE$: $1.693$, $1.974$, $1.814$, $1.610$.}
\label{fig:path}
\end{figure}

Figure~\ref{fig:path} shows this for instance \#938 ($\dH=2$): the instanton flips oscillator~4 first and oscillator~3 later, skirting the well of the intermediate configuration in which only oscillator~4 is flipped. The straight path has a 7\% larger action, and the sequential path in the opposite order 17\% more, so the order of the flips is selected by the action. In every $n=4$ instance and in 35 of 36 $n=6$ instances the minimizing $\mathbb Z_2$ channel flips exactly $\dH$ oscillators.

\begin{figure}[htbp]
\centering
\includegraphics[width=\columnwidth]{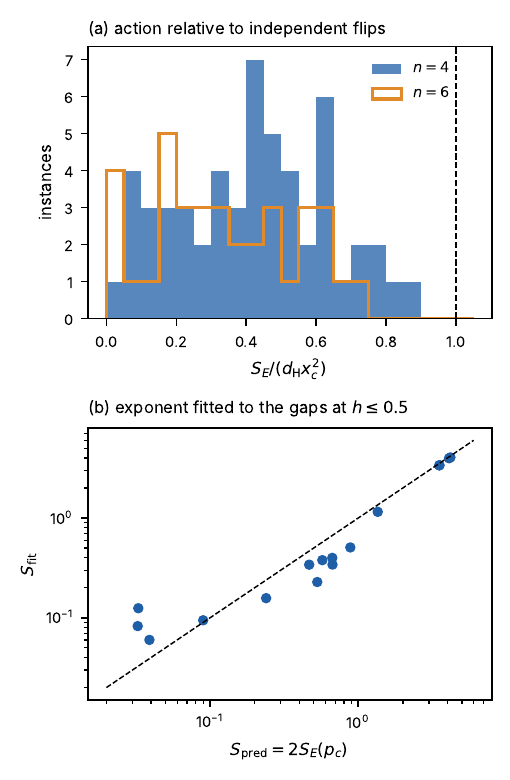}
\caption{(a) Instanton action relative to independent cat flips, $\SE/(\dH\xc)$, for all crossing instances at $n=4$ and $n=6$; dashed: independent resonant cats. (b) Exponent $S_{\mathrm{fit}}$ fitted to gaps at $h\le0.5$ in Ref.~\cite{Companion} versus $\Sp=2\SE(\pc)$ (16 instances); dashed: equality.}
\label{fig:collective}
\end{figure}

These two effects fix the coefficient of the empirical law. Measured against the mean squared amplitude of all oscillators, $\SE/(\dH\xc)$ has quartiles $0.24$, $0.43$, $0.59$ at $n=4$ and $0.18$, $0.33$, $0.50$ at $n=6$ [Fig.~\ref{fig:collective}(a)]. With $S=2\SE\approx0.86\,\dH\xc$, a law $\ln\Dmin\approx c_X\,\dH\xc/h+\dots$ in the classical distance of Ref.~\cite{Companion} should have $c_X\approx-0.86$. A fit to all law points, with a term in the logarithm of the Ising gap, gives $c_X=-0.94$ ($-0.72$ for the $n=4$ points at $h=1$, $-0.96$ for those at $h\le0.5$). The factor $2$ expected for resonant cats is absent because the flipped oscillators are detuned at the crossing and, for $\dH\ge2$, flip sequentially.

\subsection{Instanton action versus classical distance}
\label{sec:across}

To check that the instanton adds information beyond the classical distance $\dH\xc$, we regress $\ln\Dmin$ on both $Y_0=2\SE(\pc)/h$ and $X=\dH\xc/h$ with instance fixed effects. On the 16 instances with gaps down to $h=0.18$ the coefficients are $1.07$ ($Y_0$) and $-0.26$ ($X$), and adding $X$ raises the within-instance $R^2$ only from $0.976$ to $0.979$: once the instanton action is known, $\dH\xc$ adds almost nothing about how the gap closes. On all 54 instances, the within-instance $R^2$ is $0.976$ for $Y_0$ and $0.890$ for $X$.

\subsection{The exponent at hardware parameters}
\label{sec:expo_h1}

With $\Dmin$ as the observable the slope of Sec.~\ref{sec:slope} is $1$ only in the semiclassical regime. Using all available law points (for 38 of the 54 instances only $h\in\{0.5,0.7,1\}$), the within-instance slope $b_i(Y)$ has median $1.06$ on the 15 instances with $\Sp\ge2$ but is negative for most shallower crossings (median $-0.51$ for $0.5\le\Sp<2$, $-0.22$ for $\Sp<0.5$) [Fig.~\ref{fig:slope}(b)]. In this range $\ps-\pc=1.4$--$3.3$, most of it the displacement of the minimum from the diabatic crossing (Sec.~\ref{sec:twoscales}), and $\SE(\ps)$ is no longer the exponent of the coupling; $\SE(p_{\mathrm d})$ is. For the G-D instances with $1\le\Sp<2$ the pooled slope is $1.05$ [1.01, 1.16]: instances with $\Sp\ge1.4$ give $0.96$--$1.03$, while those with $\Sp\approx1.0$--$1.2$ give $1.14$--$1.82$ with a small range of $Y$. The semiclassical regime for the exponent thus begins at $\Sp\approx1.5$, when the crossing involves several photons' worth of action. This also explains why the per-instance exponents of Ref.~\cite{Companion}, fitted at $h\le0.5$, agree with $\Sp$ in rank (Spearman $0.965$) but not in size (median ratio $0.83$): the fits include points at $h=0.5$ and shallow crossings.

The instanton describes the dependence of the coupling at the diabatic crossing on $1/h$. Within instances, $\ln\Delta_{\mathrm d}$ of the fit~\eqref{eq:expo} against $-2\SE(p_{\mathrm d})/h$ has slope $1.056$ over the 42 instances with at least three values of $h\ge0.5$ (126 points), and $1.127$ over all $h$. The negative slopes of $\ln\Dmin$ at $h\ge0.5$ are thus an artifact of the observable: the exponent holds up to $h=1$ once it is applied to $\Delta_{\mathrm d}$, and $\Dmin$ differs from $\Delta_{\mathrm d}$ by the factor of Eq.~\eqref{eq:W}, which grows with $g$ and hence with $h$.

\section{The coupling along the pump: tunneling at the zero-point energy}
\label{sec:llzpe}

The exponent $2\SE/h$ of Sec.~\ref{sec:results} is the action at the bottom of the wells, $E=\max(V_A,V_B)$. A quantum configuration does not tunnel from there but from its lowest level, and at $h\approx1$ that level is a large fraction of the barrier. This section evaluates the coupling at the level. Section~\ref{sec:llharm} uses the harmonic zero-point level and the instanton of the whole network; this applies to any number of flips and explains the decay rate of the coupling. Section~\ref{sec:uniform} treats single flips as one classical degree of freedom quantized uniformly through the barrier top; Sec.~\ref{sec:twosaddles} extends this quantization to two-saddle interference in a single Kerr cat; and Sec.~\ref{sec:path} lifts spectator inertia along the full-network tunneling path (\emph{path-uniform semiclassical tunneling}) and treats two-flip crossings in second order.

\subsection{Splitting at the harmonic zero-point level}
\label{sec:llharm}

For a symmetric double well the tunnel splitting at the energy $E$ of the level is the Landau--Lifshitz expression $(\omega/\pi)\,e^{-\theta}$, $\theta$ the barrier integral at that energy~\cite{LandauLifshitzQM,Garg2000}; with the Kemble form, which stays finite when the level reaches the barrier top, and the action~\eqref{eq:SE},
\begin{equation}
\Delta_{\mathrm{LL}}(p)=\frac{\bar\omega}{\pi}\Big[1+e^{4\SE(E_0)/h}\Big]^{-1/2},
\label{eq:LL}
\end{equation}
at the energy $E_0=\tfrac12(V_A+V_B)+\tfrac14h(\omega_A+\omega_B)$ of the zero-point level of the tunneling mode. Here $\omega_{A,B}$ are the harmonic frequencies, in units of $K$, of the normal mode of each well closest to the direction $x_B-x_A$ (the eigenvector of $M\,\tfrac12\nabla^2V$ with the largest overlap; median overlap $0.76$), $\bar\omega=(\omega_A\omega_B)^{1/2}$, and $\SE(E_0)$ is optimized over paths as in Appendix~\ref{app:numerics}, from multiple starts and for both $Z_2$ channels. The formula has no fitted parameter. Three energies are compared below: the bottom of the wells, the zero-point level of the tunneling mode, and the same with the transverse zero-point energy. This last variant includes the zero-point energy of the modes transverse to the path, which changes along it: on the optimized path of Eq.~\eqref{eq:LL} the landscape is dressed with $h\,Z_\perp(\bm x)$, the harmonic zero-point energy of the $n-1$ modes orthogonal to the local path direction, and the energy is $\tfrac12(V_A+hZ_A+V_B+hZ_B)$ (vibrationally adiabatic action, path not reoptimized).

\begin{figure*}[tp]
\centering
\includegraphics[width=\textwidth]{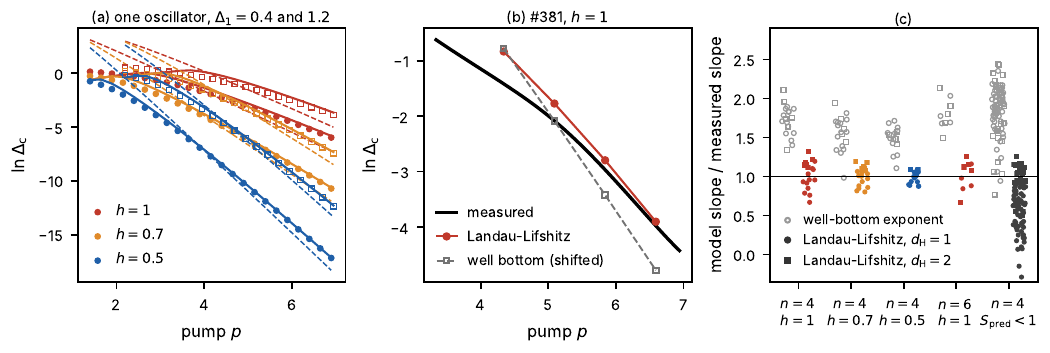}
\caption{Coupling curve from the action at the zero-point level, complementing Fig.~2 of the Letter~\cite{Letter}. (a) Single Kerr oscillator at detunings $\Delta_1=0.4$ (filled) and $1.2$ (open), $h=1$, $0.7$, $0.5$: exact splitting $\Dc$ of the two sign states (points), Eq.~\eqref{eq:LL} (lines), and the well-bottom exponent $-2\SE(V_{\min})/h$ shifted to the exact value at the central pump (dashed). (b) Instance \#381 at $h=1$: measured $\ln\Dc(p)$ (line), Eq.~\eqref{eq:LL} (circles), and the shifted well-bottom exponent (squares). (c) Ratio of the model slope $d\ln\Dc/dp$ to the measured slope for every crossing of Table~\ref{tab:ll}, including the shallow ones ($\Sp<1$): well-bottom exponent (gray, open) and Eq.~\eqref{eq:LL} (colored; circles: $\dH=1$, squares: $\dH=2$).}
\label{fig:coupling}
\end{figure*}

\emph{One oscillator.} For a single KPO the action is a one-dimensional integral and the exact splitting is a tridiagonal eigenvalue problem. Over $p=\Delta_1+1$ to $7$, at detunings $\Delta_1=0.4$, $0.8$ and $1.2$, the exact splitting decays along the pump at $0.55$--$0.61$, $0.69$--$0.73$ and $0.78$--$0.82$ of the well-bottom rate at $h=1$, $0.7$ and $0.5$, the same reduction as the coupling of the network (Table~\ref{tab:measured}), vanishing as $h\to0$. Equation~\eqref{eq:LL} reproduces the splitting to $e^{0.12}$--$e^{0.28}$ and its slope to $0.82$--$1.02$ [Fig.~\ref{fig:coupling}(a)]; at $E=V_{\min}$ the same formula is off by $e^{-3.0}$ to $e^{-4.2}$ with a slope $1.1$--$1.5$ times too steep. The reduced decay is therefore single-oscillator physics: the zero-point energy grows with the well frequency as the pump increases, and the action at the level grows more slowly than the action at the bottom.

\begin{figure*}[tp]
\centering
\includegraphics[width=\textwidth]{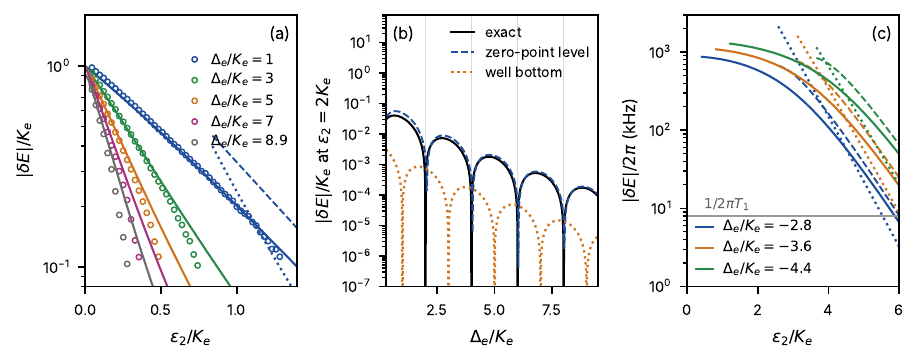}
\caption{Single-oscillator splitting against the measurements of Ref.~\cite{Venkatraman2024}, in their units ($K_e$, $\Delta_e$, $\epsilon_2$; mapping in the text). (a) Measured splitting (circles; the 118 points of their Fig.~2) and our exact splitting (lines) at $\Delta_e/K_e=1$, $3$, $5$, $7$ and $8.9$. For $\Delta_e=K_e$, where the zero-point level lies below the barrier ($\epsilon_2\ge0.84K_e$): two-path Eq.~\eqref{eq:LL} (dashed) and the well-bottom exponent shifted to the exact value at the center of that range (dotted). (b) Splitting against detuning at $\epsilon_2=2K_e$: exact (solid), two-path expression with the action at the zero-point level (dashed) and at the well bottom (dotted); gray lines mark the exact degeneracies $\Delta_e=2mK_e$. (c) Prediction on the side of the networks for the same device: $\Delta_e/K_e=-2.8$, $-3.6$, $-4.4$ ($\Delta_1=0.4$, $0.8$, $1.2$ at $h=1$); exact (solid), Eq.~\eqref{eq:LL} (dashed), well-bottom exponent shifted to the exact value at $\epsilon_2=4.5K_e$ (dotted); gray line, $1/2\pi T_1$ of the device.}
\label{fig:kcat}
\end{figure*}

\emph{Measured splittings.} Venkatraman \emph{et al.}~\cite{Venkatraman2024} measured the splitting of the ground pair of a single squeezed Kerr oscillator by tunnel-driven Rabi oscillations, as a function of the squeezing drive $\epsilon_2$ at five detunings. Their Hamiltonian $\Delta_e\hat a^\dagger\hat a-K_e\hat a^{\dagger2}\hat a^2+\epsilon_2(\hat a^{\dagger2}+\hat a^2)$ is $-2K_e/(Kh)$ times ours for one oscillator, with $\Delta_e/K_e=-2(\Delta_1+Kh)/(Kh)$ and $\epsilon_2/K_e=p/(Kh)$; its degeneracies at $\Delta_e=2mK_e$, $m=0,1,2,\dots$, lie at $\Delta_1=-(m+1)Kh$ (Sec.~\ref{sec:hybrid}). The measured detunings, $\Delta_e/K_e=1$, $3$, $5$, $7$ and $8.9$, are maxima of the splitting on the side $\Delta_1<-Kh$, where the two sign states are joined by two complex tunneling paths that interfere~\cite{Marthaler2007PRA}; the oscillators of the networks have $\Delta_i>0$ and a single path. We read the 118 points of their Fig.~2 from the vector graphics of the published figure. Under this mapping our exact splitting reproduces their diagonalization curves within $1\%$ and the data within a median $|\ln|$ of $0.01$--$0.15$ per detuning [Fig.~\ref{fig:kcat}(a)]; the largest deviations, down to $e^{-0.66}$, occur at the smallest splittings of the largest detunings, where the authors attribute them to dissipation. Over the measured range the data decay along $\epsilon_2$ at $0.44$--$0.68$ of the rate of the well-bottom exponent, and the exact splitting at $0.42$--$0.46$.

With two paths, Eq.~\eqref{eq:LL} becomes $(2\omega/\pi)\,e^{-2\,\mathrm{Re}\,\SE/h}\,|\cos(2\,\mathrm{Im}\,\SE/h)|$, with $\SE$ the complex barrier integral at the level. At $\epsilon_2=2K_e$ it places the zeros within $0.06K_e$ of the exact ones at even $\Delta_e/K_e$ and follows the exact splitting between them; the same expression at the well bottom places the zeros at odd $\Delta_e/K_e$, where the measured maxima are [Fig.~\ref{fig:kcat}(b)]. With the two-path cosine, the action at the level places the zeros near the observed degeneracies, as in the WKB treatment of these zeros~\cite{Marthaler2007PRA,Venkatraman2024}. At most measured points, however, the zero-point level reaches the classically allowed region around the saddle points between the wells, and the barrier integral is not defined. The exception is $\Delta_e=K_e$ at $\epsilon_2/K_e=0.85$--$1.29$ (18 points): there the measured slope is $1.02$ times that of the two-path Eq.~\eqref{eq:LL} and $0.62$ times the well-bottom slope, and Eq.~\eqref{eq:LL} lies $e^{0.51}$ above the data. With quantized levels and the two saddles connected uniformly, Eq.~\eqref{eq:ring} of Sec.~\ref{sec:twosaddles} covers all 118 points.

No splitting has been measured against the drive at $\Delta_1>0$. For the same device ($K_e/2\pi=316.8$~kHz, $T_1=20~\mu$s) and $\Delta_1=0.4$, $0.8$, $1.2$ at $h=1$ ($\Delta_e/K_e=-2.8$, $-3.6$, $-4.4$), the exact splitting falls from $0.42$--$0.55$~MHz where the barrier becomes deep ($\epsilon_2/K_e=2.6$--$3.7$) to $7$, $20$ and $50$~kHz at $\epsilon_2=6K_e$, at $0.65$, $0.63$ and $0.60$ of the well-bottom rate, and stays above $1/(2\pi T_1)=8$~kHz except for $\Delta_1=0.4$ beyond $\epsilon_2\approx5.9K_e$ [Fig.~\ref{fig:kcat}(c)].

\emph{The network.} At the five pumps $\pd+(-1.5,-0.75,0,0.75,1.5)$ of every crossing with measured curves (145 crossings) we compare Eq.~\eqref{eq:LL} with the measured $\Dc(p)$ of Sec.~\ref{sec:measured} (Table~\ref{tab:ll}, Fig.~\ref{fig:coupling}). For the deep crossings in every group, the slope of $\ln\Delta_{\mathrm{LL}}$ along the crossing is $0.93$--$1.17$ times the measured one, against $1.5$--$1.8$ for the well-bottom exponent, and the coupling at the crossing is reproduced to $e^{0.30}$--$e^{0.53}$ for single flips; the well-bottom exponent misses it by $e^{-3.2}$ to $e^{-8.7}$. For two flips at four oscillators the two $Z_2$ paths (Sec.~\ref{sec:zero}) are added, as their couplings have the same sign at the detunings $\Delta_i=\xi_0\sum_j|J_{ij}|$ used here and add in the even sector, and give $e^{-0.49}$ to $e^{-0.05}$; with the transverse zero-point energy the two-flip values come within $e^{0.10}$ at four oscillators and $e^{-0.22}$ at six, while single flips change by less than $0.06$. The action at the zero-point energy is a median half of the well-bottom action, and the zero-point energy of the tunneling mode is a median $1.9$ in the units of $\Hcl$. Part of the excess for single flips is already present for one oscillator, where Eq.~\eqref{eq:LL} lies above the exact splitting by a median $e^{0.28}$, $e^{0.19}$ and $e^{0.14}$ at $h=1$, $0.7$ and $0.5$ ($\Delta_1=0.8$): it is the error of the harmonic zero-point level at these $h$, not an effect of the network, and Sec.~\ref{sec:uniform} removes it. Shallow single flips ($\Sp<1$) are outside the range of Eq.~\eqref{eq:LL}: their slope ratio is $0.58$, since the level lies close to the barrier top, where the Kemble form flattens and the harmonic level is not accurate.

\begin{table*}[tp]
\caption{The coupling curve from the landscape. Medians per group of the within-crossing slope of the model divided by the measured slope of $\ln\Dc(p)$ over $\pd\pm1.5$, and of $\ln\Delta_{\mathrm{model}}-\ln\Dc$ at $\pd$: well-bottom exponent $-2\SE/h$, Eq.~\eqref{eq:LL}, and Eq.~\eqref{eq:LL} with the transverse zero-point energy. Two-flip rows at $n=4$ add the two $Z_2$ paths.}
\label{tab:ll}
\begin{ruledtabular}
\begin{tabular}{llccccccc}
set & $\dH$ & pts & \multicolumn{2}{c}{well bottom} & \multicolumn{2}{c}{Eq.~\eqref{eq:LL}} & \multicolumn{2}{c}{with transverse} \\
 & & & slope & at $\pd$ & slope & at $\pd$ & slope & at $\pd$\\
\hline
$n=4$, $h=1$ & 1 & 13 & $1.71$ & $-3.94$ & $0.96$ & $+0.41$ & $0.92$ & $+0.45$\\
 & 2 & 6 & $1.74$ & $-8.74$ & $1.17$ & $-0.05$ & $1.16$ & $+0.06$\\
$n=4$, $h=0.7$ & 1 & 14 & $1.57$ & $-3.85$ & $0.99$ & $+0.31$ & $0.99$ & $+0.37$\\
 & 2 & 5 & $1.61$ & $-8.51$ & $1.13$ & $-0.49$ & $1.10$ & $-0.10$\\
$n=4$, $h=0.5$ & 1 & 12 & $1.52$ & $-3.68$ & $0.96$ & $+0.30$ & $0.96$ & $+0.32$\\
 & 2 & 4 & $1.51$ & $-7.91$ & $1.08$ & $-0.31$ & $1.06$ & $+0.03$\\
$n=6$, $h=1$ & 1 & 4 & $1.73$ & $-3.22$ & $0.93$ & $+0.53$ & $0.93$ & $+0.56$\\
 & 2 & 5 & $1.80$ & $-7.04$ & $1.12$ & $+0.11$ & $1.12$ & $-0.22$\\
$n=4$, $\Sp<1$ & 1 & 56 & $1.90$ & $-2.53$ & $0.58$ & $+0.46$ & $0.57$ & $+0.49$\\
 & 2 & 26 & $1.86$ & $-5.67$ & $0.96$ & $+0.05$ & $0.93$ & $+0.94$\\
\end{tabular}
\end{ruledtabular}
\end{table*}

\emph{The semiclassical coupling in the dynamics.} With the coupling of Eq.~\eqref{eq:LL} in place of the measured one, and the measured level difference kept, the two-level problem of Sec.~\ref{sec:tls} reproduces the failure of the 566 informative linear sweeps of the deep four-oscillator crossings to a median $9\%$, 96\% of them within a factor of two; with the measured coupling the same integration gives $1.0\%$. On the slow runs, whose exponent contains the square of the coupling, the error is $24\%$ ($20\%$ for single flips, $65\%$ for two flips), and on the fast runs the success is given to $19\%$. For the two-flip crossings alone (181 informative sweeps on 15 crossings) the error is $9.5\%$ with the two paths added and $15\%$ with one. The transverse zero-point energy gives $9.1\%$ and lowers the error of their slow runs from $65\%$ to $49\%$, and the hybrid coupling of Sec.~\ref{sec:zero} gives $8.1\%$ and $23\%$. Between the five pumps $\pd-1.5,\dots,\pd+1.5$ at which Eq.~\eqref{eq:LL} was evaluated, $\ln\Delta_{\mathrm{LL}}$ is interpolated linearly, and extrapolated beyond them.

\subsection{Single flips: uniform quantization through the barrier top}
\label{sec:uniform}

Equation~\eqref{eq:LL} takes the level from the harmonic expansion of the wells and the frequency from their bottoms, and it ends where that level reaches the barrier. For a single flip neither approximation is needed. The tunneling of one oscillator in a classically relaxing network is a problem of one degree of freedom, whose levels can be quantized semiclassically at any energy, below and above the barrier.

\emph{One degree of freedom.} Let $k$ be the flipped oscillator and $x$ its coordinate, and let the spectators relax at every $x$ as in Eq.~\eqref{eq:U}, $W(x)=\min_{\bm x_R}V(x,\bm x_R)$ with the spectator signs of $A$. The Weyl symbol of $h\hat H_{\mathrm{hyb}}$ for $Q=\{k\}$ is the classical Hamiltonian
\begin{equation}
\begin{aligned}
H_1(x,y)&=W(x)+m(x)\,y^2+\frac K2\,y^4,\\
m(x)&=\Delta_k+p+Kx^2,
\end{aligned}
\label{eq:H1}
\end{equation}
with $\hbar_{\mathrm{eff}}=h/2$. $W$ has one well for each configuration, separated by a barrier with top $V_b$ at $x_b$. At energy $E$ the momentum in a well is $y(x)$ with $my^2+\tfrac K2y^4=E-W$, and under the barrier it is $i\eta(x)$ with $m\eta^2-\tfrac K2\eta^4=W-E$, the one-dimensional case of Eq.~\eqref{eq:G}. The phase integrals
\begin{equation}
\alpha_{A,B}(E)=\frac2h\int_{\mathrm{well}}y\,dx,\qquad\theta(E)=\frac2h\int_{\mathrm{barrier}}\eta\,dx,
\label{eq:phases}
\end{equation}
run between the classical turning points. A well taken alone has its Bohr--Sommerfeld ground level at $\alpha=\pi/2$ and the level spacing $\omega=\pi/(h\,\partial\alpha/\partial E)$ in units of $K$. The two wells differ in depth, and the coupling is defined at resonance: as in the hybrid model, a tilt $fx$ is added to $W$ and the coupling is the smallest splitting of the two lowest levels as a function of $f$.

\emph{Level below the barrier.} When the tilt has brought the ground levels of the two wells to a common energy $E_0<V_b$, the splitting is
\begin{equation}
\Delta_{\mathrm s}=\sqrt{\frac{\pi}{e}}\;\frac{\sqrt{\omega_A\omega_B}}{\pi}\;e^{-\theta(E_0)},
\label{eq:std}
\end{equation}
the Landau--Lifshitz expression with the quantized level, the frequencies at that level, and the factor $\sqrt{\pi/e}=1.075$ by which the WKB amplitude of a ground state has to be corrected at its turning points~\cite{Furry1947,Garg2000}. With the quantized level in place of the harmonic one, the frequencies at that level in place of those at the well bottoms, and this factor, the excess of Eq.~\eqref{eq:LL} disappears: for one oscillator, where Eq.~\eqref{eq:LL} lies $e^{0.12}$--$e^{0.28}$ above the exact splitting, Eq.~\eqref{eq:std} is within $e^{-0.01}$--$e^{0.04}$ in median over the same pumps, and its decay rate is $0.98$--$1.01$ of the exact one. The harmonic zero-point energy is $3$--$7\%$ too large, and at these $h$ the exponent is sensitive to it.

Equation~\eqref{eq:std} still ends at the barrier top, where $\theta$ and the frequencies vanish; within a quarter of a barrier quantum of the top it is already off by $e^{-0.25}$. In the networks the level is close to the top. At the diabatic crossing the level of a deep single flip lies a median $0.58$, $0.78$ and $0.93$ of $h\omega_b$ below $V_b$ at $h=1$, $0.7$ and $0.5$, where $\omega_b=[-\tfrac12W''(x_b)\,m(x_b)]^{1/2}$ is the frequency of the inverted barrier, and $0.32$ for the shallow ones; toward lower pumps it rises above the barrier.

\emph{Through the barrier top.} The quantization of a double well can be made uniform in the energy by connecting the two wells through the exact solution of the parabolic barrier~\cite{MillerGood1953,FordHillWakanoWheeler1959,Miller1968}, as worked out for double wells in Refs.~\cite{Connor1969,Child1974,ChildBook}. For the lowest pair of levels of $H_1$ we use it in the form
\begin{align}
&\sqrt{1+\chi^2}\,\cos\big(\alpha_A+\alpha_B-\varphi\big)+\cos\big(\alpha_A-\alpha_B\big)=0,\label{eq:uni}\\
&\chi=\sqrt{\frac{\pi}{e}}\,e^{-\theta},\qquad
\varphi=\arg\Gamma\Big(\frac12-\frac{i\theta}{\pi}\Big)+\frac\theta\pi\ln\Big|\frac\theta\pi\Big|-\frac\theta\pi .\nonumber
\end{align}
For $E>V_b$ the phases $\alpha_{A,B}$ run from the outer turning points to $x_b$, and $\theta=-\pi(E-V_b)/(h\omega_b)$ is negative. The two lowest roots $E_0<E_1$ are those with $\alpha_A+\alpha_B-\varphi=\pi\mp\zeta$, $\cos\zeta=\cos(\alpha_A-\alpha_B)/\sqrt{1+\chi^2}$, and the coupling of the single flip is
\begin{equation}
\Delta_{\mathrm u}(p)=\min_f\frac{E_1-E_0}{h}.
\label{eq:Du}
\end{equation}
Deep under the barrier $\chi\to0$ and $\varphi\to0$: away from resonance Eq.~\eqref{eq:uni} gives the Bohr--Sommerfeld levels of the separate wells, and at resonance the splitting~\eqref{eq:std}. Far above the barrier $\chi\to\infty$, and the roots are the levels $\alpha_A+\alpha_B=\pi/2$ and $3\pi/2$ of the merged well. Between the two limits the condition contains no parameter. The factor $\sqrt{\pi/e}$ in $\chi$ is that of Eq.~\eqref{eq:std}, kept at all energies; near and above the top, where $\chi\gtrsim1$, the levels depend on it only weakly.

\begin{figure*}[tp]
\centering
\includegraphics[width=\textwidth]{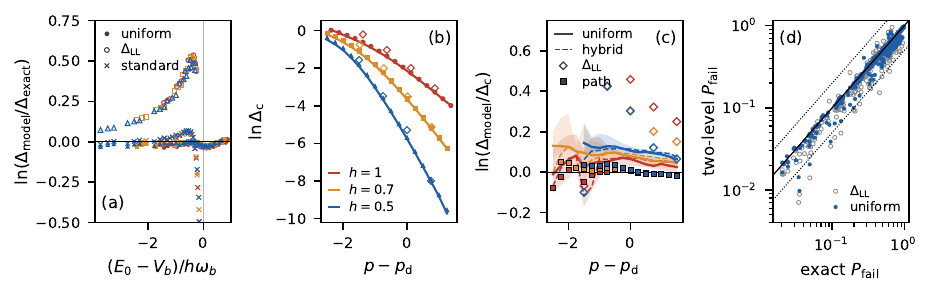}
\caption{Single-flip coupling from path-uniform semiclassical tunneling and one classical degree of freedom; red, orange and blue: $h=1$, $0.7$ and $0.5$. (a) Single Kerr oscillator at $\Delta_1=0.4$, $0.8$ and $1.2$, 13 pumps from $\Delta_1+0.15$ to $\Delta_1+5$: logarithm of the model splitting over the exact one against the position of the lower level relative to the barrier top, for Eq.~\eqref{eq:uni} (filled), Eq.~\eqref{eq:LL} where its harmonic level is below the top (open) and Eq.~\eqref{eq:std} (crosses). (b) Instance \#771: measured coupling (lines), Eq.~\eqref{eq:uni} (filled symbols) and Eq.~\eqref{eq:LL} (diamonds). (c) Four-oscillator single flips with $\Sp\ge1$: median of $\ln(\Delta_{\mathrm{model}}/\Dc)$ against the pump for Eq.~\eqref{eq:uni} (solid; band: quartiles), the hybrid coupling (dashed), Eq.~\eqref{eq:LL} (diamonds) and the path Hamiltonian~\eqref{eq:path} (squares). (d) Failure probability of the exact linear sweeps of these crossings against the two-level problem with the measured level difference and the coupling of Eq.~\eqref{eq:uni} (filled) or of Eq.~\eqref{eq:LL} (open); lines: equality and factors of two.}
\label{fig:uni}
\end{figure*}

\emph{One oscillator.} For a single KPO, $W=(\Delta_1-p)x^2+\tfrac K2x^4$ and no tilt is needed. At $\Delta_1=0.4$, $0.8$ and $1.2$, $h=1$, $0.7$ and $0.5$ and 13 pumps from $\Delta_1+0.15$, just above the bifurcation, to $\Delta_1+5$, Eq.~\eqref{eq:uni} gives the exact splitting with a median deviation of $-1.7\%$ and a largest one of $4.0\%$ (117 points); on 44 of them the lower level is above the barrier top [Fig.~\ref{fig:uni}(a)]. Without the factor $\sqrt{\pi/e}$ the largest deviation is $11\%$.

\emph{The network.} For the 99 single-flip crossings with measured curves (39 with $\Sp\ge1$ and 56 shallow ones at four oscillators, four at six) we evaluated $\Delta_{\mathrm u}$ from $\pd-2.5$ to $\pd+1.5$ in steps of $0.25$. Both configurations are minima of $V$ at 1495 of the 1582 pumps, and a coupling is obtained at all of them (Table~\ref{tab:uni}, Fig.~\ref{fig:uni}; Appendix~\ref{app:gmh}). Three comparisons separate the approximations involved. First, $H_1$ is the classical limit of the hybrid model with one quantum mode, and Eq.~\eqref{eq:uni} reproduces the resonance gap of that model at the 878 pumps where it was computed with a median deviation of $-1.3\%$, $90\%$ within $2.3\%$ and none beyond $4.3\%$: the semiclassical quantization is not the limiting approximation. Second, against the measured coupling $\Delta_{\mathrm u}$ is $e^{0.07}$, $e^{0.08}$ and $e^{0.11}$ at the crossing for $h=1$, $0.7$ and $0.5$ and $e^{0.04}$ at six oscillators, where Eq.~\eqref{eq:LL} has $e^{0.30}$--$e^{0.53}$, and it stays within $e^{-0.01}$--$e^{0.14}$ in median over the whole pump range. Its decay rate at the crossing is $1.02$ times the measured one at all three $h$, and $g$ computed from it with the measured level slope is $1.06$--$1.14$ times the measured $g$. The excess of $7$--$11\%$ is shared with the hybrid coupling. It belongs to the spectators, which in both models follow the flipped oscillator without inertia; the path Hamiltonian of Sec.~\ref{sec:path} removes it. Third, at the pumps where the level is above the barrier or the barrier is absent, and Eq.~\eqref{eq:std} does not exist, $\Delta_{\mathrm u}$ is within a median $10\%$, $10\%$ and $16\%$ of the measured coupling.

\begin{table*}[tp]
\caption{Coupling of single flips from Eq.~\eqref{eq:uni} against the measured coupling, medians per group: decay rate over $\pd\pm0.5$ divided by the measured one, for Eq.~\eqref{eq:uni} and for the hybrid coupling; $\ln(\Delta_{\mathrm{model}}/\Dc)$ at the crossing for both; $g$ from Eq.~\eqref{eq:uni} and the measured level slope, divided by the measured $g$; position of the level at the crossing; pumps of the measured curves at which the level is above the barrier top or no barrier exists, and median $|\ln(\Delta_{\mathrm u}/\Dc)|$ there.}
\label{tab:uni}
\begin{ruledtabular}
\begin{tabular}{lccccccccc}
set & crossings & \multicolumn{2}{c}{decay rate} & \multicolumn{2}{c}{$\ln(\Delta/\Dc)$ at $\pd$} & $g/g_{\mathrm{meas}}$ & $\dfrac{E_0-V_b}{h\omega_b}$ & \multicolumn{2}{c}{above the top}\\
 & & Eq.~\eqref{eq:uni} & hybrid & Eq.~\eqref{eq:uni} & hybrid & & & pumps & $|\ln|$\\
\hline
$n=4$, $h=1$ & 13 & $1.015$ & $1.011$ & $+0.07$ & $+0.07$ & $1.06$ & $-0.58$ & 26 & $0.10$\\
$n=4$, $h=0.7$ & 14 & $1.017$ & $1.013$ & $+0.08$ & $+0.09$ & $1.11$ & $-0.78$ & 23 & $0.10$\\
$n=4$, $h=0.5$ & 12 & $1.015$ & $1.007$ & $+0.11$ & $+0.11$ & $1.14$ & $-0.93$ & 22 & $0.16$\\
$n=6$, $h=1$ & 4 & $0.986$ & $0.984$ & $+0.04$ & $+0.05$ & $1.11$ & $-0.59$ & 11 & $0.25$\\
$n=4$, $\Sp<1$ & 56 & $0.923$ & $0.840$ & $+0.14$ & $+0.11$ & $1.16$ & $-0.32$ & 145 & $0.13$\\
\end{tabular}
\end{ruledtabular}
\end{table*}

Shallow single flips, which Eq.~\eqref{eq:LL} does not describe, are covered: their coupling at the crossing is given to $e^{0.14}$ and their decay rate to $0.92$ of the measured one, where Eq.~\eqref{eq:LL} has $0.58$ and Eq.~\eqref{eq:std} $0.67$.

\emph{The barrier top and the third-level contact.} The position of the level explains which crossings have the contact of Sec.~\ref{sec:boundary}. Let $p_b$ be the lowest pump at which the common ground level of the two wells lies below the barrier top. On the 22 deep single flips with a contact, $p_b$ is a median $0.87$ below $\pd$ (quartiles $1.08$ and $0.69$), and the contact lies a median $0.93$ below $p_b$ (correlation of the two pumps $0.72$). On the 17 without contact $p_b$ is a median $2.13$ below $\pd$ (quartiles $2.25$ and $1.69$), at the lower end of the measured curves. The condition $p_b>\pd-1.5$ holds on all 22 crossings with a contact and on three of the 17 without, and $p_b$ separates the two groups with an area under the receiver operating characteristic (ROC) curve of $0.955$. The kink of the measured curves thus belongs to the formation of the pair. Below $p_b$ the lowest level lies above the barrier, the two wells do not hold separate states, and the level that will be the upper member of the pair is a level of the merged well that still exchanges character with the next one. Shallow crossings reach the barrier top only $0.34$ below $\pd$, and 44 of the 52 have a contact.

\emph{Dynamics.} With $\Delta_{\mathrm u}$ in place of the measured coupling, the measured level difference, and the start of Sec.~\ref{sec:boundary}, the two-level problem gives the failure of the 385 informative linear sweeps of the 39 deep four-oscillator single flips to a median $4.1\%$, $99\%$ of them within a factor of two [Table~\ref{tab:unidyn}, Fig.~\ref{fig:uni}(d)]. Equation~\eqref{eq:LL} gives $9.0\%$ on the same runs, the hybrid coupling $5.4\%$, and the measured coupling $1.6\%$. The error is $3.4\%$, $4.1\%$ and $4.4\%$ at $h=1$, $0.7$ and $0.5$; it is $12\%$ and $8\%$ at $T=20$ and $28$, where part of the population leaves the two levels (Sec.~\ref{sec:regimes}), and $2$--$5\%$ from $T=40$ to $900$. On the slow runs, whose exponent contains the square of the coupling, it is $7.0\%$ against $20\%$ for Eq.~\eqref{eq:LL}, and the success of the fast runs is given to $13\%$ against $18\%$. For the shallow single flips the failure comes to $18\%$, half the error of Eq.~\eqref{eq:LL}. On the four six-oscillator single flips (26 informative sweeps, started at the lower end of the measured curves) $\Delta_{\mathrm u}$ gives $29\%$, the hybrid coupling $28\%$ and Eq.~\eqref{eq:LL} $47\%$; with the measured coupling the two-level problem is itself at $24\%$ on these four crossings.

\begin{table}[htbp]
\caption{Two-level problem with the measured level difference and five couplings against the exact linear sweeps of the four-oscillator single flips, informative runs: median $|\ln(P_{\mathrm{pred}}/P_{\mathrm{fail}})|$ (fraction within a factor of two), the same on the slow runs ($P_{\mathrm{fail}}\le0.2$), and the median error of the success on the fast runs ($P_{\mathrm{succ}}\le0.35$). $\Sp\ge1$: 385 runs on 39 crossings (83 slow, 92 fast); $\Sp<1$: 333 runs on 52 crossings (140 slow, 14 fast).}
\label{tab:unidyn}
\begin{ruledtabular}
\begin{tabular}{llccc}
set & coupling & all & slow & fast\\
\hline
$\Sp\ge1$ & measured & $0.016$ ($1.00$) & $0.012$ & $0.043$\\
 & Eq.~\eqref{eq:path} & $0.029$ ($1.00$) & $0.048$ & $0.061$\\
 & Eq.~\eqref{eq:uni} & $0.041$ ($0.99$) & $0.070$ & $0.133$\\
 & hybrid & $0.054$ ($0.99$) & $0.094$ & $0.159$\\
 & Eq.~\eqref{eq:LL} & $0.090$ ($0.97$) & $0.200$ & $0.184$\\
$\Sp<1$ & measured & $0.092$ ($0.95$) & $0.051$ & $0.319$\\
 & Eq.~\eqref{eq:path} & $0.179$ ($0.81$) & $0.156$ & $0.439$\\
 & Eq.~\eqref{eq:uni} & $0.183$ ($0.80$) & $0.150$ & $0.485$\\
 & hybrid & $0.224$ ($0.79$) & $0.203$ & $0.478$\\
 & Eq.~\eqref{eq:LL} & $0.369$ ($0.67$) & $0.462$ & $0.573$\\
\end{tabular}
\end{ruledtabular}
\end{table}

\subsection{Two-saddle interference in a single Kerr cat}
\label{sec:twosaddles}

For $\Delta_1<-p$ a single oscillator has a different classical structure, and this is where the splittings of Ref.~\cite{Venkatraman2024} were measured (Sec.~\ref{sec:llharm}). $\Hcl$ then has its two minima on the $x$ axis, a maximum at the origin, and two saddles at $(0,\pm y_s)$, $y_s^2=-(\Delta_1+p)/K$, with energy $E_s=-(\Delta_1+p)^2/2K$. Below $E_s$ the energy contour consists of two lobes around the minima, and above it of an outer and an inner contour around the origin. At position $x$ the momentum has the two branches $y_{o,i}^2=[-a\pm(a^2-2KW)^{1/2}]/K$, with $a=\Delta_1+p+Kx^2$ and $W=V-E$; they are real on the contours and complex between the lobes. Each lobe is closed by the two saddles, as a well of a rotor hindered by a twofold barrier is closed by two maxima~\cite{Miller1968,Child1974}. At a saddle the wave arriving on the outer arc of a lobe is reflected into the inner arc of the same lobe or transmitted into the outer arc of the other one, with the amplitudes $-ie^{-i\varphi}/\sqrt{1+\chi^2}$ and $\chi e^{-i\varphi}/\sqrt{1+\chi^2}$ of the parabolic barrier. The parity $(x,y)\to(-x,-y)$ maps one lobe on the other, and the wave on the two arcs of one lobe closes on itself (Appendix~\ref{app:gmh}) for the states of even ($+$) and odd ($-$) parity when
\begin{equation}
\begin{aligned}
\cos\big(\alpha_--\varphi\big)&=\pm\frac{\chi}{\sqrt{1+\chi^2}}\,\sin\alpha_+,\\
\alpha_\pm&=\frac2h\big(\mathcal A_o\pm\mathcal A_i\big),
\end{aligned}
\label{eq:ring}
\end{equation}
where $\mathcal A_{o,i}=\int_{x>0}\mathrm{Re}\,y_{o,i}\,dx$ and $\chi=\sqrt{\pi/e}\,e^{-\theta}$ as in Eq.~\eqref{eq:uni}, with $\theta=(4/h)\int_{x>0}|\mathrm{Im}\,y_o|\,dx$ for $E<E_s$ and $\theta=-\pi(E-E_s)/(h\omega_s)$ above; $\omega_s=2[p\,|\Delta_1+p|]^{1/2}$ is the frequency of the saddles and $\varphi$ the function of Eq.~\eqref{eq:uni}. $\alpha_-$ is the phase of one lobe. A lobe meets a saddle twice in a period, so that $\varphi$ enters it once, where each well of Eq.~\eqref{eq:uni}, which meets its barrier once, carries $\varphi/2$. $\alpha_+$ is the phase between the two tunneling paths and takes the place of the phase of the boundary condition of the rotor; the sine results from the turning points of the outer and of the inner arc on the $x$ axis, whose phases have opposite signs. Deep below the saddles Eq.~\eqref{eq:ring} gives the two-path splitting $\sqrt{\pi/e}\,(2\omega/\pi)\,e^{-\theta}|\sin\alpha_+|$ at the quantized level, the form used in Sec.~\ref{sec:llharm} with the factor of Eq.~\eqref{eq:std}. Far above them it gives the Bohr--Sommerfeld levels of the outer contour with alternating parity. The splitting is $|E_--E_+|/h$ for the lowest root of each parity.

\begin{figure}[htbp]
\centering
\includegraphics[width=\columnwidth]{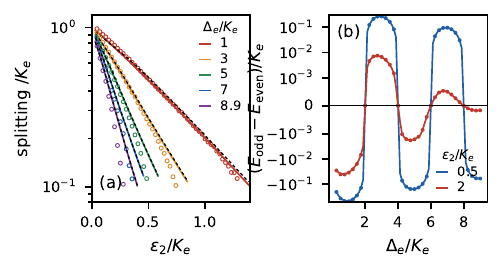}
\caption{Uniform quantization with two saddles, Eq.~\eqref{eq:ring}, for one Kerr oscillator at $\Delta_1<-p$, in the units of Ref.~\cite{Venkatraman2024}. (a) Splitting of the ground pair against the squeezing drive at $\Delta_e/K_e=1$, $3$, $5$, $7$ and $8.9$: measured (circles), exact (solid) and Eq.~\eqref{eq:ring} (dashed). (b) Signed splitting against the detuning at $\epsilon_2/K_e=0.5$ and $2$: exact (lines) and Eq.~\eqref{eq:ring} (dots); the axis is linear below $10^{-3}$.}
\label{fig:ring}
\end{figure}

All 118 measured points lie in this range, with the lower level between $2.1$ and $0.05$ saddle quanta $h\omega_s$ below $E_s$. Equation~\eqref{eq:ring} gives the exact splitting at these points with a median deviation of $+1.5\%$ and a largest one of $4.2\%$ [Fig.~\ref{fig:ring}(a)], the accuracy of Eq.~\eqref{eq:uni} for one saddle. The median is $+3.7\%$, $+1.5\%$, $+0.9\%$, $+0.7\%$ and $+0.6\%$ at $\Delta_e/K_e=1$, $3$, $5$, $7$ and $8.9$. On the 29 points at the smallest drives, where the barrier between the well bottoms and the saddles holds less than $0.75$ quantum, the largest deviation is $2.0\%$. Without the factor $\sqrt{\pi/e}$ the median is $-5.7\%$ and the largest deviation $6.9\%$. Against the detuning, the splitting of Eq.~\eqref{eq:ring} vanishes at $\Delta_e=2mK_e$, $m=1,\dots,4$, where the roots of the two parities coincide to $10^{-9}$, for $\epsilon_2/K_e=0.5$, $1$ and $2$; the parity order agrees with the exact one at every detuning, and away from the zeros the deviation is a median $1\%$ and at most $6.4\%$ [Fig.~\ref{fig:ring}(b)]. The measured splittings differ from Eq.~\eqref{eq:ring} by a median $-2.5\%$, $-2.8\%$, $-5.8\%$, $-9.9\%$ and $-16\%$ at the five detunings, and from the exact diagonalization by $+1.4\%$, $-1.2\%$, $-4.7\%$, $-8.9\%$ and $-15\%$; over all points their median distance is $3.9\%$ from the former and $3.1\%$ from the latter.

\subsection{Path-uniform semiclassical tunneling and two-flip perturbation}
\label{sec:path}

\emph{Path of the network.} In $H_1$ the spectators relax at every position of the flipped oscillator and carry no momentum. Both restrictions are lifted by taking the one degree of freedom along the tunneling path of the whole network. Let $\bm X(s)$ be the path of least action~\eqref{eq:SE} between the two minima, with arc length $s$ and unit tangent $\bm t(s)$, and let the momenta point along $\bm u=M^{-1}\bm t$, the direction that maximizes $\bm\eta\cdot\bm t$ for the quadratic part of $G$ [Eq.~\eqref{eq:G}]. On the path the classical Hamiltonian is
\begin{equation}
\begin{aligned}
H_{\mathrm{path}}(s,\pi)&=V(\bm X(s))+m(s)\,\pi^2+\frac{k_4(s)}2\,\pi^4,\\
m&=\frac1{\bm t\cdot M^{-1}\bm t},\qquad k_4=\frac{K\sum_ku_k^4}{(\bm t\cdot\bm u)^4},
\end{aligned}
\label{eq:path}
\end{equation}
continued beyond the minima along the end tangents of the path. Quantizing its lowest pair of levels with Eq.~\eqref{eq:uni} defines \emph{path-uniform semiclassical tunneling}, yielding the coupling $\Delta_{\mathrm{path}}$ as in Eq.~\eqref{eq:Du}. For one oscillator $H_{\mathrm{path}}=H_1$.

We evaluated $\Delta_{\mathrm{path}}$ at the pumps of Table~\ref{tab:uni}, $\pd-2.5$ to $\pd+1.5$ in steps of $0.25$, for the 99 single flips (1215 pumps inside the measured curves). On the deep four-oscillator crossings it lies below $\Delta_{\mathrm u}$ by a median $4.9\%$, $7.3\%$ and $10\%$ at $h=1$, $0.7$ and $0.5$. The difference scales as $1/h$: the moving spectators add $0.025$ to the action. This closes the distance to the measured coupling. At the crossing $\ln(\Delta_{\mathrm{path}}/\Dc)$ is $+0.007$, $+0.005$ and $+0.010$ at the three $h$, where $\Delta_{\mathrm u}$ has $+0.07$, $+0.08$ and $+0.11$, and over all pumps the median distance is $2.0\%$ (quartiles of the deviation $-1.5\%$ and $+3.5\%$; 564 pumps), against $8.3\%$ for $\Delta_{\mathrm u}$ and $8.8\%$ for the hybrid coupling on the 559 pumps at which all three exist [Fig.~\ref{fig:uni}(c)]. From the crossing upward the distance is $1.0$--$1.7\%$. Below the crossing it grows, to $3\%$ between $\pd-1$ and $\pd-0.5$ and to $5$--$13\%$ further down, where the level approaches the barrier top and 15 to 38 of the 39 crossings have a measured curve. The decay rate over $\pd\pm0.75$ is $1.008$ times the measured one. At six oscillators the distance is $2.3\%$ ($4.7\%$ and $5.7\%$ for $\Delta_{\mathrm u}$ and the hybrid coupling), and for the shallow single flips $5.2\%$ ($11\%$ for both). The classical formula is thus closer to the coupling of the exact network than the hybrid model with its quantized oscillator, because the hybrid model relaxes the spectators adiabatically.

In the two-level problem of Table~\ref{tab:unidyn}, $\Delta_{\mathrm{path}}$ gives the failure of the 385 sweeps of the deep single flips to a median $2.9\%$, all of them within a factor of two, where the measured coupling gives $1.6\%$ and $\Delta_{\mathrm u}$ $4.1\%$. The error is $3.5\%$, $2.5\%$ and $2.8\%$ at $h=1$, $0.7$ and $0.5$; it is $12\%$ and $7\%$ at $T=20$ and $28$, and $1$--$4\%$ from $T=40$ to $1300$. On the slow runs it is $4.8\%$, and the success of the fast runs is given to $6.1\%$, half the error of $\Delta_{\mathrm u}$. The shallow single flips ($18\%$) and the six-oscillator ones ($30\%$) do not change; there the two-level problem with the measured coupling is itself at $9\%$ and $24\%$.

$H_{\mathrm{path}}$ omits the zero-point motion transverse to the path. Let $Z_\perp(s)$ be half the sum of the harmonic frequencies of the $n-1$ modes transverse to $\bm t$. For the deep single flips $hZ_\perp$ at the top of the path differs from its value at the minima by a median $-0.006$, and adding $hZ_\perp$ to $V$ changes the coupling by $0.4\%$. A single flip is a problem of one degree of freedom because the spectators keep their frequencies along the path.

\emph{Two flips.} The same construction fails for two flips. On the 40 two-flip crossings with measured curves (184 pumps; the two $Z_2$ paths added at four oscillators) $\Delta_{\mathrm{path}}$ lies below the measured coupling by a median $e^{1.7}$ for the deep four-oscillator crossings (quartiles $e^{1.0}$ and $e^{2.5}$), $e^{1.7}$ for the shallow ones and $e^{2.3}$ at six oscillators; on the same deep crossings Eq.~\eqref{eq:LL} is at $e^{-0.23}$, with the transverse zero-point energy at $e^{-0.15}$, and the hybrid coupling at $e^{-0.37}$. For two coupled oscillators with $\Delta=0.3$, $\xi_0J_{12}=0.15$--$0.6$, $p=1.25$--$3$ and $h=0.5$--$1$, the exact splitting of the pair of aligned configurations is above $\Delta_{\mathrm{path}}$ by a median $e^{3.9}$ (72 isolated doublets). The transverse zero-point energy is no longer constant along the path: between the minima and the top $hZ_\perp$ drops by a median $0.40$ for the deep crossings, $1.2$ for the shallow ones, $1.8$ at six oscillators and $1.6$ for the two oscillators. Nor can it be restored as a zero-point energy. Where the path of the two oscillators is straight, $V+hZ_\perp$ still leaves the splitting $e^{1.15}$ too small (61 points). The transverse mode in the plane of the two flipped oscillators is their relative coordinate; its curvature at the top is negative at 69 of the 72 points, and the least actions of paths on which the two oscillators flip together and one after the other differ by a median $2.4\%$ ($2.6\%$ for the deep crossings of the networks). In the networks the least-action path is bent, a median $18\%$ longer than the straight line, and $Z_\perp$ along it turns with the tangent. Two flips are therefore not a problem of one degree of freedom along one path.

\emph{Two flips in second order.} A two-flip crossing has two intermediate configurations $C_k$, $k=i,j$, in which only oscillator $k$ of the two has flipped. Each is one flip from $A$ and one from $B$, and where it is a minimum of $V$ both flips have a path Hamiltonian~\eqref{eq:path}. Section~\ref{sec:hybrid} shows that at $h\le0.35$ sequential flips through these minima miss the exponent. At $h=0.5$--$1$ the actions are small, and we test the idea with classical single-flip couplings. Because $C_k$ lies above $A$ and $B$, the two wells of a flip are not in resonance. We quantize each well alone at zero tilt, $\alpha=\pi/2$, which gives the levels $E_1$ and $E_2$, and take
\begin{equation}
\Delta(1,2)=\sqrt{\frac{\pi}{e}}\;\frac{\sqrt{\omega_1\omega_2}}{\pi}\;e^{-\theta_1-\theta_2},
\label{eq:own}
\end{equation}
where $\omega_k$ is the frequency of well $k$ at $E_k$ and $\theta_k$ is the barrier integral of Eq.~\eqref{eq:std} from the turning point of well $k$ at $E_k$ to the barrier top. For equal levels Eq.~\eqref{eq:own} is Eq.~\eqref{eq:std}. The coupling $\Delta_2$ of $A$ and $B$ is the smallest spacing, over the tilt $f$, of the two levels carried by them in
\begin{equation}
\begin{aligned}
H^{(2)}={}&\frac f2\bigl(|A\rangle\langle A|-|B\rangle\langle B|\bigr)+\sum_kd_k|C_k\rangle\langle C_k|\\
&-\frac12\sum_k\bigl[\Delta_{Ak}|A\rangle\langle C_k|+\Delta_{Bk}|B\rangle\langle C_k|+\mathrm{h.c.}\bigr],
\end{aligned}
\label{eq:second}
\end{equation}
where $\Delta_{Ak}$ and $\Delta_{Bk}$ are the couplings~\eqref{eq:own} of the flips $A$--$C_k$ and $B$--$C_k$, and $d_k$ is the level of $C_k$ above the mean of $A$ and $B$, from $V/h+Z$ at the minima. For $d_k\gg\Delta_{Ak},\Delta_{Bk}$ this is $\Delta_2=\sum_k\Delta_{Ak}\Delta_{Bk}/2d_k$. At four oscillators the two $Z_2$ channels are added; no parameter is adjusted.

For the two coupled oscillators the intermediates are the two antialigned configurations. They are minima at 68 of the 72 points, and at 31 they hold a level below the barrier. There $\Delta_2$ lies at a median distance $e^{0.25}$ from the exact splitting (median deviation $+0.10$, quartiles $-0.10$ and $+0.30$, largest $1.5$), for splittings from $e^{-2}$ to $e^{-18}$, where the path Hamiltonian of the two flips is $e^{3.9}$ too small; at the 13 points with $d_k<2$ the distance is $e^{0.10}$. With the resonance coupling $\Delta_{\mathrm{path}}$ of each flip in place of Eq.~\eqref{eq:own} the result is too large by a median $e^{0.65}$, and more so the larger $d_k$. In the networks, 263 of the 296 intermediates of the deep four-oscillator crossings are minima and 167 hold a level under both barriers, which defines $\Delta_2$ at 58 of the 74 pumps.

Its median deviation from the measured coupling is $+0.08$ and its median distance $e^{0.22}$ (quartiles $-0.19$ and $+0.26$), where the hybrid coupling is at $-0.37$; on the 47 pumps with all three the distances are $0.22$, $0.25$ for the hybrid coupling and $0.55$ for Eq.~\eqref{eq:LL}. The distance is $0.21$, $0.29$ and $0.46$ at $h=1$, $0.7$ and $0.5$, against $0.53$, $0.37$ and $0.24$ for the hybrid coupling, and the deviation drifts along the pump, from $-0.33$ at $\pd-0.75$ through $+0.01$ at $\pd$ to $+0.28$ at $\pd+1.5$. At six oscillators $\Delta_2$ is defined at 13 of 19 pumps, and on the 11 with all three the distances are $0.12$, $0.16$ and $0.46$. For the shallow crossings (31 of 91 pumps) the distance is $0.43$, no closer than Eq.~\eqref{eq:LL}. Second-order tunneling through the single-flip intermediates thus gives the two-flip coupling of deep crossings from classical quantities, closer than the hybrid model at $h=1$ and $0.7$ and less close at $h=0.5$. It loses accuracy toward smaller $h$, in line with Sec.~\ref{sec:hybrid}, and it is undefined where an intermediate holds no level.

In the two-level problem with the measured level difference, treated as Eq.~\eqref{eq:LL} for two flips in Sec.~\ref{sec:llharm}, $\Delta_2$ gives the failure of the 181 informative sweeps of the 15 deep two-flip crossings to a median $6.7\%$, 97\% within a factor of two, where the hybrid coupling gives $8.1\%$, Eq.~\eqref{eq:LL} $9.5\%$ and Eq.~\eqref{eq:LL} with the transverse zero-point energy $9.1\%$. The error is $7.4\%$, $4.8\%$ and $8.5\%$ at $h=1$, $0.7$ and $0.5$, against $9.4\%$, $8.2\%$ and $6.7\%$ for the hybrid coupling. The success of the fast runs is given to $20\%$ (hybrid $31\%$, Eq.~\eqref{eq:LL} $25\%$); on the 26 slow runs the error is $44\%$, between the hybrid coupling ($29\%$) and Eq.~\eqref{eq:LL} ($82\%$). At six oscillators three of the five two-flip crossings have $\Delta_2$ at three pumps or more; on their 28 sweeps it gives $8.4\%$, against $16\%$ for the hybrid coupling and $11\%$ for Eq.~\eqref{eq:LL}.

The two curves of a crossing thus both follow from the landscape without diagonalizing the network: the level difference from the product state of Sec.~\ref{sec:locator}, and the coupling from classical phase integrals at the level of the configuration. For single flips Eq.~\eqref{eq:uni} on $H_1$ is as accurate as the hybrid coupling of Sec.~\ref{sec:zero}, whose quantum calculation it reproduces to $1.3\%$, and on the path of the network it gives the measured coupling to $2\%$ and the failure of the sweeps to $3\%$. For two flips the tunneling is not one-dimensional; there Eq.~\eqref{eq:LL} gives the decay rate, and the hybrid model or, where the intermediates hold a level, Eq.~\eqref{eq:second} the value of the coupling within $e^{0.2}$--$e^{0.4}$ and the failure of the sweeps to $7$--$8\%$. The prediction of Sec.~\ref{sec:prediction} uses $\Delta_{\mathrm{path}}$ for the single flips where it is available and the hybrid coupling for the other crossings; Sec.~\ref{sec:anneal} also gives it with the hybrid coupling and with $\Delta_{\mathrm u}$ for single flips.

\section{The absolute gap and its few-mode origin}
\label{sec:absolute}

The exponent leaves the prefactor of the gap open, and Eq.~\eqref{eq:LL} fixes the coupling only to about $e^{0.5}$. This section shows that at $h\le0.35$ the intercepts of the tunneling law fall into two classes that classical quantities predict (Secs.~\ref{sec:classes}--\ref{sec:detuning}), and that they are the gap of a small quantum system, the flipped oscillators and any soft spectator, in a network that otherwise relaxes classically (Sec.~\ref{sec:hybrid}). The same hybrid model supplies the coupling curve of the prediction of Sec.~\ref{sec:prediction}; Secs.~\ref{sec:six} and \ref{sec:six_dh3} test it on six oscillators.

\subsection{Prefactor classes}
\label{sec:classes}

Write the intercept of an instance as $a_i=\langle\ln\Dmin+Y\rangle$, averaged over its points at $h\le0.35$. On the 19 deep instances of G4 with gaps at $h\le0.35$ the intercepts are not random. For $\dH=1$ (14 instances) they follow
\begin{equation}
a_i=3.09+1.25\ln\Sp
\end{equation}
with a residual standard deviation of $0.10$. The residuals do not depend on the detuning of the flipped oscillator, which ranges from $0.51$ to $0.98$. For $\dH=2$ (5 instances) the coefficient of $\ln\Sp$ is about twice as large, and at equal $\Sp$ the intercept is higher by $2.4$--$3.8$, i.e.\ the gap is larger by a factor of about $e^{3}$. The scatter of $2.0$ quoted in Sec.~\ref{sec:slope} is mostly this difference between the classes. The intercepts are therefore predicted by a law that uses only classical quantities,
\begin{equation}
\ln\Dmin^{\mathrm{pred}}=c(\dH)+\alpha(\dH)\ln\Sp-Y_{\mathrm{ZP}},
\label{eq:abslaw}
\end{equation}
with $Y_{\mathrm{ZP}}=2\SE(\pzp)/h$. Fitted to the same instances it has $c=2.570$, $\alpha=1.578$ for $\dH=1$ (residual standard deviation $0.10$) and $c=4.157$, $\alpha=2.536$ for $\dH=2$ ($0.30$). With these four coefficients fixed, the law was then tested on new networks.

\subsection{Test on new instances}
\label{sec:newinst}

On the 48 G4B instances (Sec.~\ref{sec:data}), Eq.~\eqref{eq:abslaw} with the coefficients above predicts the measured gaps as shown in Table~\ref{tab:p2} and Fig.~\ref{fig:absolute}(a). Here $\ell=\ln\Dmin-\ln\Dmin^{\mathrm{pred}}$, positive when the model is too small; the log ratios $\ln(\Delta_{\mathrm{model}}/\Dc)$ of Sec.~\ref{sec:llzpe} have the opposite sign. The measured gaps span $\ln\Dmin=-3.0$ to $-19.7$; a single intercept fitted to the G4 instances with $\Sp\ge2$ misses them by a median $2.06$ ($\dH=1$) and $0.94$ ($\dH=2$). The two largest remaining errors are \#508 ($\ell=-1.06$), whose crossing is shallow ($\Sp=1.10$), and \#693 ($+1.10$, $\dH=2$). For $\dH=2$ the mean error is $-0.39$ at $h=0.35$ and $0.00$ at $h=0.25$.

Without \#1910 (Sec.~\ref{sec:data}) the $\dH=1$ median is $0.125$, with $49/54$ points within $0.5$. Over the range $\Sp=1$--$8$ the constant $c$ and the power $\alpha$ are strongly correlated, so the law fixes the gap in this range but not a unique power of the action.

\begin{table*}[tp]
\caption{Absolute gaps of the new instances (G4B, $n=4$, $h=0.35$ and $0.25$) against Eq.~\eqref{eq:abslaw} with the coefficients of Sec.~\ref{sec:classes}. $\ell=\ln\Dmin-\ln\Dmin^{\mathrm{pred}}$; \#1910 at $c=56$ (Sec.~\ref{sec:data}). Last column: median $|\ell|$ of a single intercept, $5.94-Y_{\mathrm{ZP}}$.}
\label{tab:p2}
\begin{ruledtabular}
\begin{tabular}{lccccc}
& points (inst.) & median $|\ell|$ & within tol. & mean $\pm$ SD & single int.\\
\hline
$\dH=1$ & 55 (29) & 0.13 & 91\% ($\le0.5$) & $-0.13\pm0.24$ & 2.06\\
$\dH=2$ & 33 (19) & 0.33 & 97\% ($\le1.0$) & $-0.22\pm0.42$ & 0.94\\
\end{tabular}
\end{ruledtabular}
\end{table*}

\subsection{Response to detuning}
\label{sec:detuning}

The instanton also predicts how the gap responds when the network is changed. For each G-Ia variant the forecast is $\delta\ln\Dmin=Y_{\mathrm{ZP}}^{\mathrm{old}}-Y_{\mathrm{ZP}}^{\mathrm{new}}$, with the prefactor held fixed. The forecasts range from $-6.8$ to $+9.0$. The measured changes follow them with a slope through the origin of $0.875$ and rank correlation $0.990$. All eleven forecasts larger than $2$ in magnitude have the correct sign. The zero-point prediction locates the new crossings to within $0.085$ in pump.

\begin{figure}[htbp]
\centering
\includegraphics[width=\columnwidth]{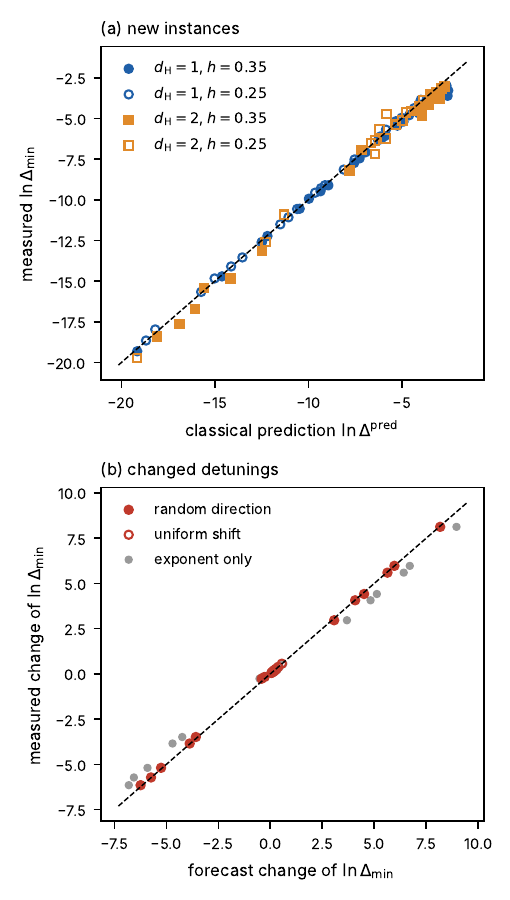}
\caption{Absolute gaps from classical quantities. (a) Measured $\ln\Dmin$ on the 48 new G4B instances versus the prediction of Eq.~\eqref{eq:abslaw}; circles: $\dH=1$, squares: $\dH=2$; filled: $h=0.35$, open: $h=0.25$; dashed: equality. (b) Measured change of $\ln\Dmin$ under the G-Ia detuning changes versus the forecast with fixed prefactor (gray) and with the prefactor correction (colored; RAND: filled, UNIF: open).}
\label{fig:absolute}
\end{figure}

The slope below $1$ is a prefactor effect, and the prefactor classes of Sec.~\ref{sec:classes} predict it. The correction is $\alpha\,\dH\ln(\Sp^{\mathrm{new}}/\Sp^{\mathrm{old}})$, with $\alpha=1.4$ from a preliminary fit of the $\dH=1$ intercepts. On the eleven RAND points where it exceeds $0.3$ in magnitude, it lowers the rms deviation from $0.76$ to $0.07$, and its rank correlation with the deviation is $0.97$ [Fig.~\ref{fig:absolute}(b)]; on the UNIF points the rms drops from $0.048$ to $0.012$. With the correction, the slope on the RAND points is $0.99$. Both parts of the law, the exponent and the prefactor class, carry over to changed networks.

\subsection{Few-mode quantization of the network}
\label{sec:hybrid}

Which quantum degrees of freedom produce the prefactor classes? The simplest answer is that the gap is set by the few oscillators that flip, while the rest of the network behaves classically. We test this with a Born--Oppenheimer hybrid model that has no free parameter.

\emph{Model.} Let $Q$ be a set of oscillators treated quantum mechanically, containing the flipped oscillators, and $R$ the remaining spectators. For the coordinates $\bm q=\bm x_Q$ define
\begin{equation}
U(\bm q)=\min_{\bm x_R}V(\bm q,\bm x_R)-V_Q(\bm q),
\label{eq:U}
\end{equation}
where $V_Q$ contains the single-oscillator terms of $Q$ and the couplings within $Q$, and the minimum is taken with the spectator signs fixed to those of $A$ (they agree with $B$). The spectators thus follow the classical equations adiabatically. The hybrid Hamiltonian is
\begin{align}
\hat H_{\mathrm{hyb}}={}&\sum_{k\in Q}\Big[\tilde\Delta_k\hat n_k+\frac{Kh}{2}\hat a_k^{\dagger2}\hat a_k^2-\frac p2\big(\hat a_k^2+\hat a_k^{\dagger2}\big)\Big]\nonumber\\
&-\xi_0\sum_{k\neq l\in Q}J_{kl}\hat a_k^\dagger\hat a_l+\frac1h\,U(\hat{\bm x}_Q),
\label{eq:Hhyb}
\end{align}
with the same conventions as Eq.~\eqref{eq:H}. It is diagonalized in a product of Fock spaces, with $U$ diagonal in the eigenbasis of $\hat{\bm x}_Q$. The predicted gap $\Delta_{\mathrm{hyb}}$ is the minimum of $E_1-E_0$ over a small tilt $\lambda X$, $X=\sum_{k\in F}\mathrm{sgn}(x_k^A)(\hat a_k+\hat a_k^\dagger)$, at which an $A$-localized and a $B$-localized state are resonant; $\ps$ is the measured crossing (numerics in Appendix~\ref{app:hybrid}). We write $\ell=\ln\Dmin-\ln\Delta_{\mathrm{hyb}}$.

\emph{Single flips.} With $Q$ the flipped oscillator ($\dH=1$), the model reproduces the gaps at $h\le0.35$ with $\ell=-0.16\pm0.13$ (41 points, 14 instances) and $-0.16\pm0.05$ on the 23 G-Ia points, which include changed networks. The instance means have median $-0.17$ and standard deviation $0.09$. A bare single KPO with the same detuning, which ignores the spectators, gives $\ell=-0.50\pm0.28$: the classical relaxation of the spectators contributes a factor of about $e^{0.3}$ to the gap. For \#381 RAND, one of the two points that need the larger cutoff (Sec.~\ref{sec:data}), the hybrid model gives $\ln\Dmin=-16.89$ against the converged $-17.05$.

The model also clarifies the role of single-mode interference. The tunneling splitting of a single detuned KPO vanishes at discrete detunings~\cite{Marthaler2007PRA,Ruiz2023PRA,Venkatraman2024,Frattini2024PRX,Iyama2024NatCommun}. In our conventions these zeros lie at $\Delta_1=-(m+1)Kh$, $m=0,1,2,\dots$, i.e.\ at $\Delta_e=2mK_e$ in the units of Ref.~\cite{Venkatraman2024}, on the side of negative detuning, and are the degeneracies measured in Ref.~\cite{Venkatraman2024} (Sec.~\ref{sec:llzpe}); all oscillators in our networks have $\Delta_i>0$, so no such zeros occur here.

\emph{Two flips and soft spectators.} With $Q$ the two flipped oscillators ($\dH=2$), the model reproduces the gaps of \#29 and \#938 ($\ell=-0.07$ to $+0.36$, 12 points) and with them the factor $e^3$ of the $\dH=2$ class, which therefore comes from the two-mode quantum subsystem. On \#231, \#357 and \#528 it overestimates the gap by factors $e^{0.3}$ to $e^{6.6}$ (Table~\ref{tab:hybrid}). These instances share a classical property: one spectator is \emph{soft}, in the sense that its constrained minimum in Eq.~\eqref{eq:U} is pushed to zero amplitude on part of the grid of $\hat{\bm x}_Q$ eigenvalues (37--166 grid points). No spectator is soft on any $\dH=1$ point or on \#29 and \#938. The adiabatic treatment fails for such a spectator, and adding it to $Q$ removes the failure: $\ell$ becomes $-0.26$ to $+0.49$ on all twelve points, while adding the other spectator instead leaves \#231 and \#357 off by $e^{-1.0}$ to $e^{-9.0}$ (Table~\ref{tab:hybrid}). The soft spectator does not take part in the tunneling path itself: along the instanton no spectator loses more than 6\% of its amplitude.

\begin{table}[htbp]
\caption{Hybrid model for the $\dH=2$ instances at $h\le0.35$ (sets G4, G-D and G-Ia): range of $\ell=\ln\Dmin-\ln\Delta_{\mathrm{hyb}}$ with the two flipped oscillators quantum ($F$), with the soft spectator added ($F+$soft), and with the other spectator added ($F+$other). Soft spectators are identified from the classical potential.}
\label{tab:hybrid}
\begin{ruledtabular}
\begin{tabular}{rcccc}
\# & soft & $F$ & $F+$soft & $F+$other\\
\hline
29 & none & $+0.03$ to $+0.36$ & -- & $+0.14$ to $+0.58$\\
938 & none & $-0.07$ to $+0.22$ & -- & $-0.07$ to $+0.52$\\
231 & 1 & $-1.78$ to $-1.32$ & $-0.26$ to $-0.25$ & $-1.27$ to $-1.03$\\
357 & 0 & $-6.57$ to $-3.19$ & $+0.40$ to $+0.49$ & $-9.00$ to $-5.93$\\
528 & 0 & $-0.83$ to $-0.31$ & $-0.08$ to $+0.29$ & $-0.50$ to $-0.12$\\
\end{tabular}
\end{ruledtabular}
\end{table}

\begin{figure}[htbp]
\centering
\includegraphics[width=\columnwidth]{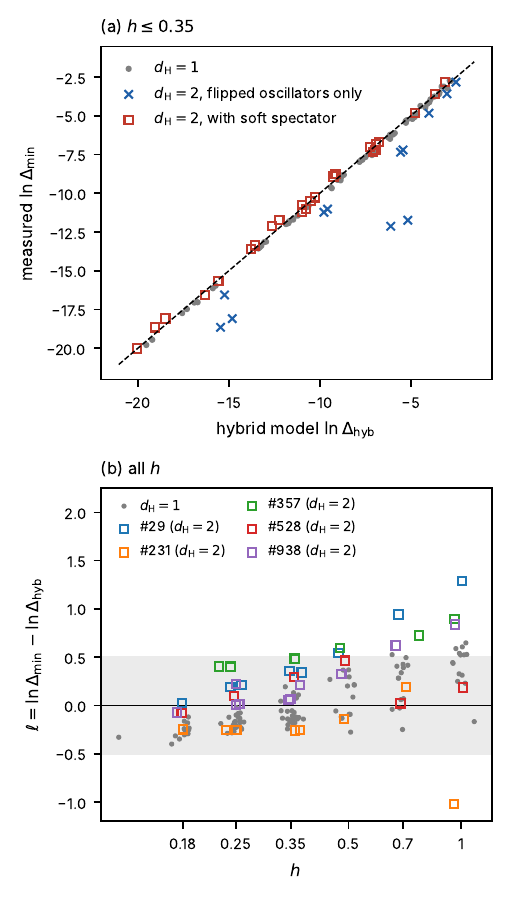}
\caption{Local quantization on the sets G4, G-D and G-Ia. (a) Measured $\ln\Dmin$ versus the hybrid-model gap at $h\le0.35$; dots: $\dH=1$; squares: $\dH=2$ with the flipped oscillators and the dominant pinned spectator quantum (where needed; see text); crosses: $\dH=2$ with only the flipped oscillators quantum; dashed: equality. (b) Error $\ell$ versus $h$ for $\dH=1$ (gray) and for $\dH=2$ with the minimal quantum subsystem (colored).}
\label{fig:hybrid}
\end{figure}

Quantizing the soft spectator corrects the two-mode elimination, most strikingly on \#231 and \#357. On \#528 a second spectator is marginally soft and either three-mode choice stays within about $0.5$; on \#29 and \#938, quantizing a spectator changes $\ell$ by at most $0.3$, which is the accuracy of the adiabatic treatment of a spectator that is not soft. With the flipped oscillators plus the soft spectator pinned on the most grid points, all 64 $\dH=1$ and 24 $\dH=2$ gaps of these sets at $h\le0.35$ have $|\ell|\le0.5$; for $\dH=2$ the mean is $+0.10$ and the standard deviation $0.25$ (Fig.~\ref{fig:hybrid}).

\emph{New instances.} The rule for the quantum subsystem---the flipped oscillators plus every spectator whose constrained minimum reaches zero on the grid---was then applied unchanged to the 89 G4B gaps (56 with $\dH=1$, 33 with $\dH=2$; Table~\ref{tab:blind}). At the measured crossing the median absolute log errors are $0.14$ and $0.42$, with all 56 single-flip points within $0.5$ and $85\%$ of the two-flip points within $1$. At the zero-point crossing $\pzp$, with no input from the exact spectrum, they are $0.31$ and $0.32$. The single-flip errors at $\pzp$ have mean $-0.39$, and their change between $\pzp$ and $\ps$ correlates with $\ps-\pzp$ ($-0.99$): the residual is crossing-position error, which the empirical law absorbs in its fitted constant. The quantum subsystem has one mode on 56 points, two on two, three on 30 and four on one. Raising the hybrid cutoffs by $8$ changes $\ln\Delta_{\mathrm{hyb}}$ by at most $0.038$.

\begin{table}[htbp]
\caption{Hybrid model on the new instances (G4B, $h=0.35$ and $0.25$): median $|\ell|$, fraction within tolerance ($0.5$ for $\dH=1$, $1$ for $\dH=2$) and mean of $\ell=\ln\Dmin-\ln\Delta_{\mathrm{hyb}}$, at the measured crossing $\ps$ and at the zero-point crossing $\pzp$ (no quantum input), compared with the classical law~\eqref{eq:abslaw} on the same points. The $\dH=1$ set contains one point more than Table~\ref{tab:p2} (\#2641 at $h=0.25$).}
\label{tab:blind}
\begin{ruledtabular}
\begin{tabular}{llccc}
& & median $|\ell|$ & within tol. & mean\\
\hline
$\dH=1$ (56) & hybrid at $\ps$ & 0.14 & 100\% & $-0.06$\\
& hybrid at $\pzp$ & 0.31 & 77\% & $-0.39$\\
& law~\eqref{eq:abslaw} & 0.13 & 91\% & $-0.13$\\
$\dH=2$ (33) & hybrid at $\ps$ & 0.42 & 85\% & $+0.31$\\
& hybrid at $\pzp$ & 0.32 & 97\% & $-0.23$\\
& law~\eqref{eq:abslaw} & 0.33 & 97\% & $-0.22$\\
\end{tabular}
\end{ruledtabular}
\end{table}

Without quantum input the hybrid model is not more accurate than the classical law~\eqref{eq:abslaw}, which is closer to the measured gap than the hybrid gap at $\pzp$ on 54 of 56 $\dH=1$ points and 18 of 33 $\dH=2$ points; the law has two fitted coefficients per class, the hybrid model none. At $h\le0.35$ the hybrid model adds the origin of the prefactor classes rather than precision: they are the gap of a small quantum system embedded in the classical network.

\emph{Soft spectators and the exact gap.} On G4B the softness criterion nearly coincides with the flip class: 31 of 33 two-flip points have a soft spectator, none of the 56 single-flip points does. The empirical law, which contains no information on soft modes, predicts the 31 soft points with median absolute log error $0.35$, $97\%$ within $1$; the exact spectrum shows nothing like the $e^{6.6}$ errors of the two-mode elimination. The soft spectator marks a failure of the adiabatic elimination rather than a separate tunneling mechanism. A continuous criterion, such as the smallest transverse curvature of $V$ along the instanton, would replace the grid-based one used here.

\emph{Is the $\dH=2$ class sequential cotunneling?} In transverse-field Ising annealing the gap of a multi-spin flip is, perturbatively, a sum over flip orders of products of single-spin amplitudes divided by the energies of the intermediate configurations~\cite{Amin2009PRA,Boixo2016NatCommun}. The analog here is $\Delta_{AB}=2\sum_C t_{AC}t_{CB}/(E_C-E_{\mathrm{ref}})$, with single-flip amplitudes $t$ from the one-oscillator hybrid model, $E=V/h+Z$ at the intermediate local minima $C$, $E_{\mathrm{ref}}=(E_A+E_B)/2$, and no fitted parameter. On the 57 $\dH=2$ gaps at $h\le0.35$ (G4, G-D, G-Ia and G4B) this estimate fails: median $|\ell|=1.66$ with 37\% of the points within $e^{\pm1}$, against $0.33$ and 97\% for Eq.~\eqref{eq:abslaw} on the G4B points. The deviation lies in the exponent. Where only one of the two flip orders passes through a local minimum (31 points), $\ell$ grows as $1/h$ within each instance ($\ell h\approx0.7$--$4$), i.e.\ the tunneling path has a smaller action than sequential flips through the intermediate minimum; where both orders do (26 points), the median $|\ell|$ is $0.77$. Two-oscillator flips are therefore collective events that do not decompose into sequential single flips, consistent with instanton actions 10--20\% below independent flips (Sec.~\ref{sec:collective}); second-order cotunneling does not explain the $\dH=2$ prefactor class. At $h\ge0.5$, where the actions are small, the estimate comes closer: all eleven six-oscillator $\dH=2$ points lie within $e^{\pm0.6}$, and the two deepest $\dH=3$ points of Sec.~\ref{sec:six_dh3} within $e^{\pm0.75}$. Section~\ref{sec:path} tests the same picture at $h=0.5$--$1$ against the measured couplings, with classical single-flip couplings taken off resonance [Eq.~\eqref{eq:second}].

\subsection{Six oscillators: hybrid model at \texorpdfstring{$h=0.5$--$1$}{h=0.5-1}}
\label{sec:six}
\label{sec:six_hybrid}

Exact gaps at $n=6$ are available only at $h\ge0.5$ (Sec.~\ref{sec:data}), outside the regime where the zero-point estimate locates the crossing (Sec.~\ref{sec:pstar}). Two questions can be asked there: whether the hybrid model, given the crossing, is as accurate at $n=6$ as at $n=4$, and whether the exponent and the prefactor classes extend to crossings with three flipped oscillators.

We compare the hybrid error at $n=6$ with that at $n=4$ at fixed $h$ and at the measured crossing, for crossings with $\Sp\ge1$ and $\dH\le2$ (Table~\ref{tab:six}). At $n=6$ the measured crossings lie $0.3$--$1.3$ above $\pzp$ ($\ps=3.8$--$5.9$ at $h=1$), so the comparison uses the measured crossing, as everywhere else in this paper, with the same selection at both sizes.

\begin{table}[htbp]
\caption{Hybrid model at six oscillators: median of $\ell=\ln\Dmin-\ln\Delta_{\mathrm{hyb}}$ at the measured crossing for $n=6$ (nine instances, $\dH\le2$, $\Sp\ge1$) and for the $n=4$ law points with the same selection (23 points per $h$), and their difference. Last column: the same comparison at the zero-point crossing $\pzp$ ($n=6$ versus $n=4$).}
\label{tab:six}
\begin{ruledtabular}
\begin{tabular}{lccccc}
$h$ & points & $n=6$ & $n=4$ & shift & at $\pzp$\\
\hline
1 & 9 & $+0.48$ & $+0.44$ & $+0.05$ & $-1.61$ vs $-1.38$\\
0.7 & 7 & $+0.26$ & $+0.29$ & $-0.02$ & $-1.29$ vs $-1.12$\\
0.5 & 7 & $+0.06$ & $+0.21$ & $-0.15$ & $-0.86$ vs $-0.56$\\
\end{tabular}
\end{ruledtabular}
\end{table}

The median errors at $n=6$ and $n=4$ differ by $+0.05$, $-0.02$ and $-0.15$ at $h=1$, $0.7$ and $0.5$, and the standard deviations at $n=6$ ($0.41$, $0.47$, $0.48$) are those of $n=4$. The rank correlation between hybrid and measured gaps over all six-oscillator points is $0.80$; restricted to $\Sp\ge1.5$ it is $0.87$ (16 points on six instances), with shifts $-0.20$, $-0.11$ and $-0.15$. The largest deviation is \#296 at $h=0.5$ ($\ell=-1.12$). Given the crossing, the hybrid model is thus about as accurate at $n=6$ as at $n=4$. At $\pzp$ the errors are larger at both sizes (last column), as expected from the crossing-position error.

\subsection{Six oscillators: three flipped oscillators}
\label{sec:six_dh3}

Crossings with $\dH=3$ cannot occur at $n=4$, where flipping three oscillators is equivalent to flipping one in the other $\mathbb Z_2$ channel, and at $n=6$ they are rare: 46 of 356 crossings in a new set of 3000 instances. On the eight G6B instances we compare the exponent and the prefactor with those of the G6A crossings ($\dH\le2$) at the same $n$ and $h$ (Table~\ref{tab:dh3} of Appendix~\ref{app:hybrid}).

\emph{Exponent.} The within-instance slopes of $\ln\Dmin$ on $-Y_{\mathrm{ZP}}$ are $0.87$ [0.69, 0.92] for $\dH=3$ and $0.58$ [0.50, 0.66] for the comparison group. The deficit is the crossing-position error of Sec.~\ref{sec:pstar}: the measured crossings lie above $\pzp$ by a median $0.40$ ($\dH=3$) and $0.78$ (comparison group), and with the exponent evaluated at the measured crossing the slopes are $0.94$ (six $\dH=3$ instances) and $1.14$ (eight comparison instances). These are compatible with $1$ but poorly determined, because in this range $\ps$ moves with $h$ and $Y=2\SE(\ps)/h$ changes little within an instance (bootstrap intervals $[-0.06,1.19]$ and $[-0.36,1.48]$).

\emph{Prefactor.} Using the $\dH=2$ coefficients for $\dH=3$, the median error at $h=0.5$ is $+0.17$ (seven points, standard deviation $0.97$), against $-0.77$ for the comparison group. Five points with $\Sp\le3.4$ have errors between $-0.5$ and $+0.3$, but the two deepest (\#2093 and \#2624) are underestimated by about $e^{2}$; a linear extrapolation of the coefficients in $\dH$ errs in the opposite direction (median $-1.6$). The $\dH=3$ prefactor is therefore not calibrated by these data, and the absolute-gap law is used only for $\dH\le2$. The hybrid model needs four to six quantum modes on these crossings, most of the network, and on the three points at $h=0.5$ where it could be evaluated its errors ($-0.66$, $+0.38$, $+0.55$; median $+0.56$ at $h=0.6$) are comparable to those at $n=4$, $h=0.5$.

\section{The level difference}
\label{sec:level}

The second curve of a crossing, $\varepsilon(p)$, is the difference of two configuration levels, each the energy of a well plus the zero-point energy of the network in it. Its root is the diabatic crossing. At small $h$ harmonic zero-point energies suffice (Sec.~\ref{sec:pstar}); at hardware parameters the anharmonicity of each oscillator must be kept (Sec.~\ref{sec:locator}).

\subsection{Harmonic zero-point levels at small \texorpdfstring{$h$}{h}}
\label{sec:pstar}

\begin{figure}[htbp]
\centering
\includegraphics[width=\columnwidth]{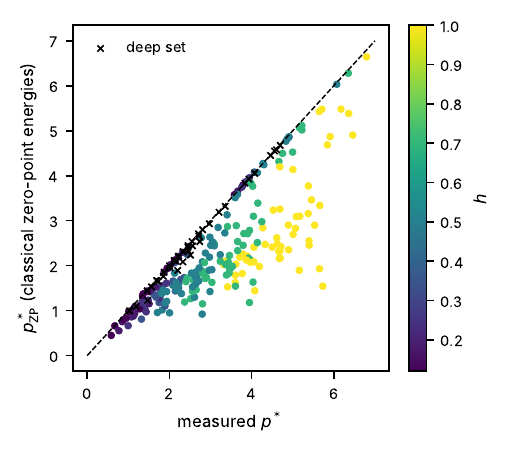}
\caption{Quantum crossing from classical zero-point energies, Eq.~\eqref{eq:pzp}, versus the measured gap minimum $\ps$, for all law points (color: $h$) and the G-D points (black). Dashed: $\pzp=\ps$.}
\label{fig:pstar}
\end{figure}

Equation~\eqref{eq:pzp} locates the avoided crossing without any parameter (Fig.~\ref{fig:pstar}). On the G-D instances with $\Sp\ge2$, $\ps-\pzp$ has median $+0.019$ and maximum $0.081$ for $h\le0.35$; on the G-Ia variants, median $+0.024$ and maximum $0.085$; on the 88 G4B points, median $+0.040$ and maximum $0.53$. On all law points, the rank correlation between $\pzp$ and $\ps$ is $0.996$, $0.997$, $0.968$ at $h=0.12$, $0.18$, $0.25$, and the median of $\ps-\pzp$ is $+0.025$, $+0.09$, $+0.22$. The error grows roughly as $h^2$, as expected from anharmonic corrections to the zero-point energies, and $\pzp$ underestimates the shift at large $h$ (by a median $0.67$ at $h=0.5$, and $1.6$ at $h=1$ for $n=4$ and $6$ together, where $\ps-\pc\approx3.3$).

\subsection{Product state at hardware parameters}
\label{sec:locator}

At $h\le0.35$ the harmonic zero point locates the crossing to $0.08$. At $h=1$ it misses $p_{\mathrm d}$ by $0.7$, and the hybrid model of Sec.~\ref{sec:hybrid}, which treats the flipped oscillators exactly but the spectators harmonically, does not do better (Sec.~\ref{sec:regime}). Both omit the anharmonic zero-point energy of the modes they treat harmonically. We therefore describe each configuration branch by a product state $\bigotimes_i|\phi_i\rangle$ in which every oscillator keeps its full single-mode Hamiltonian (Kerr term and pump exact in a truncated Fock space) and sees the others through the mean field $b_i=\sum_jJ_{ij}\langle\hat a_j\rangle$. Each $|\phi_i\rangle$ is followed from the coherent state at the classical minimum by maximum overlap, so that the state stays in the well of its branch rather than falling to the global ground state, and the inter-mode zero-point correlation that the product state misses is added at the harmonic level, $Z_{\mathrm{full}}-Z_{\mathrm{diag}}$ (Appendix~\ref{app:locator}). The diabatic level difference is
\begin{equation}
\varepsilon(p)=\big[E^{\mathrm G}_A+Z^{\mathrm c}_A\big](p)-\big[E^{\mathrm G}_B+Z^{\mathrm c}_B\big](p),
\label{eq:eps}
\end{equation}
and its root $\ps_{\mathrm G}$ is the predicted diabatic crossing. For $J=0$ the construction is exact; at $h\le0.35$ it reproduces the measured crossings to $0.002$ (19 points; $\pzp$: $0.014$).

The construction locates the diabatic crossing rather than the minimum of the gap. Against $p_{\mathrm d}$ of Eq.~\eqref{eq:expo} the median $|\ps_{\mathrm G}-p_{\mathrm d}|$ is $0.15$ at $h=1$ and $0.09$ at $h=0.7$ ($n=4$), and $0.01$--$0.04$ on the crossings with $\Sp\ge3$ at $h=0.5$--$0.7$, against $0.71$ and $0.51$ for $\pzp$. From the minimum-gap position, which lies beyond $p_{\mathrm d}$, it differs by a median $0.68$, $0.24$ and $0.06$ at $h=1$, $0.7$ and $0.5$ ($\pzp$: $0.98$, $0.41$, $0.18$), the displacement of Sec.~\ref{sec:twoscales}.

\section{Prediction from the landscape}
\label{sec:prediction}

The coupling of Sec.~\ref{sec:hybrid} and the level difference of Sec.~\ref{sec:locator} combine into a prediction of the gap curve, of its minimum, and of the annealing, that uses neither the exact spectrum nor a fitted parameter. We refer to the two ingredients, $n$ single-oscillator problems in a mean field and a quantum subsystem of at most three oscillators, as the reduced models.

\subsection{Gap curve}
\label{sec:zero}

The predicted gap curve is built from $\varepsilon(p)$ of Eq.~\eqref{eq:eps} on a dense pump grid and the coupling $\Delta_{\mathrm t}(p)$, the resonance gap of the hybrid model of Sec.~\ref{sec:hybrid} (quantum subsystem fixed by the soft-spectator rule at $\pzp$, $|Q|\le3$) on a coarse grid with $\ln\Delta_{\mathrm t}$ interpolated linearly in $p$:
\begin{equation}
\Delta_{\mathrm{pred}}(p)=\sqrt{\varepsilon(p)^2+\Delta_{\mathrm t}(p)^2}.
\label{eq:zero}
\end{equation}
Its minimum gives $\ps_{\mathrm{pred}}$ and $\Dmin^{\mathrm{pred}}$. Table~\ref{tab:zero} gives the result.

\begin{table*}[tp]
\caption{Gap curve predicted from the reduced models, Eq.~\eqref{eq:zero}, against the exact curves: median error of the minimum-gap position (and that of $\pzp$), median and spread of $\ell=\ln\Dmin-\ln\Dmin^{\mathrm{pred}}$, and median rms of $\ln\Delta_{\mathrm{pred}}-\ln\Delta$ over $|p-\ps|\le1.5$. The last column uses the value of $\Delta_{\mathrm t}$ at the interpolated root of $\varepsilon$ instead of the grid minimum (see text).}
\label{tab:zero}
\begin{ruledtabular}
\begin{tabular}{llcccccc}
set & $h$ & pts & $|\ps_{\mathrm{pred}}-\ps|$ ($\pzp$) & median $\ell$ & $|\ell|\le1$ & rms & $|\ell|\le0.5$, root\\
\hline
$n=4$, $\Sp\ge1$ & 1 & 23 & $0.040$ ($1.43$) & $-0.02$ & 96\% & $0.09$ & 96\%\\
 & 0.7 & 23 & $0.028$ ($0.60$) & $-0.04$ & 87\% & $0.07$ & 96\%\\
 & 0.5 & 23 & $0.015$ ($0.18$) & $-0.11$ & 78\% & $0.11$ & 91\%\\
$n=6$, $\Sp\ge1$ & 1 & 8 & $0.044$ ($1.20$) & $-0.12$ & 100\% & $0.17$ & 88\%\\
 & 0.7 & 7 & $0.032$ ($0.60$) & $-0.08$ & 100\% & $0.13$ & 86\%\\
 & 0.5 & 7 & $0.025$ ($0.25$) & $-0.06$ & 100\% & $0.10$ & 86\%\\
$n=4$, $\Sp<1$ & 1 & 22 & $0.31$ ($2.16$) & $-0.16$ & 95\% & $0.29$ & --\\
 & 0.7 & 25 & $0.14$ ($1.34$) & $-0.02$ & 96\% & $0.25$ & --\\
 & 0.5 & 25 & $0.03$ ($0.81$) & $-0.02$ & 92\% & $0.18$ & --\\
\end{tabular}
\end{ruledtabular}
\end{table*}

\begin{figure*}[tp]
\centering
\includegraphics[width=\textwidth]{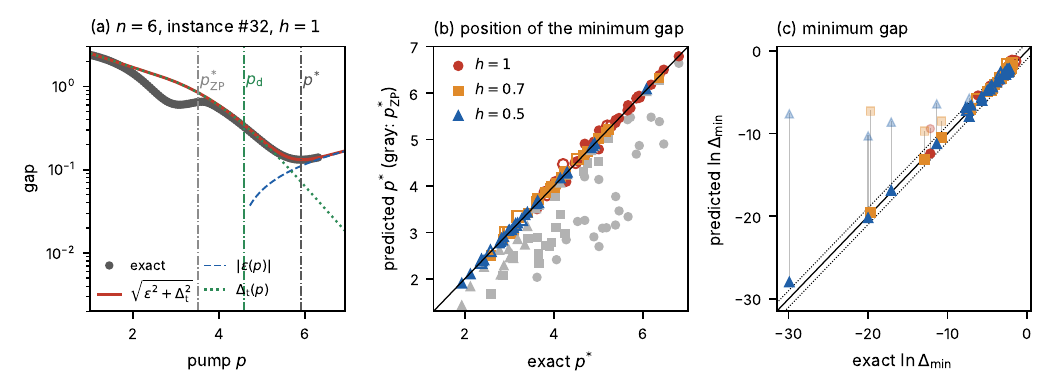}
\caption{Gap curve and minimum gap predicted from the reduced models. (a) Exact gap (points) and Eq.~\eqref{eq:zero} (line) for the six-oscillator instance \#32 at $h=1$, with the level difference $|\varepsilon(p)|$, drawn where both configurations are classical minima, and the coupling $\Delta_{\mathrm t}(p)$ (thin lines); the diabatic crossing $p_{\mathrm d}$, the minimum $\ps$ and the zero-point estimate $\pzp$ are marked. (b) Predicted versus exact position of the minimum gap for four oscillators with $\Sp\ge1$ (filled) and for six oscillators (open), with $\pzp$ (gray). (c) Predicted versus exact minimum gap; dotted: $\ell=\pm1$. For the nine deepest crossings the pump grid of $0.05$ holds the minimum of Eq.~\eqref{eq:zero} above the exact gap (faint symbols); the symbols joined to them give $\Delta_{\mathrm t}$ at the root of $\varepsilon$ (see text). In (a) the shoulder of the exact gap near $p\approx3$ lies in the bifurcation region, below the range of the prediction.}
\label{fig:zero}
\end{figure*}

The position of the minimum gap is predicted to $0.02$--$0.04$ at all three values of $h$, where the zero-point estimate is off by $0.2$--$1.4$, and the minimum gap to a median $e^{0.1}$; the whole curve within $\pm1.5$ of the minimum is reproduced with an rms of $0.1$ in $\ln\Delta$ [Fig.~\ref{fig:zero}(a)--(c)]. The result does not depend on the product state having a root. For 89 of the 163 points (14 of the 69 four-oscillator points with $\Sp\ge1$) $\varepsilon(p)$ has no zero crossing inside the window, because the two branch energies run nearly parallel over the whole range; most of them are shallow crossings, for which the exact root is immaterial, and the curve is set by the shape of $\varepsilon(p)$ and $\Delta_{\mathrm t}(p)$. Instance \#6 at $h=1$ is one of them ($\ps=6.46$, $\pzp=4.90$, predicted $6.50$, $\ell=-0.02$). Six oscillators behave as four. The only errors beyond $e^{1}$ are the deepest crossings ($\Sp=6$--$18$, $\Dmin\approx e^{-7}$ to $e^{-30}$), where the grid step of $0.05$ in $p$ holds the minimum of Eq.~\eqref{eq:zero} at $|\varepsilon|$ of the nearest grid point; taking $\Delta_{\mathrm t}$ at the interpolated root of $\varepsilon$ removes this (last column) except for the deepest of them, \#486 at $h=0.5$ ($\Dmin=e^{-29.9}$), where the prediction at the root is $e^{1.9}$ too large. Shallow crossings ($\Sp<1$) are predicted less precisely at $h=1$ and about as well at $h\le0.7$. Of the 185 points, 16 need four quantum modes in the hybrid model and six have no usable product state; they are excluded.

The measured curves of Sec.~\ref{sec:measured} test the two ingredients separately, over $[\pd-1.5,\ps+1]$. The product-state level difference of Sec.~\ref{sec:locator} reproduces the measured $\varepsilon(p)$ to an rms of $0.02$--$0.05$ for deep crossings (the scale of $\varepsilon$ in this window is $0.04$--$0.10$), with its root $0.02$--$0.12$ from $\pd$; for shallow crossings its rms is $0.35$, the product-state collapse of Sec.~\ref{sec:network}. The hybrid coupling of single flips is within $e^{0.06}$--$e^{0.10}$ of the measured $\Dc(p)$. For two flips it is too small at $n=4$, by $e^{0.22}$--$e^{0.59}$ in median, and too large at $n=6$, by $e^{0.29}$. The four-oscillator deficit has an identified origin: when two of four oscillators flip, the complementary pair can flip instead, which leads to the same configuration up to the global sign, and in the even-parity sector the two tunneling paths add. At the exact $\pd$ the hybrid coupling of the second path is a median $e^{-0.77}$ of the first, and the sum reduces the error of the coupling at the crossing from $0.38$ to $0.19$ in the logarithm, while the difference would increase it to $0.95$; a Franck--Condon overlap of the spectators in the sudden limit changes the coupling by only $0.006$--$0.04$ in the logarithm and does not account for the deficit. Adding the second path along the whole curve, however, overestimates the minimum gap and degrades the annealing prediction ($0.077\to0.104$ on the two-flip runs), so it is not included in the prediction. At $n\ge6$ the complementary set has at least four oscillators and its path is negligible.

\subsection{Annealing}
\label{sec:anneal}

We integrate the two-level problem $H=\tfrac12[\varepsilon\,\sigma_z+\Delta_{\mathrm t}\,\sigma_x]$ with the predicted $\varepsilon(p)$ and $\Delta_{\mathrm t}(p)$ along the actual pump schedule, from the instantaneous ground state $2.5$ below the crossing to $p_{\mathrm f}=7$, read out the population of the ground configuration $B$, and compare with the exact sweeps of Sec.~\ref{sec:tls}. Three baselines use the same integration: the Landau--Zener model with the predicted minimum gap and slope, the Landau--Zener model with the exact $\Dmin$, its position and the slope $v_{\mathrm{LZ}}$ of the gap solver, which is the model used in Ref.~\cite{Companion}, and the form~\eqref{eq:expo} with the parameters fitted to the exact gap curve.

\begin{table}[htbp]
\caption{Exact failure probability over $T=20$--$1300$ against the two-level models, linear schedules, $n=4$, $\Sp\ge1$: median $|\ln(P_{\mathrm{pred}}/P_{\mathrm{fail}})|$ for the prediction from the landscape with the hybrid coupling for all crossings (hybrid) and with $\Delta_{\mathrm{path}}$ for the single flips (path), the form~\eqref{eq:expo} fitted to the exact gap curve, and the Landau--Zener model with the exact minimum gap, on the informative points ($0.02\le P_{\mathrm{fail}}\le0.98$), on the fast runs ($P_{\mathrm{succ}}\le0.35$; error of the success probability) and on the slow runs ($0.003\le P_{\mathrm{fail}}\le0.2$).}
\label{tab:two}
\begin{ruledtabular}
\begin{tabular}{llccccc}
set & $h$ & pts & hybrid & path & fitted & LZ, $\Dmin$\\
\hline
informative & 1 & 225 & $0.08$ & $0.08$ & $0.14$ & $0.35$\\
 & 0.7 & 243 & $0.06$ & $0.05$ & $0.08$ & $0.23$\\
 & 0.5 & 219 & $0.07$ & $0.05$ & $0.10$ & $0.25$\\
 & all & 687 & $0.070$ & $0.058$ & $0.100$ & $0.280$\\
fast & all & 163 & $0.25$ & $0.22$ & $0.33$ & $1.25$\\
slow & all & 160 & $0.17$ & $0.10$ & $0.35$ & $0.40$\\
\end{tabular}
\end{ruledtabular}
\end{table}

\begin{figure}[htbp]
\centering
\includegraphics[width=\columnwidth]{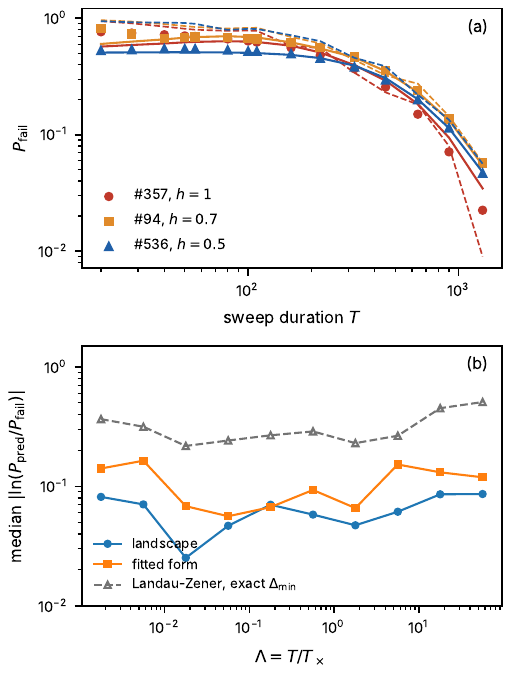}
\caption{Prediction of the annealing-time dependence, exact four-oscillator networks, linear sweeps $T=20$--$1300$. (a) Failure probability of three instances (points) with the prediction from the landscape (solid; column ``path'' of Table~\ref{tab:two}) and the Landau--Zener model with the exact minimum gap (dashed). (b) Median error $|\ln(P_{\mathrm{pred}}/P_{\mathrm{fail}})|$ of the 687 informative runs in half-decades of $\Lambda=T/T_\times$: prediction from the landscape, the form~\eqref{eq:expo} fitted to the exact curve, and the Landau--Zener model with the exact minimum gap; the run-by-run comparison is Fig.~3(a) of the Letter~\cite{Letter}.}
\label{fig:two}
\end{figure}

Table~\ref{tab:two} and Fig.~\ref{fig:two} give the outcome for the 687 informative runs, $T=20$--$1300$ including $T=50$ and $100$. The prediction shown is that of the column ``path'' of Table~\ref{tab:two}, with $\Delta_{\mathrm{path}}$ of Sec.~\ref{sec:path} for the single flips and the hybrid coupling for the 15 two flips (details below); the column ``hybrid'' uses Eq.~\eqref{eq:zero} for all crossings. Over the 687 informative points the prediction reproduces the failure probability to a median $5.8\%$ ($7.0\%$ with the hybrid coupling for all), 96\% within a factor of two, with medians between $2.5\%$ and $9\%$ in every half-decade of $\Lambda$ from $10^{-3}$ to $10^{2}$ [Fig.~\ref{fig:two}(b)]; the Landau--Zener model with the exact minimum gap is off by $28\%$, rising to $45$--$50\%$ for $\Lambda>10$. Of the 26 points beyond a factor of two, 24 belong to two single flips near the shallow edge, \#469 ($\Sp=1.4$) and \#843 ($\Sp=1.2$), and 25 are underestimates.

The two-level problem with their measured curves is accurate (\#469 at $h=1$, $T=56$: failure $0.33$ against the exact $0.35$, prediction $0.10$), so the error lies in the predicted curves: for \#469 the predicted minimum gap is $e^{0.30}$--$e^{0.37}$ too large at all three $h$ with either coupling, and for \#843 at $h=1$ the product state has no root (Sec.~\ref{sec:network}). Without these two crossings the median is $5.2\%$, with 99.7\% of 621 points within a factor of two. Three example curves are shown in Fig.~\ref{fig:two}(a). On the fast runs the prediction gives the success within $0.22$ in the logarithm. The plateau of Sec.~\ref{sec:regimes} lies in the region below the crossing, which is invisible in the gap curve but present in the predicted coupling evaluated at every pump; the fitted form~\eqref{eq:expo}, whose coupling is held constant below $p_{\mathrm d}-1$, is accordingly less accurate there ($0.33$). On the slow runs the prediction is within $0.10$ ($0.17$ with the hybrid coupling for all), since the predicted curves reproduce the minimum and its curvature.

The runs at $T=50$ and $100$, part of this set, give the same picture when taken alone with the wider cut $0.01\le P_{\mathrm{fail}}\le0.99$ of Table~\ref{tab:anneal} (Appendix~\ref{app:locator}). Over these 136 points the failure probability is predicted to a median $7\%$ ($|P_{\mathrm{pred}}-P_{\mathrm{fail}}|$ median $0.03$), 97\% of the points within a factor of two, rank correlation $0.95$, with either coupling for the single flips ($6.5\%$ with the hybrid coupling, $6.6\%$ with $\Delta_{\mathrm{path}}$; on the 78 points of single flips with $\Delta_{\mathrm{path}}$, $5.3\%$ and $5.2\%$): at these two sweep times the path coupling brings no gain; the Landau--Zener model with the exact minimum gap is off by a median $29\%$ ($|P_{\mathrm{pred}}-P_{\mathrm{fail}}|=0.16$), and so is the constant-coupling model with the predicted gap. Instance \#29 at $h=1$, $T=50$ fails with probability $0.55$; the prediction is $0.53$, the Landau--Zener values $0.87$ and $0.85$. On these sweeps the median $|\ln(P_{\mathrm{pred}}/P_{\mathrm{fail}})|$ of the prediction from the landscape is four times smaller than that of the Landau--Zener model with the exact minimum gap, and the difference comes from the pump dependence of the coupling across the crossing.

The same model applied to the optimized window schedule of Ref.~\cite{Paper2}, which slows the sweep near $\ps$, gives a median $|\ln(P_{\mathrm{pred}}/P_{\mathrm{fail}})|$ of $0.31$ against $0.53$ for the Landau--Zener model with the exact minimum gap (23 points; $0.37$ with $\Delta_{\mathrm{path}}$ for the single flips), and at $T=700$ $0.40$ against $0.75$ (three points). For shallow crossings ($\Sp<1$, 136 points) the two-level model is right in absolute terms ($|P_{\mathrm{pred}}-P_{\mathrm{fail}}|$ median $0.05$) but not in ratio, since the failures there are small and partly of other origin.

The window can be placed without exact input. Centered at the minimum $\ps_{\mathrm{pred}}$ of Eq.~\eqref{eq:zero}, on the 117 pairs of the window runs at $T=50$ and $100$ (Sec.~\ref{sec:windows}) that have a prediction, it raises the success above that of the linear sweep in 94\% of the cases, by a median $0.13$ ($0.12$, $0.16$ and $0.14$ at $h=1$, $0.7$ and $0.5$), against $0.145$ for the window at the measured $\ps$. The two windows differ by a median $0.005$ in success probability (signed $-0.003$; 10--90\% range $-0.05$ to $+0.005$), and the difference follows the error of the predicted position (correlation $0.82$ with $|\ps_{\mathrm{pred}}-\ps|$, median $0.06$ on this set). The two-level model predicts the success of these window schedules less accurately than that of linear sweeps (median $0.49$ in $\ln P_{\mathrm{fail}}$, $0.02$ in $P_{\mathrm{succ}}$); the schedule needs only the position of the minimum, which it gives.

\emph{Single flips with the semiclassical coupling.} For single flips the hybrid coupling in Eq.~\eqref{eq:zero} can be replaced by $\Delta_{\mathrm u}(p)$ of Eq.~\eqref{eq:Du}, evaluated at the same pumps, so that the coupling requires no quantum calculation. On the 93 single flips with a prediction, $\Delta_{\mathrm u}$ is a median $1.6\%$ below the hybrid coupling where the hybrid model has one quantum mode (41 crossings) and $10\%$ above it where a soft spectator is quantized as well (52). The predicted minimum gap changes little: for the deep four-oscillator single flips $\ell=-0.01$, $-0.04$ and $-0.07$ at $h=1$, $0.7$ and $0.5$, against $-0.02$, $-0.04$ and $-0.07$, with its position within a median $0.02$, $0.01$ and $0.02$. The failure of the 463 informative sweeps of these 39 crossings is predicted to a median $6.2\%$, against $6.9\%$ with the hybrid coupling. For all 687 sweeps of Table~\ref{tab:two}, with the hybrid coupling kept for two flips, the error is $6.9\%$ against $7.0\%$ ($16\%$ against $17\%$ on the slow and $24\%$ against $25\%$ on the fast runs). Shallow crossings and six oscillators do not change ($0.61$ against $0.64$, and $0.16$ for both).

With $\Delta_{\mathrm{path}}$ at the same pumps the prediction improves. The minimum gap of the deep single flips is predicted with $\ell=+0.01$, $0.00$ and $-0.01$ at the three $h$, and the failure of their 463 sweeps to a median $5.1\%$: $8.1\%$, $3.7\%$ and $3.9\%$ at $h=1$, $0.7$ and $0.5$, $7.6\%$ on the slow runs against $15\%$ with the hybrid coupling, and $15\%$ against $23\%$ for the success of the fast ones. For all 687 sweeps the error is $5.8\%$ against $7.0\%$ ($10\%$ against $17\%$ on the slow runs). Shallow crossings and six oscillators again do not change ($0.62$ and $0.16$). This is the prediction of the column ``path'' of Table~\ref{tab:two}, with $\Delta_{\mathrm{path}}$ for 39 of the 40 deep single flips and the hybrid coupling for the 15 two-flip crossings and for \#6 at $h=1$, the one single flip without measured curves ($\Delta_{\mathrm{path}}$ was evaluated on the pump grids of the measured curves); 96\% of the 687 points are within a factor of two, and the points beyond it are the same. It is the prediction quoted in the abstract and in the Letter and shown in Fig.~\ref{fig:two}. At $T=50$ and $100$ and for the window schedule of Ref.~\cite{Paper2} both predictions are given above. The windows placed at $\ps_{\mathrm{pred}}$ and Secs.~\ref{sec:seven} and \ref{sec:network} use the hybrid coupling for all crossings. With the measured level difference $\Delta_{\mathrm u}$ and $\Delta_{\mathrm{path}}$ give $4.1\%$ and $2.9\%$ (Secs.~\ref{sec:uniform} and \ref{sec:path}): the prediction of single flips is limited by the product-state level difference rather than by the coupling.

\emph{Six oscillators.} For the nine six-oscillator networks at $h=1$ (74 linear runs with $T\le640$, 72 informative) the regimes of Sec.~\ref{sec:regimes} reappear. The form~\eqref{eq:expo} fitted to the exact curve reproduces the failure to $9\%$ (99\% within a factor of two), and the Landau--Zener model with the exact minimum gap to $21\%$. The prediction from the reduced models, available for eight of the nine instances (65 runs), is within $15\%$ in median (74\% of the points within a factor of two): within $3$--$17\%$ on six instances, and off by factors of $6$ and $9$ on two. On \#296 ($\dH=2$) the predicted minimum gap is $e^{0.69}$ too large, an error that the slow-sweep exponent squares; on \#162 the product state has no root, and the zero-point fallback gives a level slope five times too small ($0.07$ against $v_{\mathrm{LZ}}=0.33$), so the predicted sweep is far too adiabatic; Sec.~\ref{sec:network} corrects \#162. On the eight six-oscillator pairs the window at $\ps$ exceeds the window at $p_{\mathrm d}$ in success by a median $0.13$.

\subsection{Seven oscillators}
\label{sec:seven}

The largest networks we can solve exactly at $h=1$ have seven oscillators (even-parity dimension $2\times10^8$ with 17 Fock levels per mode). From 300 networks of the same generator we selected, from classical quantities alone, the crossings with $\Sp\ge1$, $\dH\le2$ and a predicted crossing time that places $T=50$ and $100$ in the informative range. Six instances qualified, two single and four double flips, with $\Lambda=0.01$--$2$ and $g=0.25$--$3.8$. Their gap curves have the form~\eqref{eq:expo} (median rms ratio to the Landau--Zener form $0.30$), with the minimum $0.02$--$0.40$ beyond the diabatic crossing. The reduced models predict the position of the minimum to a median $0.14$, five of six within $0.25$ (zero-point estimate: $1.23$). They predict the minimum gap of the single flips to $e^{-0.16}$ and $e^{0.01}$; for the double flips the hybrid coupling is too large by $e^{0.3}$--$e^{0.9}$, and by $e^{2.5}$ on the deepest one (\#272, $\Sp=4.8$).

Several of the twelve seven-oscillator sweeps end with appreciable population outside the two configurations of the crossing. We write the failure as $P_{\mathrm{fail}}=P_A+P_{\mathrm{other}}$, with $P_A$ the population of the partner configuration of the crossing. The single flips fail almost entirely into $A$ ($P_{\mathrm{other}}\le0.05$ in three of four runs, $0.20$ in the fourth), and the two-level prediction from the reduced models gives $P_A$ to a median $0.20$ in $\ln$. On three of the four double flips $P_{\mathrm{other}}$ is $0.15$--$0.61$, up to 90\% of the failure (\#272, $T=100$): after a two-flip crossing the seven-oscillator network does not stay within the two configurations of the crossing but continues into a third, which no model of an isolated crossing contains. The Landau--Zener model with the exact minimum gap matches the total failure more closely (median $0.12$ against $0.49$) because it overestimates the failure into $A$ by about as much as the leakage adds; against $P_A$ on the double flips it is off by $e^{0.64}$, the reduced models by $e^{0.33}$. With 18 levels per mode $\ln\Dmin$ changes by at most $6\times10^{-3}$ and $\ps$ by $7\times10^{-4}$ (four gap curves), and the failure of an annealing run (\#68, $T=50$) from $0.620$ to $0.633$, well below the model differences above. Section~\ref{sec:network} flags these crossings with an isolation index computed from the landscape and describes them with a network of configurations built from the same ingredients.

\subsection{Isolated crossings, product-state collapse, and the configuration network}
\label{sec:network}

The isolation index $\delta$ measures how closely a neighboring configuration approaches the crossing pair. For each crossing we consider the sign configurations within Hamming distance two of $A$ or $B$ (patterns related by global inversion identified) and select those of the configuration network below. The isolation index $\delta$ is the closest approach, for $p\ge p_{\mathrm{ref}}-1$, of the product-state level of a selected configuration to the level of $A$ or of $B$; where no configuration is selected, it is the closest approach of the nearest candidate in harmonic zero-point energy. Over the 1019 linear runs with $T\ge50$ and $P_{\mathrm{fail}}\ge0.02$ at $n=4$, 6 and 7, $\delta$ separates the runs in which at least 5\% of the population ends outside the crossing pair from the others with an area under the ROC curve of $0.936$. Leakage of at least 5\% occurs in 1 of the 772 runs with $\delta\ge0.25$ and in 58 of the 164 runs with $\delta<0.1$. At seven oscillators the four instances with leakage have $\delta<0.1$ and the two others $0.82$ and $1.42$, and for the four the configuration that sets $\delta$ is the main recipient of the leaked population. On isolated crossings the two-level prediction holds at all three sizes, with median errors $0.067$ ($n=4$, 727 runs), $0.139$ ($n=6$) and $0.18$ ($n=7$).

The shallow crossings missed in ratio and the six-oscillator instance \#162 share one mechanism. For all 67 shallow four-oscillator crossings without a product-state root, $\varepsilon_{\mathrm G}$ stays positive over the whole pump range in which the product states of both branches exist: in the pump range of the crossing the flipped oscillator is too soft to hold a localized mean-field state of one branch, the level difference is not defined there, and the two-level model sees no crossing (median error $0.86$). The hybrid model keeps the flipped oscillator fully quantum and gives the level difference where the product state does not, $\varepsilon_{\mathrm{hyb}}=-2\lambda^*\bar X+\Delta Z_R$, with the resonance tilt $\lambda^*$ converted by the dipole $\bar X$ of the localized hybrid state. Where that state is strongly mixed ($|\langle X\rangle_0|<0.4X_A$, the localization criterion of Appendix~\ref{app:hybrid}) the conversion is ill defined and $\varepsilon_{\mathrm{hyb}}$ jumps between pump points, so we fit a straight line to the points where it is defined. If $\varepsilon_{\mathrm G}$ increases monotonically over its range of validity it is kept there and continued below its edge by the fitted line; if it turns back near its edge, the product state is already collapsing and the fitted line is used throughout. For \#162 the line has slope $0.217$ (exact $v=0.219$) and its root at $3.5$ ($p_{\mathrm d}=3.62$); the error falls from $1.79$ to $0.08$ and the minimum gap is predicted to $e^{-0.01}$. On the 67 shallow crossings the median error falls from $0.86$ to $0.20$, below that of the Landau--Zener model with the exact minimum gap ($0.27$); deep crossings are unchanged ($0.071$ against $0.070$), and the six-oscillator median drops from $0.155$ to $0.114$.

For crossings that are not isolated, the same ingredients define a network of configurations. The configurations within Hamming distance two of $A$ or $B$ whose harmonic zero-point level comes within 1 of $A$ or $B$ for $p\ge p_{\mathrm{ref}}-1$ (at most six besides $A$ and $B$, ranked by their closest approach) enter an $N$-level Hamiltonian with their product-state levels on the diagonal and, for every pair at Hamming distance at most two whose levels come close, half the hybrid resonance gap off the diagonal, taken positive. The coupling of $A$ and $B$ is present from the start; every other coupling is switched on with the ramp $3u^2-2u^3$, $u$ rising from 0 to 1 over 0.5 pump units after both configurations have product-state levels and $p\ge p_{\mathrm{ref}}-1$, below which the configurations of the bifurcation region are not distinct. Restricted to $A$ and $B$ the network reproduces the two-level prediction to $2\times10^{-4}$ in $\ln P_{\mathrm{fail}}$.

Applied to all 12 seven-oscillator runs it gives the total failure probability with a median $|\ln(P_{\mathrm{pred}}/P_{\mathrm{fail}})|$ of $0.16$, compared with $0.49$ for the two-level model ($0.192$ in Table~\ref{tab:net}, where the two instances with $\delta\ge0.25$ keep the two-level model); the leaked population $P_{\mathrm{other}}$ has a median absolute error of $0.06$ and the population of $A$ a median log error of $0.21$. The model identifies the main receiving configuration in only four of the seven runs with $P_{\mathrm{other}}\ge0.1$: it estimates how much population leaves the pair better than where it goes. Using the network where $\delta<0.25$ and the two-level model elsewhere gives Table~\ref{tab:net}: over all 1414 informative runs the median error is $0.113$, against $0.137$ for the two-level prediction of Sec.~\ref{sec:anneal} and $0.27$ for the Landau--Zener model with the exact minimum gap, and 86\% of the runs are within a factor of two.

\begin{table}[htbp]
\caption{Median $|\ln(P_{\mathrm{pred}}/P_{\mathrm{fail}})|$ on the informative linear runs, $T=20$--$1300$: two-level prediction of Sec.~\ref{sec:anneal} with the hybrid coupling, refined prediction (level difference from the quantum flipped oscillator where the product state collapses; configuration network where $\delta<0.25$), and Landau--Zener with the exact minimum gap. At $n=7$ the Landau--Zener error is small through a cancellation: the model overestimates the failure into $A$ by about as much as it omits in leakage (Sec.~\ref{sec:seven}).}
\label{tab:net}
\begin{ruledtabular}
\begin{tabular}{lcccc}
set & runs & two-level & refined & LZ, $\Dmin$\\
\hline
$n=4$, $\Sp\ge1$ & 687 & $0.070$ & $0.074$ & $0.280$\\
$n=4$, $\Sp<1$ & 650 & $0.636$ & $0.208$ & $0.272$\\
$n=6$, $h=1$ & 65 & $0.155$ & $0.105$ & $0.203$\\
$n=7$, $h=1$ & 12 & $0.492$ & $0.192$ & $0.117$\\
all & 1414 & $0.137$ & $0.113$ & $0.27$\\
\end{tabular}
\end{ruledtabular}
\end{table}

One systematic deviation remains. At four oscillators the hybrid coupling of two-flip crossings misses the second tunneling path (Sec.~\ref{sec:zero}), which leaves the minimum gap nearly unaffected; at six and seven oscillators it is too large (median $\ell=-0.20$ at $n=6$ and $-0.3$ to $-2.5$ at $n=7$, against $+0.09$ at $n=4$), which makes \#296 the largest six-oscillator deviation (median error $2.21$). Quantizing the spectators with the largest displacement between the two minima lowers the coupling monotonically: at $p_{\mathrm{ref}}=3.41$, $\ln\Delta_{\mathrm t}$ of \#296 is $-0.95$, $-1.11$ and $-1.28$ with two, three and four quantum modes. With four modes the error of \#296 falls to $0.69$ and that of the seven-oscillator two-flip crossings from $0.52$ to $0.26$; the sequence has not converged at this size, and the step is not included in Table~\ref{tab:net}. The two deviations thus have different origins and opposite signs. The second path belongs to the smallest network, where the complementary set is as small as the flipped one; from six oscillators on its action is too large to contribute. There the hybrid coupling errs through the oscillators that do not flip: relaxed classically, they follow the flipped oscillators at no cost, and each of them that is made quantum lowers the coupling.

\subsection{Systematic error profile of the reduced models}
\label{sec:regime}

Evaluated at the measured $\ps$, the hybrid model's error for $\dH=1$ drifts mildly with $h$, from $-0.16$ at $h\le0.35$ to $+0.09$, $+0.24$, and $+0.41$ at $h=0.5$, $0.7$, and $1$ (rank correlation $0.97$). This drift is the geometric factor of Eq.~\eqref{eq:zero}: because the level difference is nonzero at $\ps$, $\Dmin>\Delta_{\mathrm t}(\ps)$. The main error source when using harmonic inputs alone is crossing position: at $h=1$, $\pzp$ errs by $-1$ to $-2$, and extracting the level difference from the hybrid resonance tilt plus harmonic spectator zero-point energy performs similarly ($0.48$ against $0.55$ for $\pzp$ at $n=4$, $h=0.5$--$1$). Combining the anharmonic product state of Sec.~\ref{sec:locator} with the two-gap-scale structure of Sec.~\ref{sec:twoscales} removes this position bottleneck; full scope boundaries across sweep speeds, flip classes, and network sizes are consolidated in Sec.~\ref{sec:discussion}.

\section{Photon loss}
\label{sec:lossall}

\subsection{Dephasing and leakage at a crossing}
\label{sec:loss}

Ref.~\cite{Paper2} computed the annealing of these networks with single-photon loss, $L_i=\sqrt\gamma\,\hat a_i$ (the rate $\gamma$ is denoted $\kappa$ there), by quantum trajectories in the full Fock space with exact read-out. Loss contracts the success of different schedules toward a common value, it removes the gain of the window at $\ps$ by $\gamma/K\approx0.01$, the photon jumps that lower the success occur mostly before the crossing, and a truncated-Wigner simulation with matched loss contracts only weakly. A Landau--Zener transition at the minimum gap with dephasing localized there does not account for these observations (Appendix~\ref{app:loss}). The measured curves point to the mechanism: the coherence that matters is the one between $A$ and $B$ in the region below the crossing where the coupling dominates.

Restricted to the two configurations, a jump $\hat a_i$ multiplies $A$ and $B$ by their amplitudes $x_{A,i}/\sqrt h$ and $x_{B,i}/\sqrt h$, which have opposite signs on the flipped oscillators. Averaged over jumps it leaves the populations unchanged and damps the coherence at
\begin{equation}
\Gamma(p)=\frac{\gamma}{2h}\sum_i\big[x_{A,i}(p)-x_{B,i}(p)\big]^2,
\label{eq:Gamma}
\end{equation}
with $x_{A,B}$ the classical minima (median $\Gamma/\gamma=8.2$ at $\pd$ for the crossings below; $5.8$ for single flips). The two-level problem with the measured $\varepsilon(p)$, $\Dc(p)$ and this dephasing, integrated as Bloch equations from the ground state at $\pd-2.5$, is a model of lossy annealing without fitted parameters; we call it the classical-rate model.

\emph{Exact configuration states and the two parity sectors.} A jump takes the even-parity state into the odd sector, where the two configurations have their own level difference and coupling, and Eq.~\eqref{eq:Gamma} uses classical amplitudes. Both can be replaced by exact quantities. On the pump grid of every crossing below we computed the three lowest states of both parity sectors, their configuration states by the construction of Sec.~\ref{sec:measured}, and the matrix elements $M^{(i)}_{X'Y}=\langle X'|\hat a_i|Y\rangle$ between the configuration states $Y\in\{A,B\}$ of one sector and $X'$ of the other, with signs fixed by continuity along the pump. Before the crossing the odd sector has a smaller coupling, by a median $e^{-1.2}$ at $\pd-1.5$ for single flips and by $e^{-3.4}$ to $e^{-1.4}$ between $\pd-1.5$ and $\pd$ for two flips at four oscillators, where the two $\mathbb Z_2$ paths of Sec.~\ref{sec:zero} enter with opposite signs; at the crossing the two sectors agree for single flips. The dephasing rate of the exact states, $\tfrac\gamma2\sum_i(M^{(i)}_{A'A}-M^{(i)}_{B'B})^2$, is a median $0.50$, $0.54$, $0.63$ and $0.70$ of Eq.~\eqref{eq:Gamma} at $\pd-1.5$, $\pd-0.75$, $\pd$ and $\pd+0.75$: the zero-point motion makes the configurations less distinguishable than their classical minima. A jump from $A$ puts 19\%, 15\%, 8\% and 2\% of its weight outside the pair of the other sector at these pumps, mostly into excitations within the same well. These keep the sign pattern and are not what the read-out below counts as leaving the pair; the population that changes configuration is smaller. The two-level model of both sectors,
\begin{equation}
\dot\rho_e=-i[H_e,\rho_e]-\tfrac\gamma2\{N_e,\rho_e\}+\gamma\sum_iM^{(i)}_{eo}\,\rho_o\,M^{(i)\mathsf T}_{eo},
\label{eq:jumpmodel}
\end{equation}
and the same with $e\leftrightarrow o$, with $H$ the measured curves of each sector, $N_{XY}=\sum_i\langle X|\hat n_i|Y\rangle$, and the sign of $|B\rangle$ in each sector chosen such that its coupling is positive (the matrices $M^{(i)}$ and $N$ are transformed with the same signs), is a model of lossy annealing built from the exact configuration states without fitted parameters; its trace decreases by the weight that the jumps put outside the pair.

The trajectories cover 28 four-oscillator crossings at $h=1$. Thirteen are crossings of Ref.~\cite{Paper2} that have measured curves (seven single and six double flips; four with $\Sp\ge1$). For these that work provides, with eight trajectories each, the linear sweep and the window at $\ps$ (80\% of $T$ within $\pm1$ of the predicted $\ps$) at $T=50$ for $\gamma/K=0.001$--$0.03$, and at $T=100$ for $\gamma/K=0.0015$ and $0.005$. We add, with 64 trajectories each, fast linear sweeps ($T=20$, $\gamma/K=0.01$, $0.03$) and the window before the crossing of Sec.~\ref{sec:windows} at $T=50$ ($\gamma/K=0.003$, $0.01$), together with linear sweeps on the same trajectory streams. The other 15 are the remaining crossings at $h=1$ with $\Sp\ge1$ and measured curves (11 single and four double flips), with the same fast and linear sweeps and, on 14 of them, the window at $\ps$ of Sec.~\ref{sec:speed} (half of $T$ within $\pm0.75$ of $\ps$) at $T=50$ ($\gamma/K=0.003$, $0.01$). Numerical settings are given in Appendix~\ref{app:loss}.

\begin{table*}[tp]
\caption{Photon loss, 13 crossings at $h=1$: change of the mean success with respect to $\gamma=0$ for the linear sweep and for the window at $\ps$, and the gain of the window over the linear sweep; exact trajectories~\cite{Paper2} $|$ classical-rate model, the two-level problem with the measured curves and the dephasing~\eqref{eq:Gamma}. Jumps: mean number per trajectory, linear sweep. At $\gamma=0$: success $0.680\,|\,0.672$ (linear) and $0.781\,|\,0.790$ (window) at $T=50$, $0.795\,|\,0.761$ and $0.889\,|\,0.880$ at $T=100$.}
\label{tab:loss}
\begin{ruledtabular}
\begin{tabular}{llcccc}
$T$ & $\gamma/K$ & jumps & linear & window at $\ps$ & gain\\
\hline
50 & 0 & 0 & -- & -- & $+0.101\,|\,{+0.118}$\\
 & 0.001 & 0.4 & $-0.003\,|\,{-0.018}$ & $-0.030\,|\,{-0.048}$ & $+0.074\,|\,{+0.088}$\\
 & 0.003 & 1.3 & $-0.046\,|\,{-0.048}$ & $-0.085\,|\,{-0.115}$ & $+0.062\,|\,{+0.051}$\\
 & 0.005 & 2.2 & $-0.063\,|\,{-0.072}$ & $-0.138\,|\,{-0.159}$ & $+0.027\,|\,{+0.031}$\\
 & 0.01 & 4.4 & $-0.113\,|\,{-0.112}$ & $-0.214\,|\,{-0.220}$ & $0.000\,|\,{+0.010}$\\
 & 0.03 & 12.8 & $-0.254\,|\,{-0.164}$ & $-0.351\,|\,{-0.280}$ & $+0.004\,|\,{+0.002}$\\
100 & 0 & 0 & -- & -- & $+0.093\,|\,{+0.119}$\\
 & 0.0015 & 1.2 & $-0.029\,|\,{-0.079}$ & $-0.098\,|\,{-0.159}$ & $+0.025\,|\,{+0.039}$\\
 & 0.005 & 4.1 & $-0.203\,|\,{-0.177}$ & $-0.266\,|\,{-0.294}$ & $+0.030\,|\,{+0.001}$\\
\end{tabular}
\end{ruledtabular}
\end{table*}

Table~\ref{tab:loss} gives the comparison with the classical-rate model. At $T=50$ it reproduces the loss-induced decrease of the success for $\gamma/K\le0.01$, for the linear sweep ($-0.048$, $-0.072$, $-0.112$ against the exact $-0.046$, $-0.063$, $-0.113$ at $\gamma/K=0.003$, $0.005$, $0.01$) and for the window ($-0.220$ against $-0.214$ at $0.01$); the per-crossing differences ($0.03$--$0.07$ in median) are of the size of the Monte-Carlo errors of eight trajectories. It reproduces the main observation of Ref.~\cite{Paper2}: the gain of the window, $+0.10$ without loss, falls to $+0.06$, $+0.03$ and $0.00$ (model $+0.05$, $+0.03$, $+0.01$). On the deep crossings with a window at $\ps$ (14) its gain is larger, $+0.14$ without loss, and falls to $+0.11$ and $+0.04$ at $\gamma/K=0.003$ and $0.01$ (positive on 93\% and 79\% of the crossings); the model gives the decrease but overestimates it ($+0.12$, $+0.06$, $+0.02$). The window spends time in the region where the coupling dominates, and the dephasing there undoes the coherent following that the slow-down is meant to provide. At $\gamma/K=0.03$, with $13$ jumps per trajectory, the model underestimates the loss of success ($-0.16$ against $-0.25$). At $T=100$ it overestimates the loss of success at $\gamma/K=0.0015$ ($-0.08$ against $-0.03$) and is close at $0.005$. The linear sweeps at $T=50$ with 64 trajectories per point give the decrease over all 28 crossings as $-0.023$ and $-0.082$ at $\gamma/K=0.003$ and $0.01$ (model $-0.038$, $-0.088$; on the 15 deep crossings $-0.022$ and $-0.076$, model $-0.030$ and $-0.067$): at $\gamma/K=0.01$ the model is within 10\%, at $0.003$ it overestimates the loss of success on the shallower crossings.

\begin{figure}[htbp]
\centering
\includegraphics[width=\columnwidth]{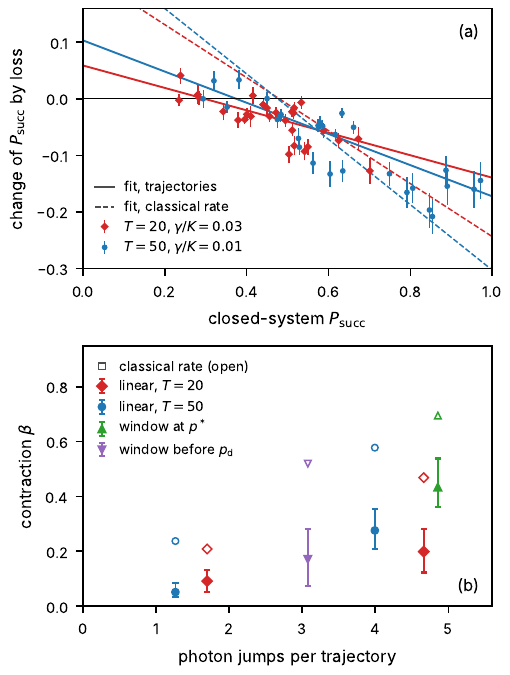}
\caption{Loss contracts the success toward a common value. (a) Change of the success by loss against the closed-system success, for each of the 28 crossings at $h=1$: linear sweeps with $T=20$, $\gamma/K=0.03$ (diamonds) and $T=50$, $\gamma/K=0.01$ (circles), with the fits of Eq.~\eqref{eq:contract} to the trajectories (solid) and to the classical-rate model (dashed). (b) Contraction coefficient $\beta$ of every schedule and rate of Table~\ref{tab:contract} against the mean number of photon jumps per trajectory, with 95\% bootstrap intervals (filled: trajectories; open: classical-rate model). The window gains under loss are shown in Fig.~3(c) of the Letter~\cite{Letter}.}
\label{fig:lossfig}
\end{figure}

\emph{Contraction toward a common value.} The means over crossings do not show how each crossing responds. Over the 28 crossings with new trajectories the loss-induced change of the success is linear in the closed-system success,
\begin{equation}
\delta P_{\mathrm{succ}}=-\beta\,\big(P_{\mathrm{succ}}-P_\infty\big),
\label{eq:contract}
\end{equation}
for every schedule and rate (Table~\ref{tab:contract}, Fig.~\ref{fig:lossfig}): loss contracts the success of each crossing toward $P_\infty=0.30$--$0.37$, by a fraction $\beta$ that grows with the number of photon jumps. This is the contraction toward a common value that Ref.~\cite{Paper2} found across schedules. The classical-rate model gives the change of each crossing with a correlation of $0.5$--$0.85$, but it contracts toward $\tfrac12$ and $1.6$--$4.7$ times too strongly. Crossings with $P_{\mathrm{succ}}<\tfrac12$ gain success in the model ($+0.054$ on eight crossings at $T=50$, $\gamma/K=0.01$) and not in the exact runs ($-0.006$), while those above $\tfrac12$ lose more in the model ($-0.145$ against $-0.113$). The agreement of the mean changes at $T=50$ found above comes from these two errors offsetting. The four crossings whose closed-system success at $T=20$ lies below $P_\infty$ do not lose: their success changes by $+0.01$ on average at both rates, and that of \#381 by $+0.04\pm0.01$ at $\gamma/K=0.03$. Equation~\eqref{eq:contract} implies that a crossing in the valley of Sec.~\ref{sec:regimes}, whose closed-system success is far below $P_\infty$, would gain from loss; the trajectories contain no crossing with $g<0.5$, so this is not tested here.

\begin{table*}[tp]
\caption{Loss contracts the success toward a common value: weighted fit of Eq.~\eqref{eq:contract} to the 28 crossings at $h=1$ with new trajectories (windows: the crossings on which they were run), with 95\% bootstrap intervals for $\beta$, the same fit to the classical-rate model, and the correlation between exact and model changes per crossing. Jumps: mean number per trajectory.}
\label{tab:contract}
\begin{ruledtabular}
\begin{tabular}{llcccccc}
schedule & $\gamma/K$ & jumps & $\beta$ & $P_\infty$ & model $\beta$ & model $P_\infty$ & corr.\\
\hline
linear, $T=20$ & 0.01 & 1.7 & $0.09$ [0.05, 0.13] & 0.35 & 0.21 & 0.47 & 0.47\\
 & 0.03 & 4.7 & $0.20$ [0.12, 0.28] & 0.30 & 0.47 & 0.48 & 0.56\\
linear, $T=50$ & 0.003 & 1.3 & $0.05$ [0.03, 0.08] & 0.30 & 0.24 & 0.47 & 0.59\\
 & 0.01 & 4.0 & $0.28$ [0.21, 0.36] & 0.37 & 0.58 & 0.48 & 0.79\\
window at $\ps$ (14) & 0.01 & 4.9 & $0.43$ [0.36, 0.54] & 0.35 & 0.70 & 0.47 & 0.70\\
window before (13) & 0.01 & 3.1 & $0.17$ [0.07, 0.28] & 0.33 & 0.52 & 0.49 & 0.85\\
\end{tabular}
\end{ruledtabular}
\end{table*}

\emph{Where the population goes.} For the linear sweeps at $T=20$, $\gamma/K=0.03$ and $T=50$, $\gamma/K=0.01$ on the 28 crossings we recorded the probability of every sign pattern. The read-out separates two processes (Table~\ref{tab:jump}). Within the pair, loss dephases the configurations: the success within the pair, $q=P_B/(P_A+P_B)$, contracts toward $q_\infty=0.47$, by $\beta_q=0.29$ and $0.32$. The model~\eqref{eq:jumpmodel} gives $0.36$ and $0.35$, with $q_\infty=0.52$ and $0.46$ (per-crossing correlation $0.53$ and $0.76$, median error of $\delta q$ $0.016$ and $0.021$); the classical rate gives $0.47$ and $0.58$. Out of the pair, the population of the other configurations grows by $0.065$ and $0.057$, from $0.054$ and $0.011$ without loss, and 78\% of it arrives in configurations one flip from $A$. A photon jump sends 5\% of the population out of the pair if it occurs more than $1.5$ below $\pd$, 4--5\% between $\pd-1.5$ and $\pd-0.5$, 1--2\% within half a pump unit of $\pd$, and almost none later, where the configurations of the crossing are well separated from their neighbors. A related leakage has been measured: photons injected into a superconducting KPO, emulating a coupled neighbor, excite it out of the two-state subspace and shorten its bit-flip time by an order of magnitude~\cite{Kano2026}. This leakage, the same at both speeds, places $P_\infty$ below $\tfrac12$, since the success is $q$ times the weight left in the pair. With the exact states the model also gives the decrease of the gain of the window at $\ps$ on the deep crossings ($0.117$, $0.082$, $0.043$ at $\gamma/K=0$, $0.003$, $0.01$, against $0.141$, $0.111$, $0.044$) and the smaller loss of the window before the crossing ($-0.050$, $-0.038$, $-0.024$ against $-0.088$, $-0.078$, $-0.047$), but it keeps a third of the gain of the window of Ref.~\cite{Paper2} on its shallower crossings at $\gamma/K=0.01$ ($0.039$ against $0.000$) [Fig.~3(c) of the Letter~\cite{Letter}].

\begin{table*}[tp]
\caption{Where the population goes, linear sweeps on the 28 crossings at $h=1$: contraction of the success within the pair, $q=P_B/(P_A+P_B)$, toward $q_\infty$ (linear fit over the crossings) with coefficient $\beta_q$, exact, from the two-sector model~\eqref{eq:jumpmodel} with the exact configuration states, and from the classical-rate model; correlation of exact and model $\delta q$ per crossing; population of the configurations outside the pair without loss and its loss-induced increase.}
\label{tab:jump}
\begin{ruledtabular}
\begin{tabular}{llcccccccc}
schedule & $\gamma/K$ & jumps & $q_\infty$ & $\beta_q$ & model $\beta_q$ & model $q_\infty$ & classical $\beta_q$ & corr. & outside pair, $\gamma=0$ $\to$ change\\
\hline
linear, $T=20$ & 0.03 & 4.7 & 0.47 & 0.29 & 0.36 & 0.52 & 0.47 & 0.53 & $0.054\to+0.065$\\
linear, $T=50$ & 0.01 & 4.0 & 0.47 & 0.32 & 0.35 & 0.46 & 0.58 & 0.76 & $0.011\to+0.057$\\
\end{tabular}
\end{ruledtabular}
\end{table*}

We group the trajectories by the pump at their first photon jump. Trajectories whose first jump comes before $\pd-2.5$, below the start of the model, are 1--3\% of all and change the mean success by at most $5\times10^{-4}$. Jumps within one pump unit of $\pd$ account for 54--71\% of the change, jumps between $\pd-2.5$ and $\pd-1$ for 8--22\%, and later jumps for the rest; trajectories without a jump contribute less than $10^{-3}$. Most of the change in success comes from trajectories whose first jump falls where the coupling and the level difference are comparable.

\emph{Fast sweeps.} At $T=20$ loss lowers the mean success of the 28 crossings by $0.011$ and $0.037$ at $\gamma/K=0.01$ and $0.03$ (1.7 and 4.7 jumps per trajectory), against $0.082$ at $T=50$, $\gamma/K=0.01$ (4.0 jumps). In the configuration read-out a fast sweep keeps $q$ near $\tfrac12$ within the pair (median $0.48$), the weight of $B$ in the strongly mixed state before the crossing, where dephasing changes the balance of the pair only slightly: $q$ changes by $-0.005$ on average, against $-0.050$ at $T=50$. A fast sweep loses mainly the population that leaves the pair, 6\% at both speeds. Per photon jump the within-pair contraction is about the same (Table~\ref{tab:jump}); dephasing removes the success that slower sweeps build above $\tfrac12$ by coherent following. On the 13 crossings of Ref.~\cite{Paper2} the success at $T=20$ is $0.497$, $0.483$ and $0.452$ at $\gamma/K=0$, $0.01$, $0.03$, against $0.680$, $0.567$ and $0.426$ at $T=50$; on the 15 deep crossings it is $0.434$, $0.425$ and $0.404$, which stays $e^{0.71}$ above the minimum-gap estimate at $\gamma/K=0.03$ ($e^{0.75}$ without loss). The classical-rate model gives no mean change at $T=20$ ($-0.001$ and $+0.001$), because its contraction toward $\tfrac12$ raises about as many crossings as it lowers. The window before the crossing lowers the success at every loss rate ($-0.088$, $-0.078$, $-0.047$ at $\gamma/K=0$, $0.003$, $0.01$; negative on 12 of the 13 crossings).

Two observations of Ref.~\cite{Paper2} thus have a common origin. The gain of slowing down disappears because it is coherence between the configurations, built where the coupling dominates, and dephasing there undoes it; a classical flow has no such superposition, and the matched truncated-Wigner simulation of Ref.~\cite{Paper2} contracts only weakly. Trajectories with a first jump near the diabatic crossing account for most of the change in success, and at the two settings of Table~\ref{tab:jump} loss raises the final population outside the pair by about six percentage points, which places the common value below $\tfrac12$. Loss leaves intact the within-pair success near $\tfrac12$ that a fast sweep retains, the regime of the device of Sec.~\ref{sec:device}.

\subsection{Parameters of a present device}
\label{sec:device}

The experiment of Ref.~\cite{Yamaji2025PRApplied} anneals two KPOs with frequency-chirped drives. Without modeling that protocol, we take the parameters of the device, its Kerr coefficient, loss, coupling, photon number and ramp time, and ask what they imply for pump sweeps through the crossings of our four-oscillator networks. The KPO pair has a Kerr coefficient $|K|/2\pi=12.6$~MHz, a total photon loss of $2\pi\times1.06$ and $1.30$~MHz, a coupling of $2\pi\times6.9$~MHz between the two oscillators, coherent amplitudes $3.4$--$4.0$, and a pump ramp of $400$~ns. Its Hamiltonian is $-\hat H$ of Eq.~\eqref{eq:H} with $Kh=|K|$, $\tilde\Delta_i$ equal to minus its detuning, and $\xi_0J_{12}$ equal to that coupling, and its loss term is that of our trajectories, with $\gamma$ equal to that loss. We quote the loss in units of the Kerr coefficient of the oscillators, $\gamma/(Kh)$, which is $0.094$ for the device. In our networks the couplings and the photon number both scale as $1/h$ in units of $|K|$, so a single $h$ cannot match both. Its $12$--$16$ photons per oscillator correspond to $h\approx0.5$, where our networks hold $11$--$12$ at $p_{\mathrm f}=7$; in these units $K/2\pi=25.2$~MHz, the time unit is $6.3$~ns, the ramp is $T=63$, the loss is $\gamma/K=0.047$, and the unchirped detuning of $-20$~MHz used there is $\tilde\Delta=0.79$. Its coupling and detunings correspond to $h=1$, where $K/2\pi=12.6$~MHz, the time unit is $12.6$~ns, the ramp is $T=32$, the loss is $\gamma/K=0.094$, and the oscillators hold $5$--$6$ photons at $p_{\mathrm f}$, a number the device sets with its pump amplitude; we simulated both settings.

At $h=0.5$ we took the three deep single-flip crossings that come closest to the device ($\Sp=1.4$--$2.0$, $T_\times=97$--$137$, i.e.\ $0.6$--$0.9~\mu$s). Their detunings, $26$--$39$~MHz, and photon numbers, $11$--$12$, are those of the device; their couplings reach $11$--$12$~MHz, about $1.7$ times the coupling of the pair. On each we ran quantum trajectories as in Sec.~\ref{sec:loss} (64 per setting) at $\gamma/K=0.047$, $0.015$, $0.005$ and $0.0015$: linear sweeps at $T=20$, $40$, $56$ and $110$ ($0.13$--$0.70~\mu$s), the windows of Sec.~\ref{sec:speed} at $\pd-1.75$ and $\ps$ at $T=110$, and the $T=56$ sweep stopped at eight pumps between $\pd-2.2$ and $\pd+0.9$ (at $\gamma/K=0.047$ and $0.005$). At $h=1$ we took four deep single-flip crossings ($\Sp=1.4$--$5.2$, $T_\times=23$--$139$, i.e.\ $0.3$--$1.8~\mu$s), whose couplings, $6.1$--$6.3$~MHz, and detunings, $18$--$28$~MHz, are within those of the device. We ran linear sweeps at $T=20$, $28$, $40$, $56$, $80$ and $110$ ($0.25$--$1.39~\mu$s), the two windows at $T=56$ and $110$, and the $T=28$ sweep, which lasts as long as the $T=56$ sweep at $h=0.5$, stopped at eight pumps between $\pd-2.1$ and $\pd+1.3$, at $\gamma/K=0.094$, $0.03$, $0.01$ and $0.003$ (stopped sweeps at $0.094$ and $0.01$). The two sets thus share the ratios $\gamma/(Kh)=0.094$ (the device), $0.03$, $0.01$ and $0.003$. At $h=1$ every coupling of our four-oscillator networks, at most $0.5\,|K|$, is within that of the device, so the 28 crossings of Sec.~\ref{sec:loss} are device crossings as well; on them we ran linear sweeps at $T=20$, $28$ and $56$ at the device loss, with the settings and trajectory streams of that section. The closed-system values are those of Sec.~\ref{sec:speed}.

\begin{table}[htbp]
\caption{Deep crossings at the parameters of the device of Ref.~\cite{Yamaji2025PRApplied}: three at $h=0.5$ (photon number of the device; $T=20$, $56$, $110$ last $0.13$, $0.35$, $0.70~\mu$s), four at $h=1$ (coupling and detunings of the device; $T=20$, $28$, $56$, $110$ last $0.25$, $0.35$, $0.71$, $1.39~\mu$s), and the 19 deep crossings of Sec.~\ref{sec:loss} at $h=1$ (0.01 and 0.03: Sec.~\ref{sec:loss}). Mean success of linear sweeps, and mean gain over the linear sweep of the same trajectories of the window before the crossing (at $\pd-1.75$; row ``before'') and of the window at $\ps$ ($T=110$ at $h=0.5$, $T=56$ at $h=1$), for the closed network and for quantum trajectories at four loss rates $\gamma/(Kh)$; $0.094$ is the device. LZ: Landau--Zener at the minimum gap. Monte Carlo standard errors of the trajectory means over the selected crossings: up to $0.02$.}
\label{tab:device}
\begin{ruledtabular}
\begin{tabular}{lcccccc}
 & & \multicolumn{4}{c}{$\gamma/(Kh)$} & \\
 & closed & $0.003$ & $0.01$ & $0.03$ & $0.094$ & LZ\\
\hline
\multicolumn{7}{l}{$h=0.5$}\\
$T=20$ & $0.395$ & $0.398$ & $0.395$ & $0.389$ & $0.392$ & $0.081$\\
$T=56$ & $0.454$ & $0.451$ & $0.439$ & $0.436$ & $0.457$ & $0.207$\\
$T=110$ & $0.522$ & $0.509$ & $0.504$ & $0.468$ & $0.427$ & $0.361$\\
before & $-0.062$ & $-0.056$ & $-0.040$ & $-0.035$ & $+0.037$ & \\
at $\ps$ & $+0.181$ & $+0.130$ & $+0.077$ & $+0.021$ & $+0.029$ & \\
\hline
\multicolumn{7}{l}{$h=1$}\\
$T=20$ & $0.370$ & $0.366$ & $0.362$ & $0.371$ & $0.343$ & $0.195$\\
$T=28$ & $0.411$ & $0.407$ & $0.412$ & $0.389$ & $0.354$ & $0.259$\\
$T=56$ & $0.521$ & $0.504$ & $0.445$ & $0.378$ & $0.333$ & $0.435$\\
$T=110$ & $0.677$ & $0.533$ & $0.462$ & $0.365$ & $0.340$ & $0.641$\\
before & $-0.080$ & $-0.074$ & $-0.034$ & $-0.025$ & $+0.004$ & \\
at $\ps$ & $+0.186$ & $+0.093$ & $+0.051$ & $+0.029$ & $+0.013$ & \\
\hline
\multicolumn{7}{l}{$h=1$, 19 crossings}\\
$T=20$ & $0.437$ & & $0.429$ & $0.407$ & $0.377$ & $0.241$\\
$T=28$ & $0.485$ & & & & $0.379$ & $0.311$\\
$T=56$ & $0.594$ & & & & $0.384$ & $0.483$\\
\end{tabular}
\end{ruledtabular}
\end{table}

\begin{figure*}[tp]
\centering
\includegraphics[width=\textwidth]{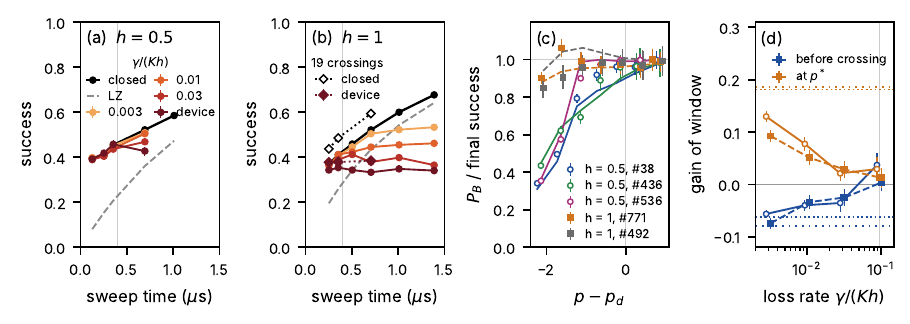}
\caption{Deep crossings at the parameters of the KPO pair of Ref.~\cite{Yamaji2025PRApplied}. (a) $h=0.5$ (photon number of the device) and (b) $h=1$ (coupling and detunings of the device): mean success of linear sweeps against the sweep time, closed network, quantum trajectories at four loss rates $\gamma/(Kh)$ ($0.094$ is the device), and Landau--Zener at the minimum gap (dashed); gray line, the $400$~ns ramp of the device. Diamonds in (b): the 19 deep crossings of Sec.~\ref{sec:loss}, closed network (open) and device loss (filled). (c) Sweeps of $0.35~\mu$s ($T=56$ at $h=0.5$, $T=28$ at $h=1$) stopped and read out: population of $B$ relative to the final success, closed network (lines) and device loss (symbols), on the crossings with $\Lambda<0.9$ at that $T$ (at $h=1$, \#94 with $\Lambda=0.95$ and \#469 with $\Lambda=1.22$ are left out). (d) Gain of the windows before the crossing and at $\ps$ over the linear sweep ($T=110$ at $h=0.5$, open circles and solid lines; $T=56$ at $h=1$, squares and dashed lines); dotted, closed network. Error bars: approximate Monte Carlo standard errors of the trajectory means, combined over the selected crossings as if independent (the crossings share random-number streams); the spread between crossings is not included, and in (c) the final success is held fixed.}
\label{fig:device}
\end{figure*}

At $h=0.5$ the loss leaves the success of the fast sweeps unchanged [Table~\ref{tab:device}, Fig.~\ref{fig:device}(a)]: at $T=20$, $40$ and $56$ the four loss rates give the closed-system value to within the sampling error, two to five times the Landau--Zener estimate at the minimum gap. About $55$ photons are lost per trajectory at $T=56$, but only $3$--$4$ before $\pd-0.5$. The photon number grows after the bifurcation, and the jumps after the crossing leave the two configurations in place (Sec.~\ref{sec:loss}). The stopped sweeps [Fig.~\ref{fig:device}(c)] follow the closed-system population of $B$ within the sampling error at every pump, at both loss rates, and $0.7$ pump units before $\pd$ they hold $89$--$97\%$ of the final population of $B$ at the device loss and $84$--$99\%$ at $\gamma/K=0.005$. At $h=0.5$ the crossing is wide, $\Delta_{\mathrm d}/v=0.9$--$1.7$, so this early settling is less distinct from a Landau--Zener transition than at $h=1$.

At $h=1$ the device loss reduces the success of fast sweeps [Fig.~\ref{fig:device}(b)]. On the 19 deep crossings of Sec.~\ref{sec:loss} it lowers the mean success from $0.437$ to $0.377$ at $T=20$ ($0.25~\mu$s) and from $0.485$ to $0.379$ at $T=28$, close to the ramp of the device, by $14\%$ and $22\%$ (per crossing a median $17\%$ and $21\%$); over all 28 crossings by $17\%$ and $27\%$. The deep crossings still succeed $1.6$ and $1.2$ times more often than the minimum-gap estimate (per-crossing medians $2.0$ and $1.4$); on the shallow ones, whose minimum-gap estimate is already near one half, the success falls below it. The four crossings with the full set of runs lose $7\%$ and $14\%$. The lost success is population that leaves the pair. Within the pair $q=P_B/(P_A+P_B)$ stays at $0.47$--$0.49$, near one half as in a closed fast sweep, while the population outside $A$ and $B$ is $0.20$--$0.23$ against $0.03$--$0.05$ in the closed network; the success of each crossing contracts toward $P_\infty=0.30$ as in Eq.~\eqref{eq:contract}, by $\beta=0.48$ and $0.61$ at $T=20$ and $28$ (against $0.20$ at $T=20$, $\gamma/K=0.03$; Table~\ref{tab:contract}).

The difference from $h=0.5$ is the photon number. A jump leaves less weight outside the pair the larger the amplitudes are (Sec.~\ref{sec:loss}), and at $h=0.5$ the oscillators hold twice as many photons at the same pump: there the $55$ jumps of a $T=56$ trajectory leave $0.00$--$0.16$ of the population outside the pair, at $h=1$ the $21$ jumps of a $T=28$ trajectory leave $0.23$. On the two crossings with $\Lambda\le0.71$ at $T=28$ the stopped sweeps are within $0.03$ of the final population of $B$ at $\pd-1.1$, with and without the device loss. On the other two ($\Lambda=0.95$ and $1.22$) the closed-network population of $B$ still grows past $\pd$, as Sec.~\ref{sec:speed} finds for $\Lambda\gtrsim1$; under the device loss it stops before the crossing on one of them, the dephasing having ended the transfer.

Loss has a larger effect on the longest sweeps. At $h=0.5$ and $T=110$, where $\Lambda\approx1$, the device loss lowers the success from $0.52$ to $0.43$, mostly on one crossing (\#436), where $22\%$ of the population leaves the pair. At $h=1$ it removes the gain of slowing down altogether: on the four crossings with the full set of runs the success stays at $0.33$--$0.35$ from $T=20$ to $110$, while that of the closed network rises from $0.37$ to $0.68$, and on the 19 deep crossings it is $0.38$ at $T=56$ against $0.59$. Loss also reduces the effect of both slow-down windows [Fig.~\ref{fig:device}(d)]. Under the device loss both change the success by $+0.03$ and $+0.04$ at $h=0.5$ and by $0.00$--$0.01$ at $h=1$, while in the closed network the window before the crossing lowers the success by $0.06$--$0.08$ and the window at $\ps$ gains $0.18$--$0.19$. At three times less loss the window before the crossing already lowers the success again ($-0.03$ at both $h$), but the window at $\ps$ gains only $0.02$--$0.03$. At $\gamma/(Kh)=0.01$ the two windows act in opposite directions with $43$--$65\%$ of their closed-system size at $h=0.5$ and $27$--$43\%$ at $h=1$, and at $0.003$ with $72$--$90\%$ and $50$--$92\%$. The fast-sweep statements of Sec.~\ref{sec:speed} can therefore be tested on such a device as it is; the opposite action of the two windows needs $\gamma/(Kh)$ of $0.01$ or below, $10$ to $30$ times less than the present pair.

\section{Discussion}
\label{sec:discussion}

\subsection{Results}

A configuration crossing of a Kerr-cat network is not characterized by its minimum gap alone: it is a \emph{two-gap-scale crossing} defined by the level difference $\varepsilon(p)$ and the exponentially decaying tunnel coupling $\Dc(p)$ between the two configurations. One dimensionless parameter $g=\kappa\Delta_{\mathrm d}/v$, exceeding unity for most crossings at hardware nonlinearities $h=0.5$--$1$, fixes in closed form the displaced minimum gap [Eq.~\eqref{eq:W}], the reduced adiabatic exponent [Eqs.~\eqref{eq:rg} and \eqref{eq:rD}], and the \emph{mixing floor} $\wm(g)$ ahead of the crossing [Eq.~\eqref{eq:wmin}]. The standard Landau--Zener limit ($g\to 0$) is recovered only as $h\to 0$ or at the deepest crossings ($\Sp\ge 4$), independent of network size.

Swept from the vacuum, full-network annealing reduces quantitatively to the two-level problem with these curves (median log failure error $2.5\%$ across $T=20$--$1300$, and $1.0\%$ once started past any near-bifurcation third-level contact). While $\Dmin$ still controls slow sweeps and fixes the optimal slow-down pump $\ps$, intermediate sweeps localize into $A$ before failing to tunnel at $\ps$, whereas faster sweeps preserve the early superposition near $\wm(g)$. The crossing therefore exhibits \emph{two-level nonmonotonic annealing}---dropping success by up to a factor of 40 at $g=0.10$ without involving higher levels---while for $g>1$ (three quarters of deep crossings) fast sweeps sit on a high plateau near $0.4$, succeeding $3.5$ times more often than the minimum-gap estimate.

Both curves emerge directly from the classical Weyl landscape without full diagonalization. At small $h$ the coupling exponent is twice the optimized phase-space instanton action ($1$--$3\%$ accuracy, with sequential two-flip paths $17\%$ below independent flips); at $h=0.5$--$1$ tunneling from the zero-point level cuts the pump decay rate to $\sim 0.6$ of the well-bottom rate, reproduced without fitted parameters by Eq.~\eqref{eq:LL}. For single flips, uniform quantization through the barrier top along the network's least-action path---\emph{path-uniform semiclassical tunneling}---matches exact couplings within $2\%$ and exact sweeps within $3\%$, while its two-saddle extension reproduces all 118 measured single-Kerr-cat splittings within $4\%$ with exact interference zeros. For two flips, where transverse relative motion is soft, a $\le 3$-mode local quantum cluster (or second-order tunneling $\Delta_2$ where intermediates hold levels) captures the coupling, and mean-field branch states supply $\varepsilon(p)$. Combined, they predict 687 exact four-oscillator sweeps to a median log error of $0.058$ ($96\%$ within a factor of two, vs $0.280$ for Landau--Zener), while the classical isolation index $\delta$ and eight-configuration network capture multi-configuration leakage at six and seven oscillators.

Finally, single-photon loss acts through two distinct channels: within-pair dephasing at $0.5$--$0.7$ of the classical rate erodes coherent slow-sweep gains by $\gamma/K\approx 0.01$ while barely perturbing fast $g>1$ sweeps, and pre-crossing jumps leak $\sim 6\%$ of population out of the pair, contracting success below $\tfrac12$. At present superconducting KPO device parameters (Sec.~\ref{sec:device}), slower ramps lose their advantage while fast sweeps retain much of their closed-system success; observing opposing slow-down window signs requires $10$--$30\times$ lower loss. (Tuned SB shares the classical landscape but crosses basins via distinct classical dynamics~\cite{Goto2021SciAdv,Companion}; our analysis specifically targets quantum KPO annealing.)

\subsection{Range of validity}

The results are of two kinds. At $h\lesssim0.35$ the instanton exponent is a controlled semiclassical limit, with $h$ as the small parameter. At $h=0.5$--$1$ there is no small parameter; there the two curves are measured in the exact network, Eqs.~\eqref{eq:W} and \eqref{eq:wmin} are exact for the form~\eqref{eq:expo} and Eq.~\eqref{eq:rg} is its adiabatic exponent to within $1.6\%$ for $g\le3.7$, and that form, the product state, the hybrid coupling and Eqs.~\eqref{eq:LL} and \eqref{eq:uni} are approximations validated against the measured curves and against the exact annealing. The value $\wm(g)$ is the smallest weight of the final configuration in the ground state ahead of the crossing and describes the network where the exponential form does, within about $1/\kappa$ to $1.5$ pump units below the crossing. As an estimate of the lowest success of a crossing it holds for $g\gtrsim0.3$ (at $g=0.1$ interference lowers the minimum to about half of $\wm$, Sec.~\ref{sec:regimes}) and for sweeps that stay in the two lowest levels while the oscillators bifurcate: at $T\le40$ up to $0.15$ of the population is outside them and the success can end under $\wm(g)$, and for $T\to0$ it tends to $2^{-(n-1)}$. Near the bifurcation the upper level of the pair can pass the third level (23 of 54 four-oscillator crossings with $\Sp\ge1$), and the configuration basis turns abruptly there; with the start placed past the contact where there is one, the two-level problem reproduces all 566 informative linear sweeps of the deep crossings within a factor of two, with a median error of $0.010$.

The gap tests at small $h$ use four oscillators, the absolute law is calibrated for $\dH\le2$ on one instance generator, and three-flip prefactors are not calibrated. The hardware-regime prediction is tested on four oscillators (dynamics, $T=20$--$1300$), six (spectra, and dynamics at $h=1$) and seven (dynamics at $h=1$). The refinements of Sec.~\ref{sec:network} reduce its error on shallow and on non-isolated crossings (Table~\ref{tab:net}). The one systematic deviation left is the two-flip coupling: at $n=4$ a second tunneling path, which the hybrid model omits, adds to it, and at $n\ge6$ it is too large, which quantizing further spectators reduces but does not yet remove.

Equation~\eqref{eq:LL} gives the decay rate of the coupling at crossings with $\Sp\ge1$, and its value at the crossing within $e^{0.3}$--$e^{0.5}$ for single flips. Equation~\eqref{eq:uni} covers single flips of any depth at every pump at which both configurations are minima of $V$; it does not extend to two flips (Sec.~\ref{sec:path}), for which Eq.~\eqref{eq:second} and the hybrid coupling give $7\%$ and $8\%$ in the two-level problem, against $9$--$10\%$ for Eq.~\eqref{eq:LL}. Equation~\eqref{eq:second} is defined at 58 of the 74 pumps of the deep two-flip crossings, loses accuracy as $h$ decreases, and was not used in the prediction. In the prediction of Sec.~\ref{sec:prediction}, $\Delta_{\mathrm u}$ replaces the hybrid coupling of single flips without loss of accuracy ($6.2\%$ against $6.9\%$) and $\Delta_{\mathrm{path}}$ improves it ($5.1\%$); of the predictions of Sec.~\ref{sec:prediction}, the ladder of Table~\ref{tab:two}, the runs of Table~\ref{tab:anneal} and the window schedule of Ref.~\cite{Paper2} were repeated with $\Delta_{\mathrm{path}}$, the windows at $\ps_{\mathrm{pred}}$ and the seven-oscillator and network predictions were not. Equation~\eqref{eq:ring} is tested on one oscillator at $h=1$. The loss model is tested at four oscillators and $h=1$ (28 crossings, 19 with $\Sp\ge1$) up to $\gamma/K=0.01$. The leakage out of the pair is taken from the trajectories; the two-level loss model does not contain it. The softness criterion uses a Fock-coordinate grid. The model is the static rotating-frame Hamiltonian; Floquet effects such as chaos-assisted tunneling~\cite{Martinez2026PRL} are outside its scope.

\subsection{Outlook}

Branch and action calculations remain inexpensive far beyond exact diagonalization (Appendix~\ref{app:census}): over $n=6$--$12$ the median action varies little, while the fractions of crossings and of multi-oscillator flips grow. Applied to this census, the product-state and hybrid calculations could give the distribution of $g$ in larger networks. Since the median depth stays near $\Sp\approx1$ while the tail of deep crossings grows, both the plateau of $g\gtrsim1$ and the valley of $g<1$ should occur there. Two further steps are to extend the loss model to the configuration network of Sec.~\ref{sec:network}, which would contain the leakage, and to design full schedules from the predicted pair of curves beyond a single window.

\begin{acknowledgments}
This study was financed in part by the S\~ao Paulo Research Foundation (FAPESP), Brazil, under Grants No.~2025/25586-5 (postdoctoral fellowship to Y.C.) and No.~2021/02120-0. The computations were performed on servers with eight NVIDIA RTX PRO 6000 and two NVIDIA GH200 GPUs.
\end{acknowledgments}

\section*{Data and code availability}
The data points of Fig.~2 of Ref.~\cite{Venkatraman2024} used in Figs.~\ref{fig:kcat} and \ref{fig:ring}, read from the vector graphics of the published figure, are included with the code. Instance sets, per-instance results, and the code for all computations and figures are available on GitHub at \url{https://github.com/yaochengchen/kpo-configuration-crossings}.

\appendix

\section{Numerical instanton}
\label{app:numerics}

\emph{Local action.} For a segment with midpoint $\bm m$ and direction $\bm d$, Eq.~\eqref{eq:sigma} is solved in four stages $s=1/4,\dots,1$ of the quartic term, $G_s=\bm\eta\cdot M\bm\eta-s\frac K2\sum\eta_i^4$, starting from the exact quadratic solution $\bm\eta_0=\tfrac\mu2M^{-1}\bm d$, $\mu=2\sqrt{(V-E)/\bm d\cdot M^{-1}\bm d}$, with Newton iterations on the Lagrange conditions. A segment is flagged if the continuation stops before $s=1$ (the value of the last converged stage is then used, which underestimates $\sigma$) or if the ray from $\bm\eta=0$ is not monotone. Gradients with respect to $\bm m$ and $\bm d$ follow from the envelope theorem.

\emph{Path optimization.} Interior points are optimized with L-BFGS (gradient tolerance $10^{-11}$), with reparametrization to equal Euclidean arc length between at most ten rounds, at $N=24$, $48$, $96$; the reported value is the Richardson estimate $S_{96}+(S_{96}-S_{48})/3$. The largest Richardson step among accepted actions at $\pc$ is $0.034$ (\#357); all others are below $3\times10^{-3}$, with median $6\times10^{-5}$.

\emph{Starting paths.} Multi-oscillator flips have several local minima of the action: with three starting paths per channel, nine instances, all with $\dH\ge2$, gave different minima (spread up to $2.0$). All such instances and all deep ones (28) were therefore optimized from 12--26 starts per channel, and only unflagged paths were accepted. For the actions at the measured $\ps$ and at $\pzp$ the same procedure was used with $N=32\to64$. The starts are straight, bent and random smooth paths and sequential paths that flip a subset of the oscillators first; every accepted value was reproduced by at least two independent starts to $10^{-3}$.

\emph{Gap data.} The gaps are computed with the LOBPCG solver of Ref.~\cite{Companion}, with a zoom on the minimum. Cutoffs were tested by repeating the most demanding computations of each set at a larger cutoff (relative gap changes $10^{-8}$ to $4\times10^{-4}$; at $n=6$, $|\Delta\ln\Dmin|\le5\times10^{-3}$, with cutoffs $16$, $18$, $23$ at $h=1$, $0.7$, $0.5$ for G6A and $23$, $20$, $18$ at $h=0.5$, $0.6$, $0.7$ for G6B). The deepest crossings need larger cutoffs. Fourteen law points (\#486 at $h=1$, $0.7$, $0.5$; \#267 and \#643 at $h=0.7$, $0.5$; \#589 at $h=0.5$; \#6 and \#94 at $h=0.35$, $0.25$, $0.18$) were recomputed with a separate block-LOBPCG solver in 80-bit floating point, at the original cutoff and at cutoffs larger by 8 to 24: the minimum is located in double precision, and the gap at it is evaluated both directly and from the two-level expression with the matrix elements of $\partial H/\partial p$ between the two lowest states, which agree to $3\times10^{-5}$. At the original cutoffs the stored gaps are reproduced to $2\times10^{-5}$--$5\times10^{-3}$. G-Ia \#381 RAND ($\ps=5.95$) and G4B \#1910 ($\ps=6.41$), both at $h=0.35$, are not converged at $c=40$, which is only $2.6$--$2.9$ times the photon number $\alpha^2\approx(\ps-1)/h$ per mode; deep gaps need $c/\alpha^2\gtrsim3.5$. At $c=56$, $\ln\Dmin=-17.05$ for \#381 RAND ($-17.04$ at $c=48$) and $-19.32$ for \#1910, where the last two cutoffs differ by $0.76$ (Aitken extrapolation $-19.4$). The 39 $\dH=2$ gaps used in Sec.~\ref{sec:hybrid} were recomputed with an independent sparse-matrix code (Appendix~\ref{app:hybrid}).

\section{Tests of the numerical instanton}
\label{app:selftest}

\begin{table*}[tp]
\caption{Test of the exponent on the G-D instances with $\Sp\ge2$ ($n=4$, Weyl family). $\dH$, $\xc$, $\pc$: classical crossing; $\Sp=2\SE(\pc)$; measured $\ln\Dmin$; $b_i$: within-instance slope of $\ln\Dmin$ on $-2\SE(\ps)/h$. Empty: not computed (expected below the resolution of the solver).}
\label{tab:gd}
\begin{ruledtabular}
\begin{tabular}{rcccccccc}
\# & $\dH$ & $\xc$ & $\pc$ & $\Sp$ & $h=0.35$ & $h=0.25$ & $h=0.18$ & $b_i$\\
\hline
756 & 1 & 2.002 & 2.468 & 2.00 & $-4.13$ & $-6.21$ & $-9.17$ & 0.969\\
378 & 1 & 1.944 & 2.212 & 2.46 & $-5.35$ & $-7.96$ & $-11.62$ & 0.971\\
938 & 2 & 1.090 & 1.212 & 3.39 & $-6.85$ & $-10.51$ & $-15.65$ & 1.015\\
771 & 1 & 3.164 & 3.600 & 4.00 & $-9.00$ & $-13.40$ & $-19.45$ & 0.976\\
381 & 1 & 3.640 & 4.122 & 4.72 & $-10.90$ & $-16.13$ & & 0.976\\
492 & 1 & 3.801 & 4.229 & 5.17 & $-11.99$ & $-17.73$ & & 0.977\\
357 & 2 & 2.302 & 2.854 & 5.75 & $-12.13$ & $-18.65$ & & 1.006\\
\hline
\multicolumn{8}{l}{pooled fixed-effects slope $b$ (95\% CI, instance bootstrap)} & 0.986 [0.974, 1.002]\\
\end{tabular}
\end{ruledtabular}
\end{table*}

\begin{table}[htbp]
\caption{Ablation of the action on the 30 points at $h\le0.35$ of the eleven instances with $\Sp\ge2$: pooled within-instance slope $b$ (theory $1$) and rms residual of $\ln\Dmin$.}
\label{tab:ablation}
\begin{ruledtabular}
\begin{tabular}{lcc}
action & $b$ & rms\\
\hline
instanton, $2\SE(\ps)/h$ & 0.989 & 0.067\\
\quad + WKB prefactor $\ln\omega+\tfrac12\ln Y$ & 1.005 & 0.044\\
instanton at $\pzp$ (fully classical) & 0.971 & 0.044\\
instanton at $\pc$, $2\SE(\pc)/h$ & 0.970 & 0.047\\
Jacobi (Kerr term dropped) & 1.022 & 0.079\\
straight path & 0.919 & 0.298\\
independent cats, same amplitude & 0.901 & 0.390\\
$\dH\xc/h$ (Ref.~\cite{Companion}) & 1.232 & 0.415\\
\end{tabular}
\end{ruledtabular}
\end{table}

(i) For a single resonant mode the numerical action equals $p/K$ to $10^{-12}$; for a detuned single mode the Richardson estimate agrees with the one-dimensional quadrature to $10^{-6}$. (ii) For two uncoupled modes the action equals the sum of the single-mode actions to $10^{-6}$. (iii) Exact lowest even/odd splittings of a single Weyl-family KPO (cutoff $153$, $4$--$14$ photons) give a fitted exponent $1.529$ against $2\SE=1.546$ (ratio $0.989$; $1.027$ if a $\ln h$ prefactor term is included). (iv) For two coupled KPOs (cutoff $42$, $2\SE/h=6.8$--$21.7$) the fitted exponent is $1.764$ against $2\SE=1.895$ (ratio $0.931$; $1.100$ with a $\ln h$ term). (v) Analytic gradients agree with finite differences to $2\times10^{-9}$. (vi) The zero-point energy of a single mode equals $\sqrt{p(p-\Delta)}$.

\section{Hybrid model: numerics and variants}
\label{app:hybrid}

\begin{table}[htbp]
\caption{Three-oscillator flips at $n=6$, $h=0.5$ (G6B). $\Sp=2\SE(\pc)$; measured $\ln\Dmin$; $\ell_{\mathrm{law}}$: error of Eq.~\eqref{eq:abslaw} with the $\dH=2$ coefficients; $|Q|$: size of the hybrid quantum subsystem; $\ell_{\mathrm{hyb}}$: hybrid error at the measured crossing where it could be evaluated. Comparison group ($\dH\le2$, same $n$ and $h$): median $\ell_{\mathrm{law}}=-0.77$.}
\label{tab:dh3}
\begin{ruledtabular}
\begin{tabular}{rccccc}
\# & $\Sp$ & $\ln\Dmin$ & $\ell_{\mathrm{law}}$ & $|Q|$ & $\ell_{\mathrm{hyb}}$\\
\hline
1307 & 1.04 & $-1.84$ & $+0.13$ & 6 & --\\
537 & 1.49 & $-2.40$ & $+0.33$ & 6 & --\\
2505 & 2.96 & $-4.43$ & $-0.48$ & 5 & $-0.66$\\
223 & 2.98 & $-5.27$ & $+0.16$ & 4 & $+0.55$\\
2752 & 3.43 & $-4.99$ & $+0.11$ & 6 & --\\
2093 & 4.63 & $-5.82$ & $+2.12$ & 4 & $+0.38$\\
2624 & 6.57 & $-8.29$ & $+2.15$ & 5 & --\\
\end{tabular}
\end{ruledtabular}
\end{table}

\emph{Discretization.} Each quantum mode has the Fock cutoff $c=\min\{\max[\lceil2.4(p+1)/h\rceil,30],c_{\max}\}$ with $c_{\max}=220$ for one mode and $50$ for two and three modes; repeating each point at $c+8$ changes the gap by at most $7\times10^{-3}$ (median $10^{-9}$) for one and two modes and by at most $10^{-4}$ for three modes. The Hamiltonian~\eqref{eq:Hhyb} is diagonalized densely in the Fock basis, with $U(\hat{\bm x}_Q)$ applied in the $\hat{\bm x}_Q$ eigenbasis. For the spectator analysis each mode is represented in its $\hat x$ eigenbasis, where $U$ is diagonal, and the lowest eight states are found with a Lanczos solver; the hopping term is applied as $\hat a_k^\dagger\hat a_l+\hat a_l^\dagger\hat a_k=\tfrac12[(\hat a_k+\hat a_k^\dagger)(\hat a_l+\hat a_l^\dagger)-(\hat a_k-\hat a_k^\dagger)(\hat a_l-\hat a_l^\dagger)]$. With $Q=F$ this solver reproduces the dense results on \#29 and \#938 to $2\times10^{-4}$ or better.

\emph{Spectator relaxation.} The minimum in Eq.~\eqref{eq:U} is computed for all grid points at once with bounded L-BFGS, the spectator signs being constrained to the closed orthant of $A$. A Newton iteration from the straight path between $\bm x_A$ and $\bm x_B$ gives identical gaps wherever no spectator is soft. A spectator is soft if its constrained minimum is at zero on at least one grid point. On \#528 the second spectator is also at zero on 1 and 10 grid points at $h=0.25$ and $0.18$ (against 91 and 105 for the first); Table~\ref{tab:hybrid} lists the spectator with the most such points. Minimizing over all sign patterns instead lets the spectators flip to the globally reversed configuration $-A$; since $V(-\bm x)=V(\bm x)$ this restores the $\mathbb Z_2$ symmetry and destroys the $A$--$B$ resonance, so that variant is not used.

\emph{Resonance.} The two lowest states are computed on a ladder of tilts $\lambda$ ($10^{-6}$ to $5$, both signs) in the subspace of the eight lowest states at $\lambda=0$. Among the tilts at which the ground state is localized ($|\langle X\rangle_0|\ge0.4X_A$, with $X_A$ the classical value of $X$ at $\bm x_A$), the nearest pair with opposite signs brackets the resonance; bisection on $\langle X\rangle_0$ through the midpoint of the bracket gives the tilt of minimum gap. The full problem is then re-solved at that tilt and the search repeated until the tilt and the gap converge. The localization condition matters: without it the two lowest states can pair $B$ with an intermediate state, which on \#357 at $h=0.35$ changes $\ell$ from $-6.0$ to $-9.7$.

\emph{Participation along the instanton.} For each spectator $j$ we computed $\rho_j=1-\min_s[\mathrm{sgn}(x_j^A)x_j(s)]/\min(|x_j^A|,|x_j^B|)$ along the instanton at $\ps$. On all 145 hybrid points $\rho_j\le0.06$, and on the $\dH=2$ points the spectator coordinates account for at most 9\% of the path length.

\emph{Exact closure.} The gaps used for the $\dH=2$ instances were recomputed in the even-parity sector of the full four-mode Hamiltonian~\eqref{eq:H} with sparse matrices on a CPU, at the measured $\ps$, with cutoffs $40$, $42$, $53$ at $h=0.35$, $0.25$, $0.18$ and $30$ at $h\ge0.5$, and again at $c+8$ where the sector dimension was below $4.5\times10^6$. All 39 agree with the GPU values to better than $10^{-3}$ in $\ln\Dmin$, at both cutoffs.

\section{Product-state locator, gap-curve prediction, and annealing}
\label{app:locator}

\begin{table}[htbp]
\caption{Failure probability of the exact annealing at $T=50$ and $100$ against the two-level models, linear schedules, crossings with $\Sp\ge1$ and $0.01\le P_{\mathrm{fail}}\le0.99$: number of points and median $|\ln(P_{\mathrm{pred}}/P_{\mathrm{fail}})|$ for the prediction from the landscape with the hybrid coupling for all crossings (hybrid) and with $\Delta_{\mathrm{path}}$ for the single flips (path), the hybrid input with a constant coupling (the predicted minimum gap), and the Landau--Zener model with the exact minimum gap.}
\label{tab:anneal}
\begin{ruledtabular}
\begin{tabular}{llccccc}
$h$ & $T$ & pts & hybrid & path & const. & LZ, $\Dmin$\\
\hline
1 & 50 & 23 & $0.076$ & $0.092$ & $0.292$ & $0.372$\\
1 & 100 & 23 & $0.082$ & $0.082$ & $0.328$ & $0.342$\\
0.7 & 50 & 23 & $0.065$ & $0.065$ & $0.273$ & $0.270$\\
0.7 & 100 & 22 & $0.039$ & $0.035$ & $0.434$ & $0.201$\\
0.5 & 50 & 23 & $0.121$ & $0.104$ & $0.265$ & $0.300$\\
0.5 & 100 & 22 & $0.049$ & $0.036$ & $0.294$ & $0.231$\\
all & & 136 & $0.065$ & $0.066$ & $0.295$ & $0.294$\\
\end{tabular}
\end{ruledtabular}
\end{table}

\emph{Branch states.} For a branch with classical minimum $\bm x(p)$ the product state $\bigotimes_i|\phi_i\rangle$ is found by self-consistent iteration. Each $|\phi_i\rangle$ is an eigenstate of $h_i-\xi_0b_i(\hat a_i+\hat a_i^\dagger)$, with $h_i=\tilde\Delta_i\hat n_i+\tfrac{Kh}2\hat a_i^{\dagger2}\hat a_i^2-\tfrac p2(\hat a_i^2+\hat a_i^{\dagger2})$ and $b_i=\sum_jJ_{ij}\langle\hat a_j\rangle$, chosen at every iteration as the eigenstate with the largest overlap with the previous $|\phi_i\rangle$, starting from the coherent state $|x_i/\sqrt h\rangle$; the mean fields are damped by $0.6$ and converged to $10^{-10}$. A branch whose state changes the sign of some $\langle\hat a_i\rangle$ is rejected. Fock cutoffs are $\bar n+8\sqrt{\bar n+1}+12$ with $\bar n=\max_ix_i^2/h$, checked by recomputation with 12 more levels. The energy is $E^{\mathrm G}=\sum_i\langle h_i\rangle-\xi_0\sum_{i\ne j}J_{ij}\langle\hat a_i\rangle\langle\hat a_j\rangle$; the harmonic inter-mode correction is $Z^{\mathrm c}=Z_{\mathrm{full}}-Z_{\mathrm{diag}}$ with $Z_{\mathrm{full}}$ the zero point of Sec.~\ref{sec:theory} and $Z_{\mathrm{diag}}$ the same with the off-diagonal part of $J$ removed; it changes the root by less than $0.01$ on the points of Sec.~\ref{sec:locator}. For $J=0$ the construction returns the exact single-mode doublet; for $h\to0$ its energy approaches $E/h+\mathrm{const}+Z_{\mathrm{diag}}$ with a deviation proportional to $h$ ($-0.12$, $-0.06$, $-0.04$ at $h=0.1$, $0.05$, $0.03$).

\emph{Gap curve.} $\varepsilon(p)$ is evaluated on the grid $p\in[\pzp-2.5,\pzp+3.5]$ with step $0.05$; the few grid points where a branch state is rejected are interpolated. The hybrid coupling $\Delta_{\mathrm t}(p)$ is the resonance gap of Sec.~\ref{sec:hybrid} at $p\in[p_{\mathrm{ref}}-1,p_{\mathrm{ref}}+2.5]$ in steps of $0.25$, with $p_{\mathrm{ref}}$ the root of $\varepsilon$ or, without a root, $\pzp$; the quantum subsystem is the one selected at $\pzp$, and $\ln\Delta_{\mathrm t}$ is interpolated linearly and extrapolated with the end slopes. The minimum of Eq.~\eqref{eq:zero} on the dense grid gives $\ps_{\mathrm{pred}}$ and $\Dmin^{\mathrm{pred}}$; $v_{\mathrm{pred}}=\partial_p\varepsilon$ at $\ps_{\mathrm{pred}}$.

\emph{Two-level annealing.} The Schr\"odinger equation of $H(t)=\tfrac12[\varepsilon(p(t))\sigma_z+\Delta_{\mathrm t}(p(t))\sigma_x]$ is integrated (DOP853, relative tolerance $10^{-8}$) along the pump schedule, linear $p=7t/T$ or a window schedule, from the instantaneous ground state at $p_{\mathrm{ref}}-2.5$ to $p=7$; $\varepsilon$ and $\ln\Delta_{\mathrm t}$ are interpolated from the grids above. The success probability is the final population of the diabatic state $B$, which is what the configuration read-out of the exact simulation measures. The constant-coupling baselines use $\varepsilon=v(p-\ps)$ and $\Delta=\Dmin$ with either the predicted or the exact values, integrated and read out in the same way. For a constant coupling the integration reproduces the Landau--Zener formula to $0.5\%$ over a window of $\pm5$, and for an exponentially decaying coupling in the fast-sweep limit it reproduces $\pi\Delta_{\mathrm d}^2/(2v\dot p)$ to $7\%$.

\emph{Exact annealing.} The closed network is propagated from the vacuum with the even-parity code of Ref.~\cite{Companion} (sparse Hamiltonian, short-iterative Lanczos with a fourth-order commutator-free Magnus step, tolerance $10^{-8}$), in the Weyl family with Fock cutoffs $20$, $25$ and $31$ at $h=1$, $0.7$ and $0.5$ (final photon number plus a four-sigma tail); the population of the highest Fock level stays below $4\times10^{-5}$ in every run. The success probability is that of the Ising ground pattern in the $\Theta$ read-out of Ref.~\cite{Goto2016SciRep}.

\section{Diabatization of the exact network and stopped propagation}
\label{app:gmh}

\emph{Eigenstates.} The two lowest even-parity states are computed at every grid pump by restarted block Lanczos with three vectors, with the matrix-free even-parity code and the Fock cutoffs of the annealing runs ($20$, $25$, $31$ at $h=1$, $0.7$, $0.5$ for $n=4$; $20$ for $n=6$), with Krylov dimensions $24$ ($n=4$) and $16$ ($n=6$) and residual tolerances $10^{-9}$ and $10^{-7}$; each pump starts from the converged block of the previous one. On a test crossing the gap at $\ps$ agrees with the gap solver of Sec.~\ref{sec:data} to $7\times10^{-7}$ and with an independent sparse diagonalization at the same cutoff to $6\times10^{-12}$. The grids run from $\pd-2.5$ to $\ps+2$ in steps of $0.05$ ($n=4$) and from $\pd-2$ to $\ps+1$ in steps of $0.1$ ($n=6$), with $\pd$ and $\ps$ from the fit~\eqref{eq:expo}.

\emph{Configurations.} The configuration $B$ is the sign pattern with the largest $\Theta$ weight~\cite{Goto2016SciRep} in the ground state above $\ps$, and $A$ the most probable pattern of another class below the crossing; the class of a pattern includes its global reversal. Below the crossing the ground state is often a strong superposition, so the most probable pattern there can be $B$ itself, which is why $A$ is taken as the most probable pattern other than $B$. $F$ is the set of oscillators whose signs differ, chosen as the smaller of the two complementary sets.

\emph{Diabatization.} The operator~\eqref{eq:C} is applied to $|E_0\rangle$ and $|E_1\rangle$ in the full product basis (one $\hat x$ per axis), its $2\times2$ matrix in their span is diagonalized, and Eq.~\eqref{eq:gmh} is evaluated with $\hat H=\mathrm{diag}(E_0,E_1)$ in that span. A pump is used where the two eigenvalues of the projected $\hat C$ have opposite signs; on the complete crossings this holds at every grid pump. $\pd$ is the interpolated root of $\varepsilon$ on these pumps, and decay rates are finite differences of $\ln\Dc$.

\emph{Instanton along the crossing.} $\SE(p)$ is computed as in Appendix~\ref{app:numerics} at $\pd-1.5,\dots,\pd+1.5$, and the within-crossing slope of Table~\ref{tab:measured} is the least-squares slope of $\ln\Dc$ on $-2\SE/h$ over these pumps.

\emph{Stopped propagation.} For the population along the sweep, the exact propagation of Appendix~\ref{app:locator} is stopped at the grid pumps; each segment uses the tolerance of the full run scaled by its share of $T$. At each stop we record the populations of $|E_0\rangle$, $|E_1\rangle$, $|A\rangle$ and $|B\rangle$. The final success of these runs agrees with that of the uninterrupted runs to a median $10^{-9}$ (largest $4\times10^{-8}$). The runs from configuration $A$ start in $|A\rangle$ at the grid pump nearest to $\pd-2$ and follow the same schedule from there; the two-level problem is started in the same state. Window schedules have the form of Ref.~\cite{Paper2} with half-width $0.75$ and half of $T$ in the window; the window before the crossing is centered at $\pd-1.75$, or higher where the grid starts later.

\emph{Semiclassical coupling.} For Eq.~\eqref{eq:LL} the end points are the branch minima at each of the five pumps $\pd+(-1.5,\dots,1.5)$, and for each $Z_2$ channel the action at $E_0$ is minimized from the same multiple starts as the well-bottom action (line, inward bend, sequential corners, two random bends; $N=24$ and $48$ segments, Richardson extrapolation). The frequencies are the square roots of the eigenvalues of $M\,\tfrac12\nabla^2V$ at the minimum; the tunneling mode is the eigenvector with the largest overlap with $x_B-x_A$. For the transverse variant, $Z_\perp$ at each segment midpoint is half the sum of the frequencies of $Q^{\mathsf T}MQ\,Q^{\mathsf T}\tfrac12\nabla^2VQ$, $Q$ an orthonormal basis of the plane orthogonal to the segment, and the action of the fixed path is evaluated with $V+hZ_\perp$; 1\% of the segments have an incomplete continuation of the quartic term. The single-oscillator calibration uses the exact splitting of the even and odd ground states in a Fock space of $\max(120,6(p+1)/h)$ levels.

\emph{Uniform coupling of single flips.} For Eqs.~\eqref{eq:std} and \eqref{eq:uni} the coordinate of the flipped oscillator is discretized on 1201 points of $[-L,L]$, $L=\max(|x_{A,k}|,|x_{B,k}|)+1.5$; the spectators are relaxed at each of them with the routine of the hybrid model (Appendix~\ref{app:hybrid}), and $W$ is the cubic spline through these values. The phase integrals~\eqref{eq:phases} are computed with 96 Gauss--Legendre nodes after the substitution $x=\bar x+\tfrac12\ell\sin t$ on each interval of length $\ell$ around $\bar x$, which removes the square-root end points, and the frequencies $\omega_{A,B}$ from a centered difference of $\alpha$ in $E$. The roots of Eq.~\eqref{eq:uni} are bracketed in $E$ and refined with Brent's method, and the spacing $E_1-E_0$ is minimized over the tilt $f$ starting from the tilt at which the Bohr--Sommerfeld levels of the two wells coincide. Above the barrier top $\theta$ is continued with the parabolic expression given below Eq.~\eqref{eq:uni}; the sign of $\varphi$ is the one for the phases~\eqref{eq:phases}, and with the opposite sign the splitting of one oscillator is off by up to $e^{0.5}$ near the top. Of the 1582 pumps, 87 have no minimum of $V$ for one of the two configurations. At 1424 the tilted potential has two wells and Eq.~\eqref{eq:uni} is solved as written; at 24 the barrier integral exceeds $\theta=8$ and Eq.~\eqref{eq:std} is used, the two differing by $2\%$ there; at 47 the tilted potential has a single well, and the two levels are its Bohr--Sommerfeld levels $\alpha=\pi/2$ and $3\pi/2$. The pump $p_b$ is the lowest grid pump at which the resonant Bohr--Sommerfeld level of the two wells lies below $V_b$. In the comparisons with the measured coupling only pumps above the start of Sec.~\ref{sec:boundary} are used on crossings with a contact. In the dynamics $\ln\Delta_{\mathrm u}$ is interpolated linearly between the pumps and extrapolated linearly below the lowest one (eight crossings), and the integration is that of the two-level problem with the measured curves, described below. The exact splitting of one oscillator in Fig.~\ref{fig:uni}(a) uses $\max(200,10(p+1)/h)$ Fock levels.

\emph{Two saddles.} For Eq.~\eqref{eq:ring} the integrals over $x>0$ are split at the complex turning point $x_t$, $x_t^2=-[(\Delta_1+p)^2+2KE]/(4Kp)$, and at the turning points of $V$, and computed with 200 Gauss--Legendre nodes after the sine substitution. The lowest root of each parity is bracketed on 900 energies between the well bottom and the maximum at the origin and refined with Brent's method. Equation~\eqref{eq:ring} is obtained as follows. Let $u$ be the amplitude on the outer arc of the right lobe where it leaves the upper saddle, and $v$ the amplitude on its inner arc where it arrives there; let $a_o$ and $a_i$ be the phases of the two arcs between the saddles, including $-\pi/2$ and $+\pi/2$ for their turning points on the $x$ axis, and $\beta=\frac2h\int\mathrm{Re}\,y\,dx$ the phase across a saddle. With the reflection and transmission amplitudes $r$ and $t$ of a saddle and the parity $s=\pm1$, $u=rv+s\,t\,e^{i(a_o+\beta)}u$ and $v=e^{ia_i}[r\,e^{ia_o}u+s\,t\,e^{-i\beta}v]$, so that $(1-s\,t\,e^{i(a_o+\beta)})(1-s\,t\,e^{i(a_i-\beta)})=r^2e^{i(a_o+a_i)}$. With $r=-ie^{-i\varphi}/\sqrt{1+\chi^2}$, $t=\chi e^{-i\varphi}/\sqrt{1+\chi^2}$, $a_o+a_i=2\alpha_-$ and $a_o-a_i+2\beta=2\alpha_+-\pi$ this is Eq.~\eqref{eq:ring}. It is the condition of Refs.~\cite{Miller1968,Child1974} for a rotor with a twofold barrier, with $\alpha_+$ in place of the phase of the boundary condition and with the factor $\sqrt{\pi/e}$ in $\chi$. With $\varphi/2$ in place of $\varphi$ and without that factor the two changes compensate at most of the measured points (median $-0.1\%$), but the deviation reaches $18\%$ at the smallest drives. For $\Delta_1+p>0$ the only saddle is at the origin, but below $E=-(\Delta_1+p)^2/2K$ the momentum is still complex around $x=0$; Eq.~\eqref{eq:ring}, with the evanescent part of the path included in $\theta$, was used there for the 15 detunings $\Delta_e<2K_e$ of the scan at $\epsilon_2=2K_e$. The exact levels use up to 1500 Fock levels.

\emph{Path Hamiltonian.} The path of Eq.~\eqref{eq:path} is the least-action path at an energy just below the lower of the two minima, so that it runs through both. It is found from four starts with 24 segments (the straight line, a bent one and, for two flips, the two orders of flipping one oscillator after the other), and the best one is refined with 48 segments. Beyond each minimum the path is continued by $1.5$ along its end tangent. The coordinate is rescaled by $dq/ds=(K/k_4)^{1/4}$, which makes the quartic coefficient equal to $K$; $V$ and the mass are cubic splines on 1201 points, and the quantization is that of $H_1$. $Z_\perp$ is computed from the projections of $\tfrac12\partial^2V$ and $M$ on the complement of $\bm t$, with modes of negative curvature counted as zero; beyond the minima it keeps the value of the minimum, and the coupling with $V+hZ_\perp$ is used only where the path is less than $2\%$ longer than the straight line. The measured coupling is interpolated in $\ln\Dc$ on the measured grid. For the two oscillators the exact levels use up to 64 Fock levels per mode; of the 105 parameter points, 72 have a splitting above $10^{-10}$ with the next level at least five splittings away. The paths on which the oscillators flip together or one after the other are the starts named above, compared at 24 segments.

\emph{Path coupling on all pumps; second order.} For Table~\ref{tab:unidyn} and Sec.~\ref{sec:anneal}, $\Delta_{\mathrm{path}}$ is computed at the pumps of $\Delta_{\mathrm u}$ and at those of the hybrid coupling, $p_{\mathrm{ref}}-1$ to $p_{\mathrm{ref}}+2.5$ in steps of $0.25$ (2951 pumps in all), and enters the two-level problems as $\Delta_{\mathrm u}$ does. For Eq.~\eqref{eq:second} the intermediate $C_k$ is the minimum of $V$ with the signs of $A$ and oscillator $k$ flipped, followed down from $p=7$. The path Hamiltonians of $A$--$C_k$ and $B$--$C_k$ are built as above; the level of each well is the root of $\alpha=\pi/2$ at zero tilt, and an intermediate enters only if these roots lie below the barrier top in both. The spacing is minimized over the tilt on the two eigenvectors with the largest weight on $A$ and $B$. The pumps are $\pd+(-1.5,-0.75,0,0.75,1.5)$; for the two-level problem $\ln\Delta_2$ is interpolated between those inside the measured curve at which it is defined and extrapolated linearly, as Eq.~\eqref{eq:LL} for two flips, on crossings with at least three such pumps (all 15 deep four-oscillator ones). With $d_k$ from the levels of the path Hamiltonians instead of $V/h+Z$, the median distance from the measured coupling of the deep four-oscillator crossings is $0.22$ on the same 58 pumps (median deviation $-0.11$) and that from the exact splitting of the two oscillators $0.22$; with the resonance couplings and $V/h+Z$ it is $0.25$ in the networks (median $+0.18$, 70 pumps).

\emph{Uniform coupling in the prediction; further sweeps.} For the prediction of Sec.~\ref{sec:anneal}, $\Delta_{\mathrm u}$ is computed at the pumps of the hybrid coupling, $p_{\mathrm{ref}}-1$ to $p_{\mathrm{ref}}+2.5$ in steps of $0.25$, and interpolated as that coupling (Appendix~\ref{app:locator}); the integration reproduces the stored predictions of Table~\ref{tab:two} to $3\times10^{-6}$ in the failure probability. The six-oscillator single flips use the exact sweeps of Sec.~\ref{sec:tls} with $T\le640$ and start at the lower end of the measured curves, since the contact of Sec.~\ref{sec:boundary} was not analyzed at six oscillators. The two-flip crossings use the couplings of Table~\ref{tab:ll} at their five pumps and the hybrid coupling on the pumps of the prediction, with the start of Sec.~\ref{sec:boundary}.

\emph{Dykhne exponent.} $r_{\mathrm D}(g)$ of Eq.~\eqref{eq:rD} is computed by quadrature along the straight line from $\mathrm{Re}\,W(ig)$ to $W(ig)$, with $W$ the principal branch. As a check, the canonical problem below was integrated for each $g$ at several $\Lambda$ in the adiabatic regime; the exponent of its failure agrees with $r_{\mathrm D}$ to $0.3\%$, with a prefactor of $0.98$--$1.00$.

\emph{Canonical function.} $F(\Lambda,g)$ is the population of $B$ at the end of the canonical problem $i\,dc/dy=\tfrac12[(\Lambda/g^2)\,y\,\sigma_z+(\Lambda/g)\,e^{-y}\sigma_x]c$ in the variable $y=\kappa(p-\pd)$. The adiabaticity ratio $|d\theta/dy|$ divided by the gap vanishes at $y=-1$, where the mixing angle is stationary, and has a maximum below it; the integration starts in the ground state on the far side of that maximum, where the ratio has fallen below $10^{-3}$ (or where the coupling reaches $2\times10^4$), and ends where the coupling is below $10^{-4}$ of the level difference. For $\tfrac\pi2\Lambda\,r(g)>30$ the sweep is adiabatic and $F=1$. $F$ is evaluated for each vacuum run with $\Lambda\le300$. Started at $y=-1$ instead, the same problem returns $\wm(g)$ for every $\Lambda\lesssim0.01$.

\emph{Two-level problem with the measured curves.} As in Appendix~\ref{app:locator}, with $\varepsilon$ and $\ln\Dc$ interpolated linearly on the measured grid and the integration started from the ground state at its lower end (vacuum runs) or from $|A\rangle$ (runs from $A$). The settling pump of a population $y(p)$ with final value $y_{\mathrm f}$ is the first grid pump after which $|y-y_{\mathrm f}|\le0.3\,y_{\mathrm f}+0.002$.

\section{Photon loss: crossing-local dephasing and the dephased two-level problem}
\label{app:loss}

\emph{Crossing-local dephasing.} A simpler model treats each crossing as a dephased Landau--Zener transition~\cite{Landau1932,Zener1932} with $\Dmin$ and $\ps$ from the exact gaps, the dephasing~\eqref{eq:Gamma} at the crossing, and the schedules of Ref.~\cite{Paper2}. For the linear schedule at $T=50$ on 17 instances at $h=1$ it reproduced the ranking of the loss-induced decrease (Spearman $0.65$--$0.76$ for $\gamma=5\times10^{-3}$ to $3\times10^{-2}$) but overestimated its size by a factor $2.4$ ($\gamma=3\times10^{-3}$) and $2.0$ ($\gamma=10^{-2}$), predicted a decrease where none is observed at $\gamma=10^{-3}$, and did not reproduce the decrease of the retained success when $T$ is doubled at fixed $\gamma T$. Localizing the dephasing at the minimum gap misses the region below the crossing in which the coupling dominates and where, according to the jump-resolved analysis of Ref.~\cite{Paper2}, most of the decrease of the success arises.

\emph{Dephased two-level problem (Sec.~\ref{sec:loss}).} The Bloch vector $\bm r$ of the two configurations obeys $\dot{\bm r}=\bm\Omega\times\bm r-\Gamma(p)(r_x,r_y,0)$ with $\bm\Omega=(\Dc,0,\varepsilon)$, the measured curves interpolated linearly in $p$ ($\ln\Dc$ extrapolated linearly beyond the grid), $\Gamma$ from Eq.~\eqref{eq:Gamma} on the grid with the minima of the classical branches, the schedule of the run, the ground state at $\pd-2.5$ as initial condition, and the success $(1-r_z)/2$ at the end. For two flips the representative of $B$ is the one connected to $A$ by the flipped set $F$; using the complementary representative gives the same median agreement ($0.029$ in success at $\gamma>0$). Of the 16 overlapping instances, three (\#6, \#133, \#190) have no usable measured curve and are omitted. The trajectories added here use the code of Ref.~\cite{Paper2} (single-photon loss, second-order split step with jumps located at the end of the step, per-trajectory random streams, exact POVM read-out of the sign patterns), with Fock cutoff 22, step $0.02$ and Krylov dimension 24; runs with and without the window share the trajectory streams. At $\gamma=0$ they reproduce the closed-system success of Ref.~\cite{Paper2} to a median $7.5\times10^{-6}$ and that of Sec.~\ref{sec:speed} (Fock cutoff 20) to $1.6\times10^{-4}$; the population of the highest Fock levels stays below $8\times10^{-6}$ and the accumulated Krylov error below $5\times10^{-12}$. Sixteen of the seventeen crossings of Ref.~\cite{Paper2} are instances of this paper, and their closed-system success at $T=50$ agrees with Sec.~\ref{sec:anneal} to $10^{-3}$. At the device parameters of Sec.~\ref{sec:device}, halving the time step changes the success of the same 64 trajectories by $+0.010\pm0.008$ (\#436, $h=0.5$, $T=56$, $\gamma/K=0.047$), and raising the Fock cutoff of the $h=1$ trajectories from $19$--$20$ to $22$, and to $26$ on \#771, changes it by at most $0.002$ ($T=56$, device loss).

\section{Classical census at \texorpdfstring{$n=6$--$12$}{n=6-12}}
\label{app:census}

To see what the classical quantities look like beyond exact diagonalization, we computed branch crossings, $\dH$, $\Sp$ and $\SE(\pzp)$ for 300 instances each at $n=6$, $8$, $10$, $12$ (normalized couplings $J_{ij}\sqrt{3/(n-1)}$, as for G6A), without a quantum spectrum calculation (Table~\ref{tab:census}). Here $n_F$ counts flips in the minimizing channel and $m=n_F+\#\{j:\rho_j\ge0.5\}$ counts flips plus spectators with large amplitude reduction along the instanton; the median spectator count is zero at every $n$. This path-participation count is not the grid-based softness criterion of the hybrid model, which also flags spectators with small path participation (Appendix~\ref{app:hybrid}).

\begin{table}[htbp]
\caption{Classical census (300 instances per $n$). Crossing: fraction of instances with a branch crossing and an accepted action; $\Sp$: median; $n_F\ge3$ and $m\le3$: fractions of crossings; last two columns: median and 10\% quantile of $\ln\Dmin$ predicted by Eq.~\eqref{eq:abslaw} at $h=0.35$, using the $\dH=2$ coefficients for $n_F\ge3$ (an uncalibrated extrapolation, Sec.~\ref{sec:six_dh3}).}
\label{tab:census}
\begin{ruledtabular}
\begin{tabular}{rcccccc}
$n$ & crossing & $\Sp$ & $n_F\ge3$ & $m\le3$ & median & 10\%\\
\hline
6 & 12.3\% & 0.63 & 19\% & 97\% & $-3.2$ & $-9.5$\\
8 & 17.7\% & 1.08 & 25\% & 91\% & $-3.2$ & $-14.5$\\
10 & 25.7\% & 0.88 & 26\% & 84\% & $-3.3$ & $-14.7$\\
12 & 27.3\% & 0.90 & 29\% & 79\% & $-3.7$ & $-21.4$\\
\end{tabular}
\end{ruledtabular}
\end{table}

The median action varies little over these four sizes (linear trend about $+0.03$ per added oscillator). The 10\% quantile of the extrapolated $\ln\Dmin$ at $h=0.35$ decreases with $n$, together with a growing fraction of crossings and multi-oscillator flips; this tail relies on the uncalibrated $n_F\ge3$ prefactor. A regression over all crossings gives $\ln\SE=-1.57+1.51\ln n_F+1.66\ln\xc$, with $\SE/(n_F\xc)$ medians between $0.21$ and $0.60$ across $n_F$.

\bibliography{msbqa_paper3}

\end{document}